\documentclass[12pt]{article}
\usepackage[affil-it]{authblk}
\newcommand{\blind}{1}

\usepackage[T1]{fontenc}
\usepackage{etoolbox}
\patchcmd{\abstract}{\small}{}{}{} \usepackage{array,longtable}
\usepackage{xcolor}
\usepackage{fancyhdr}
\usepackage{graphicx}
\usepackage{float}
\usepackage{algorithm}
\usepackage{algorithmic}

\usepackage[american]{babel}
\usepackage{csquotes}
\usepackage{subcaption} \usepackage{multirow}
\usepackage{booktabs}
\usepackage{setspace}
\usepackage{makecell}
\usepackage{enumitem}
\usepackage[backend=biber,citestyle=authoryear,sortcites=true,natbib,sorting=nyt,style=apa]{biblatex}
\DeclareLanguageMapping{american}{american-apa}
\bibliography{22jiaheng-knockoff.bib}
\usepackage[
  top=2.5cm, bottom=2.5cm,
  left=2.6cm, right=2.6cm,
  headsep=3mm,
  headheight=15pt]{geometry}
\usepackage{newpxtext}
\usepackage{hyperref}
\hypersetup{
    colorlinks=true,
    linkcolor=blue,
    filecolor=blue,      
    urlcolor=blue,
    }
\usepackage{amsthm, amsmath, amssymb}
\usepackage{ifthen}

\newcommand\cH{{\mathcal H}}

\newcommand\bfI{{\mathbf I}}

\newcommand\bfX{{\mathbf X}}
\newcommand\bfY{{\mathbf Y}}

\newcommand\bbE{{\mathbb E}}

\ifthenelse{\isundefined{\definition}}{\newtheorem{definition}{Definition}}{}
\ifthenelse{\isundefined{\fact}}{\newtheorem{fact}{Fact}}{}
\ifthenelse{\isundefined{\theorem}}{\newtheorem{theorem}{Theorem}}{}
\ifthenelse{\isundefined{\proposition}}{\newtheorem{proposition}{Proposition}}{}
\ifthenelse{\isundefined{\corollary}}{\newtheorem{corollary}{Corollary}}{}
\ifthenelse{\isundefined{\lemma}}{\newtheorem{lemma}{Lemma}}{}

\newtheorem{remark}{Remark}

\usepackage{pifont}\newcommand{\FDR}{{\operatorname{FDR}}}

\usepackage{bbm}
\usepackage{hyperref}
\hypersetup{
    colorlinks=true,
    linkcolor=blue,
    filecolor=magenta,      
    urlcolor=cyan,
    }

\begin{document}
\def\spacingset#1{\renewcommand{\baselinestretch}{#1}\small\normalsize} \spacingset{1}
\date{}
\if1\blind
{
  \title{\bf 
  E-Value Aggregation for Robust GhostKnockoff Inference under Covariance Misspecification
  }
\author[1]{Jiaheng Fang    }
\author[1]{Lijun Wang\thanks{Email: \texttt{lijun.wang@zju.edu.cn}}
}

\affil[1]{Department of Statistics, School of Mathematical Sciences, Zhejiang University, Hangzhou 310058, China}
  \maketitle
} \fi

\if0\blind
{
  \bigskip
  \bigskip
  \bigskip
  \begin{center}
    {\LARGE\bf 
  E-Value Aggregation for Robust Ghost Knockoff Inference under Covariance Misspecification
    }
\end{center}
  \medskip
} \fi

\bigskip

\begin{abstract}
We study the robustness of GhostKnockoff procedures for false discovery rate (FDR) control under covariance misspecification in summary-statistics settings. In many applications, such as genome-wide association studies (GWAS), the feature dependence structure is unknown and must be approximated using estimated or regularized covariance matrices, which may deviate from the true underlying structure. In addition, the stochastic nature of knockoff generation can lead to variability in variable selection across repeated runs. To address these challenges, we propose \emph{e-GhostKnockoff}, an e-value-based aggregation framework for GhostKnockoff procedures. The proposed method combines information across multiple knockoff realizations using e-values, thereby stabilizing inference in the presence of both covariance approximation errors and stochastic variability. FDR control is achieved via the e-BH procedure, which extends the classical Benjamini--Hochberg framework to e-values.
{
We establish FDR control under correct specification and
derive an FDR bound under Gaussian covariance misspecification
when the working covariance is fixed or estimated independently.
In simulations with misspecified covariance, e-GhostKnockoff can
substantially reduce empirical FDR while retaining much of the power
to detect strong signals. For weak signals, power can fall nearly
to zero. In a GWAS with a fixed reference LD matrix, e-GhostKnockoff
yielded more reproducible SNP selections across random seeds.
}
\end{abstract}


\spacingset{1.6}

\section{Introduction}

Controlling the false discovery rate (FDR) is a central problem in high-dimensional inference, with wide applications in genomics, signal processing, and machine learning. Among the many approaches developed for this purpose, knockoff-based \parencite{barberControllingFalseDiscovery2015,candesPanningGoldModelX2018a} methods have emerged as a powerful and flexible framework for variable selection with rigorous FDR guarantees. By constructing synthetic negative controls (knockoffs) that mimic the dependency structure of the original features without containing true signals, this framework achieves exact finite-sample FDR control without relying on classical p-values or strong modeling assumptions. Related symmetry-based approaches, such as scale-free mirror statistics \parencite{daiFalseDiscoveryRate2023,daiScaleFreeApproachFalse2023} {and symmetrized data aggregation (SDA) \parencite{duFalseDiscoveryRate2023}}, similarly exploit structural properties of the data to achieve FDR control. 

In many modern applications, including genome-wide association studies (GWAS), access to individual-level data is often restricted due to privacy concerns. This has motivated substantial interest in summary-statistics-based inference. GhostKnockoff procedures \parencite{heGhostKnockoffInferenceEmpowers2022} address this challenge by showing that knockoff statistics can be generated directly from marginal association measures (i.e., Z-scores) together with an external covariance or linkage disequilibrium (LD) matrix. Recent developments have further expanded this framework. For example, \textcite{chenControlledVariableSelection2024} integrate GhostKnockoffs with pseudo-penalized regression to capture joint effects. Alternatively, Bayesian fine-mapping methods such as SuSiE-RSS leverage summary statistics to disentangle signals in highly correlated regions.

Despite these advances, two key challenges remain in the practical deployment of summary-statistics-based knockoff methods. First, knockoff constructions are inherently stochastic, and repeated runs on the same data can yield variable selection results. To address this issue, several aggregation strategies have been proposed. These include multiple-knockoff constructions \parencite{nguyenAggregationMultipleKnockoffs2020}, which generate several knockoff copies within a single run, as well as post-aggregation across independent knockoff realizations \parencite{renDerandomizingKnockoffs2023, renDerandomisedKnockoffsLeveraging2024}. {
Selection stability has also been addressed through repeated
sample splitting in the SDA framework \parencite{duFalseDiscoveryRate2023}.
Unlike aggregation across sample splits, knockoff aggregation
reduces randomness arising from knockoff generation while
keeping the observed data fixed.
}
Among these approaches, the e-value-based framework of \textcite{renDerandomisedKnockoffsLeveraging2024} provides a principled method for stabilizing inference. E-values, developed as an alternative paradigm for hypothesis testing \parencite{vovkEvaluesCalibrationCombination2021,ramdasHypothesisTestingEvalues2025b}, are nonnegative statistics with controlled expectation under the null hypothesis and can be aggregated across independent runs without compromising validity. In this framework, FDR control is achieved via the e-BH procedure \parencite{wangFalseDiscoveryRate2022}, which extends the classical Benjamini--Hochberg algorithm \parencite{benjaminiControllingFalseDiscovery1995} to the setting of e-values.

Second, and more fundamentally, these methods rely critically on accurate specification of the feature dependence structure. In practice, the covariance (or LD) matrix is rarely known and is typically estimated from external reference panels. Such estimates may deviate substantially from the true in-sample covariance, especially in high-dimensional settings or after regularization \parencite{zouFinemappingSummaryData2022}. These discrepancies can affect the construction of knockoff variables and the resulting importance statistics, potentially degrading both power and FDR control. Moreover, covariance misspecification interacts with the stochastic nature of knockoff generation, further amplifying variability in the selection results.

Regarding the covariance misspecification, the robustness of knockoff procedures has been studied in several recent works. For example, \textcite{barberRobustInferenceKnockoffs2020} investigate the impact of errors in estimating the feature distribution and show that FDR inflation can be controlled in terms of the discrepancy between the true and estimated conditional distributions. More recently, \textcite{fanARKRobustKnockoffs2025} develop the approximate knockoffs (ARK) framework, which establishes asymptotic FDR control for approximate knockoff constructions by coupling the misspecified procedure with an ideal model-X knockoff process. These results provide important theoretical guarantees for knockoff inference under imperfect knowledge of the feature distribution. However, these approaches primarily focus on the theoretical robustness of a single knockoff construction. 

While aggregation methods have been developed to address stochastic variability, their role in mitigating the effects of covariance misspecification, particularly in summary-statistics settings, remains less well understood. This gap motivates the development of methods that jointly address both sources of instability.

In this paper, we develop an e-value-based extension of GhostKnockoff procedures to improve robustness under covariance misspecification. Here, we use the term covariance misspecification to refer broadly to discrepancies between the true covariance matrix and its estimated or regularized counterpart, including errors arising from finite-sample estimation and ridge-type regularization. The proposed approach aggregates information across multiple knockoff realizations using e-values, thereby stabilizing inference in the presence of both covariance approximation errors and stochastic variability.

Our contributions are threefold. First, we systematically investigate the impact of covariance misspecification on GhostKnockoff procedures. {
Second, we propose an e-value aggregation procedure,
establish FDR control under correct specification,
and derive an FDR bound under Gaussian covariance
misspecification.} Third, through simulation studies and a real GWAS application, we demonstrate that the proposed method achieves improved robustness and competitive power, particularly in settings with substantial covariance estimation error.

The rest of the paper is organized as follows. Section~\ref{sec:method} introduces the proposed e-GhostKnockoff method. Section~\ref{sec:sim} presents simulation results. Section~\ref{sec:real} applies the method to a real GWAS dataset. Section~\ref{sec:discuss} concludes with a discussion.

\section{Method}\label{sec:method}

\subsection{Problem Statement}\label{subsec:problem_statement}

Let $X = (X_1, \dots, X_p)^\top \in \mathbb{R}^p$ denote a $p$-dimensional feature vector and $Y \in \mathbb{R}$ a response variable. The goal of high-dimensional variable selection is to identify features that are conditionally associated with $Y$. This can be formulated as a multiple testing problem with hypotheses
\begin{equation}
    \mathcal{H}_0^j: X_j \perp\!\!\!\perp Y \mid X_{-j}, \quad j = 1, \dots, p\,,
\end{equation}
where $X_{-j}$ represents the random vector of all available features excluding $X_j$. 

Let $\mathcal{H}_0 \subseteq [p]$ denote the set of null features. Given a selected set $\hat{\mathcal{S}} \subseteq [p]$, the FDR quantifies the expected fraction of falsely rejected nulls among all declared discoveries, defined as:
\begin{equation}
    \text{FDR} = \mathbb{E} \left[ \frac{|\hat{\mathcal{S}} \cap \mathcal{H}_0|}{|\hat{\mathcal{S}}| \vee 1} \right].
\end{equation}

Our objective is to construct a procedure that controls the FDR at a target level $\alpha$ while maintaining high power.

\subsection{GhostKnockoffs for Summary Statistics}\label{subsubsec:review_ghost}

Knockoff-based methods \parencite{barberControllingFalseDiscovery2015,candesPanningGoldModelX2018a} provide a general framework for FDR control by constructing synthetic variables that act as negative controls. In many applications such as genome-wide association studies (GWAS), only summary statistics are available, rather than individual-level data. 

The GhostKnockoff framework \parencite{heGhostKnockoffInferenceEmpowers2022} addresses this limitation by directly generating knockoff analogues of summary statistics. Let $\mathbf{Z} \in \mathbb{R}^p$ denote marginal Z-scores and let $\mathbf{\Sigma}$ be the feature covariance (i.e., LD matrix). Under standard Gaussian approximations, GhostKnockoffs generate
\begin{equation}
    \tilde{\mathbf{Z}} = (\mathbf{I} - \mathbf{S}\mathbf{\Sigma}^{-1})\mathbf{Z} + \mathbf{V}^{1/2}\mathbf{e},
    \label{eq:gk}
\end{equation}
where $\mathbf{S}$ is a diagonal matrix satisfying $2\mathbf{\Sigma} - \mathbf{S} \succeq 0$, $\mathbf{V} = 2\mathbf{S} - \mathbf{S}\mathbf{\Sigma}^{-1}\mathbf{S}$, and $\mathbf{e} \sim \mathcal{N}(0, \mathbf{I}_p)$.

Feature importance statistics $W_j$ are constructed from $(\mathbf{Z}, \tilde{\mathbf{Z}})$ using an anti-symmetric function, and selection is performed via the knockoff filter (see the review of knockoff procedure in the Appendix). Under ideal conditions, this guarantees exact FDR control.

\subsubsection{Construction of Feature Importance Statistics}\label{subsubsec:W_stats}
The performance of knockoff procedures heavily depends on the choice of the base algorithm used to construct the feature importance statistic $W_j$. A valid statistic must satisfy the anti-symmetry property. In this study, we evaluate a comprehensive suite of feature importance statistics adapted within the GhostKnockoffs framework. Following the methodology introduced by \textcite{chenControlledVariableSelection2024}, we categorize these methods into oracle baselines and summary-statistics-based estimators:

\begin{itemize}
    \item \textbf{Knockoffs with cross-validated Lasso (KF-CVLasso)}: As a standard oracle baseline requiring full individual-level data, we construct $W_j$ based on the coefficient differences (i.e., $W_j = |\hat{\beta}_j| - |\hat{\beta}_{j+p}|$) estimated by the cross-validated Lasso on the augmented matrix $[\mathbf{X}, \tilde{\mathbf{X}}]$. 
    
    \item \textbf{GhostKnockoffs with marginal correlation difference statistic (GK-Marginal)}: When only the summary statistics $\bfX^\top\bfY$ and $\Vert \bfY\Vert_2^2$ are available, we use the GK-Marginal method as our simplest baseline, which relies purely on marginal associations. It is directly defined as $W_j = |Z_j| - |\tilde{Z}_j|$. While computationally highly efficient, this approach ignores the joint dependence structure among features, often leading to reduced power in the presence of strong linkage disequilibrium (LD).

    \item \textbf{GhostKnockoffs with Lasso statistics}: In addition to $\bfX^\top\bfY$ and $\Vert \bfY\Vert_2^2$, if we also have $\bfX^\top\bfX$, we can apply GhostKnockoffs with Lasso statistics because the lasso solution can be expressed entirely in terms of these summary statistics. However, selecting the regularization parameter via cross-validation is not feasible without access to individual-level data. Here are two possible alternatives: 
    \begin{itemize}
        \item \textbf{with square-root Lasso importance statistic (GK-SqrtLasso)}: The hyperparamater of the square-root Lasso \parencite{belloniSquarerootLassoPivotal2011} does not depend on the details of the distribution of $Y$ conditional on $X$, and the performance of GhostKnockoffs is not very sensitivity to the choice of the hyperparameter \parencite{chenControlledVariableSelection2024}. Then we can fix the hyperparameter, and compute $W_j$ from coefficients estimated by the square-root Lasso.
        \item \textbf{with Lasso-max statistic (GK-Lassomax)}: It defines $W_j$ based on the difference between the maximum penalty parameters at which the original and knockoff variables enter the Lasso regularization path:
        $$
        W_j=\sup\{\lambda: \hat\beta_j(\lambda)\neq 0\} - \sup\{\lambda:\hat\beta_{j+p}(\lambda)\neq 0\}\,,
        $$
        where $\hat\beta(\lambda)$ is the solution to the Lasso problem with penalty parameter $\lambda$.
    \end{itemize}
    
    \item \textbf{GhostKnockoffs with Pseudo-Lasso statistics (GK-PseudoLasso)}: When the empirical covariance matrix $\mathbf{X}^\top \mathbf{X}/n$ is unavailable, but an external estimate of the covariance matrix $\mathbf{\Sigma}$ is accessible (e.g., from a reference panel in GWAS), we can replace the empirical covariance with $\mathbf{\Sigma}$ in the construction of the Lasso-based statistics.
    We evaluate two variants for tuning the penalty parameter $\lambda$:
    \begin{itemize}
        \item \textit{lasso-min}, which picks the minimum $\lambda$ such that the coefficients are all zero under the homogeneous Gaussian linear model assumption;
        \item \textit{pseudo-sum}, which constructs pseudo-summary statistics, allowing data-splitting for cross-validation.
    \end{itemize}

    \item \textbf{SuSiE-RSS}: To leverage statistical fine-mapping capabilities, we integrate the SuSiE-RSS approach \parencite{zouFinemappingSummaryData2022}. This method takes the augmented Z-scores and the LD matrix as inputs. The feature importance is constructed using the posterior inclusion probabilities (PIP), defining $W_j = \text{PIP}_j - \text{PIP}_{j+p}$. This Bayesian approach excels at identifying distinct causal signals within highly correlated functional groups.
\end{itemize}

\subsection{Challenges: Covariance Misspecification and Instability}

A critical requirement of knockoff-based methods is accurate knowledge of the covariance matrix $\mathbf{\Sigma}$. In practice, however, $\mathbf{\Sigma}$ is often estimated from limited data or approximated using external reference panels, especially in GWAS. These estimates may deviate substantially from the true covariance structure.

Such misspecification affects GhostKnockoffs in two key ways. First, the construction of $\tilde{\mathbf{Z}}$ depends explicitly on $\mathbf{\Sigma}^{-1}$ and its spectral properties; errors in $\mathbf{\Sigma}$ can therefore distort the joint distribution of $(\mathbf{Z}, \tilde{\mathbf{Z}})$ and degrade the quality of feature importance statistics. Second, the stochastic component $\mathbf{e}$ in Eq.~\eqref{eq:gk} introduces additional variability, which becomes more pronounced when the covariance estimate is noisy. As a result, repeated runs of the procedure may yield unstable selections.

These issues motivate the need for methods that improve robustness to covariance misspecification and reduce variability induced by stochastic knockoff generation.

For the robustness analysis, let $P_j(\cdot\mid X_{-j})$ denote
the true conditional distribution of $X_j$ induced by $\Sigma$, and let
$Q_j(\cdot\mid X_{-j})$ denote the working conditional distribution induced
by the covariance matrix $\widehat\Sigma$ used to generate knockoffs.
Covariance misspecification is therefore an approximate model-X problem: it
changes the conditional feature distribution and can break the exact
swap-exchangeability required for the usual knockoff proof.

\subsection{e-GhostKnockoffs: e-value-based Aggregation of GhostKnockoffs}

To address these challenges, we propose an e-value-based aggregation framework that stabilizes GhostKnockoff inference by combining information across multiple knockoff realizations, which is inspired from the e-value-based aggregation for classical knockoff procedures \parencite{renDerandomisedKnockoffsLeveraging2024}.

\subsubsection{e-values and the e-BH procedure}

An e-value for hypothesis $\mathcal{H}_{0,j}$ is a nonnegative random variable satisfying $\mathbb{E}[e_j \mid \mathcal{H}_{0,j}] \le 1$. Unlike p-values, e-values can be safely averaged across independent repetitions, making them particularly suitable for aggregation.

Given e-values $\{e_1, \dots, e_p\}$, the e-BH procedure \parencite{wangFalseDiscoveryRate2022}, which generalizes the classical Benjamini--Hochberg algorithm \parencite{benjaminiControllingFalseDiscovery1995}, controls the FDR by selecting the largest $k$ such that
\begin{equation}
    e_{(k)} \ge \frac{p}{\alpha_{\mathrm{eBH}} k},
    \label{eq:ek}
\end{equation}
where $e_{(1)} \ge \cdots \ge e_{(p)}$ are the ordered e-values and $\alpha_{\mathrm{eBH}}$ is the nominal FDR level.

In knockoff settings, valid e-values can be constructed when the feature importance statistics satisfy a sign-symmetry condition under the null \parencite{renDerandomisedKnockoffsLeveraging2024}.

\subsubsection{Proposed aggregation procedure}

We generate $M$ independent knockoff realizations. For each iteration $m = 1, \dots, M$, we construct
\begin{equation}
    \tilde{\mathbf{Z}}^{(m)} = (\mathbf{I} - \mathbf{S}\mathbf{\Sigma}^{-1})\mathbf{Z} + \mathbf{V}^{1/2}\mathbf{e}^{(m)},
\end{equation}
where $\mathbf{e}^{(m)} \sim \mathcal{N}(0, \mathbf{I}_p)$. A feature importance vector $\mathbf{W}^{(m)}$ is then computed.

Using the standard knockoff filter at level $\alpha_{\text{kn}}$, we obtain a threshold $\tau^{(m)}$ and define the per-run e-values
\begin{equation}
    e_j^{(m)} = \frac{p \cdot \mathbb{I}\{W_j^{(m)} \ge \tau^{(m)}\}}{1 + \sum_{k=1}^p \mathbb{I}\{W_k^{(m)} \le -\tau^{(m)}\}}.
\end{equation}

We aggregate across runs by averaging:
\begin{equation}
    e_j^{\text{avg}} = \frac{1}{M} \sum_{m=1}^M e_j^{(m)}.
\end{equation}
Final selections are obtained by applying the e-BH procedure on $\{e_j^{\text{avg}}\}_{j=1}^p$ at level $\alpha_{\mathrm{eBH}}$.

\subsubsection{Theoretical justification}\label{sec:theory}

We first relate the summary-statistics construction to a Gaussian
individual-level knockoff construction based on the same working covariance.
This connection permits the use of approximate model-X robustness results.

\begin{lemma}[GhostKnockoff transfer principle]
\label{lem:ghost_transfer}
Let $Z=X^\top Y/\|Y\|_2$. 
Suppose that an individual-level Gaussian knockoff copy
$\widetilde X$ and a GhostKnockoff copy $\widetilde Z$ are
constructed using the same positive-definite working covariance $\widehat\Sigma$ and the same diagonal matrix
$S=S(\widehat\Sigma)$. Then 
$$
\frac{\widetilde X^\top Y}{\|Y\|_2}
\overset{d}{=}
\widetilde Z\,.
$$
\end{lemma}

Importantly, the distributional equivalence in Lemma~\ref{lem:ghost_transfer} holds for any working covariance matrix $\widehat{\Sigma}$ for which the corresponding Gaussian knockoff construction is well defined; it does not itself require $\widehat{\Sigma}=\Sigma$. We first consider the correctly specified case, in which the usual knockoff exchangeability property holds exactly.

\begin{proposition}[Exact validity under correct specification]
\label{prop:fdr_control}
Suppose that $\widehat\Sigma=\Sigma$, the augmented scores are
pairwise exchangeable for null features, and the importance statistic is
swap-equivariant. Then the averaged knockoff e-values satisfy
$$
\sum_{j\in\mathcal H_0}\mathbb E[e_j^{\mathrm{avg}}]\le p,
$$
and e-BH at level $\alpha_{\mathrm{eBH}}$ controls the FDR at that level.
\end{proposition}

Proposition~\ref{prop:fdr_control} describes the ideal case in which the covariance structure is known exactly. In applications, however, GhostKnockoff is typically constructed using an estimated, regularized, or externally obtained covariance matrix $\widehat{\Sigma}$, which may differ from the true covariance $\Sigma$. Exact pairwise exchangeability may then no longer hold.

Under Gaussian covariates, covariance misspecification can be
characterized through the discrepancy between the true and
working conditional feature distributions.
Lemma~\ref{lem:ghost_transfer} continues to hold under
misspecification because both the individual-level and
summary-statistic constructions use the same working
covariance $\widehat{\Sigma}$ and diagonal matrix $S$.

{
The extension of this distributional equivalence to feature
importance statistics depends on the summary information
used in their construction.
For GK-Marginal, the equivalence follows immediately from
Lemma~\ref{lem:ghost_transfer}.
For GK-PseudoLasso, both constructions use the same working
augmented Gram matrix $G(\widehat{\Sigma})$, defined in
Appendix~A.3, together with the coupled scores. Consequently,
the resulting feature importance statistics have the same
conditional distribution, without requiring
$G(\widehat{\Sigma})$ to coincide with the empirical Gram
matrix of the augmented design. The same argument applies to SuSiE-RSS when the posterior
inclusion probabilities are computed from the coupled scores
and the same working LD matrix, provided that the fitting
procedure is equivariant under pairwise swaps.
}

{
For GK-SqrtLasso and GK-Lassomax, which additionally use
the empirical Gram matrix $X^\top X$, the corresponding
equivalence follows from the more general argument of
\textcite[Proposition~1 and Corollary~1]
{chenControlledVariableSelection2024}, which establishes
the conditional distributional equivalence of the entire
augmented Gram matrix.
In both cases, conditional independence across knockoff
realizations extends the single-run equivalence to the joint
distribution of $(W^{(1)},\ldots,W^{(M)})$.
}

{
Provided that the corresponding individual-level knockoff
statistics satisfy the flip-sign property, this joint
distributional equivalence allows us to apply the robustness
result of \textcite[Theorem~A.2]
{renDerandomisedKnockoffsLeveraging2024} to the
GhostKnockoff setting, yielding the following approximate
validity result.
}
\begin{proposition}[Robustness under covariance misspecification]
\label{prop:cov_misspec}
{
Suppose that $(X_i,Y_i)$, $i=1,\ldots,n$, are i.i.d. observations
with $X_i\sim N_p(0,\Sigma)$, where $\Sigma$ is positive definite.
Let $\widehat{\Sigma}$ be a positive-definite working covariance
matrix that is either fixed or estimated from an independent
reference sample. Conditional on $(X,Y,\widehat\Sigma)$, suppose the $M$
GhostKnockoff runs are independent and can be jointly coupled
with conditionally independent Gaussian knockoff copies
$\widetilde X^{(1)},\ldots,\widetilde X^{(M)}$ generated using
$\widehat\Sigma$ and the same admissible diagonal matrix
$S=S(\widehat\Sigma)$. Under this coupling, assume that each
$W^{(m)}$ equals an individual-level statistic computed from
$([X,\widetilde X^{(m)}],Y)$ that satisfies the flip-sign
property under swaps of original and knockoff columns,
with $\widehat\Sigma$ held fixed.
}
For
the $m$th independent realization, define the empirical
KL discrepancy
\[
\widehat{\mathrm{KL}}_j^{(m)}
=\sum_{i=1}^n\log
\frac{P_j(X_{ij}\mid X_{i,-j})\,
Q_j(\widetilde X_{ij}^{(m)}\mid X_{i,-j})}
{Q_j(X_{ij}\mid X_{i,-j})\,
P_j(\widetilde X_{ij}^{(m)}\mid X_{i,-j})},
\qquad
\widehat{\mathrm{KL}}_j^{\max}
=\max_{1\le m\le M}\widehat{\mathrm{KL}}_j^{(m)}.
\]
Let $\widehat{S}$ be the selected set by e-GhostKnockoff procedure at level $\alpha_{\mathrm{eBH}}$. For any
$\epsilon\ge0$, we have
$$
\bbE\left[
\frac{\vert\{j:j\in\widehat{S}\cap \cH_0, \widehat{\mathrm{KL}}_j^{\max}\le\epsilon\}\vert}{\vert\widehat{S}\vert \vee 1}
\right]\le e^\epsilon \cdot \alpha_{\mathrm{eBH}}\,.
$$
As a result, the FDR can be controlled as
$$
\FDR\le
\inf_{\epsilon\ge 0}\left\{
\alpha_{\mathrm{eBH}}e^\epsilon+
\Pr\left(\max_{j}
\widehat{\mathrm{KL}}_j^{\max}>\epsilon\right)
\right\}.
$$
When $\widehat\Sigma=\Sigma$, the discrepancy is zero and
Proposition~\ref{prop:fdr_control} is recovered.
\end{proposition}

{
The assumption on the working covariance matrix in Proposition~\ref{prop:cov_misspec}
is inherited from the robustness framework of
\citet{barberRobustInferenceKnockoffs2020} and
\citet{renDerandomisedKnockoffsLeveraging2024}.
It is not required for the distributional equivalence in
Lemma~\ref{lem:ghost_transfer}, which continues to hold when $\widehat{\Sigma}$
is estimated from the same observations used to compute
the summary statistics.

The validity of knockoff inference with in-sample estimation
of the feature distribution has been studied from different
perspectives. For example,
\citet{huangRelaxingAssumptionsKnockoffs2020} establish
exact FDR control by constructing conditional knockoffs
given sufficient statistics, while
\citet{fanARKRobustKnockoffs2025} establish asymptotic
FDR control through coupling approximate knockoffs with
their ideal counterparts.

Our focus here is on e-value aggregation within the existing
GhostKnockoff framework, rather than on developing new
knockoff constructions or robustness theory for in-sample
covariance estimation. We therefore retain the assumptions
of the existing KL-based robustness theory in Proposition~\ref{prop:cov_misspec}
and investigate the performance under in-sample covariance
estimation empirically in Section~\ref{sec:sim}.
}

{
For any $\epsilon\geq 0$, null features satisfying
$\widehat{\mathrm{KL}}_j^{\max}\leq\epsilon$ contribute at most
$\alpha_{\mathrm{eBH}}e^\epsilon$ to the overall FDR, even when
other features have larger discrepancies. Proposition~\ref{prop:cov_misspec} bounds
the remaining contribution by the probability that at least one
feature exceeds this tolerance in at least one run, regardless of
whether it is selected. Under fixed misspecification, this
probability can approach one as $n$ increases.

\noindent\textbf{A population bound for the FDR.}
For Gaussian covariates, the $j$th column of the precision matrix
determines the conditional distribution of $X_j$ given $X_{-j}$.
Let $\Theta=\Sigma^{-1}$ and
$\widehat\Theta=\widehat\Sigma^{-1}$. Following \textcite{barberRobustInferenceKnockoffs2020}, define the maximum standardized column error
\[
  \delta =
  \max_{1\leq j\leq p}
  \frac{\bigl\|\Sigma^{1/2}
  (\widehat\Theta_{\cdot j}-\Theta_{\cdot j})\bigr\|_2}
       {\sqrt{\Theta_{jj}}}.
\]

Under the assumptions of Proposition~\ref{prop:cov_misspec}, take $\widehat\Sigma$
to be fixed. If it is estimated from an independent reference
sample, we condition on that sample. Suppose $M$ is fixed and
$n,p\to\infty$ with $\log p=o(n)$ and
$\delta\sqrt{n\log p}=O(1)$. By Lemma~5 of \textcite{barberRobustInferenceKnockoffs2020},
for each run $m$,
\[
  \Pr\!\left\{\max_{1\leq j\leq p}
         \widehat{\mathrm{KL}}_j^{(m)}>\epsilon_{n,p}\right\}
  \leq \frac{1}{p},
  \qquad
  \epsilon_{n,p}=4\delta\sqrt{n\log p}\,\{1+o(1)\}.
\]
A union bound over the $M$ runs gives
$\Pr\{\max_j\widehat{\mathrm{KL}}_j^{\max}>\epsilon_{n,p}\}
\leq M/p$, even though the runs share the observed data.
Proposition~\ref{prop:cov_misspec} then yields
\[
  \mathrm{FDR}
  \leq \alpha_{\mathrm{eBH}}
  \exp\!\left\{4\delta\sqrt{n\log p}\,(1+o(1))\right\}
  +\frac{M}{p}.
\]
In particular, the condition $\delta\sqrt{n\log p}=o(1)$
that suffices for a single knockoff run also ensures
$\mathrm{FDR}\leq\alpha_{\mathrm{eBH}}+o(1)$ after aggregation
over any fixed number of runs.

The error $\delta$ depends only on $\Sigma$ and $\widehat\Sigma$
and can be computed directly in simulations. In GWAS, the true
study LD matrix is typically unknown, so the summary statistics
and reference LD matrix alone generally do not determine $\delta$.
The e-GhostKnockoff procedure requires neither $\delta$ nor the
empirical KL discrepancies.

\noindent\textbf{Selection rates and aggregated e-values.}
To explore the FDR--power trade-off, we next express the mean
aggregated e-values for null and non-null features in terms of
their selection rates in a single GhostKnockoff run.
Let $\gamma$ index the working covariance
$\widehat\Sigma_\gamma$, with $\widehat\Sigma_0=\Sigma$.
}

\begin{proposition}[Population separation under e-value aggregation]
\label{prop:population_evalue}
Fix $\gamma$ and $0<\alpha_{\mathrm{kn}}<1$.
{
Let $H_0$ and $H_1$ denote the null and non-null sets, respectively,
suppressing their dependence on $p$. Conditional on all inputs
$\mathcal D$ shared across runs, including the observed summary
statistics and $\widehat\Sigma_\gamma$, generate $M$ independent,
identically distributed GhostKnockoff realizations. For run $m$, let
\[
 I_j^{(m)}=\mathbf{1}\{W_j^{(m)}\geq\tau^{(m)}\},\qquad
 R^{(m)}=\sum_{j=1}^p I_j^{(m)},\qquad
 N_-^{(m)}=\sum_{j=1}^p\mathbf{1}\{W_j^{(m)}\leq-\tau^{(m)}\}.
\]
For fixed $M$, as $p\to\infty$, assume for each $m$ and $h=0,1$ that
\[
 \frac{|H_h|}{p}\to\pi_h\in(0,1),\qquad
 \frac{1}{|H_h|}\sum_{j\in H_h} I_j^{(m)}
    \xrightarrow{p}r_h(\gamma),\qquad
 \frac{1+N_-^{(m)}}{R^{(m)}\vee1}
    \xrightarrow{p}\alpha_{\mathrm{kn}}.
\]
The limits are deterministic and taken under the joint law of the data
and knockoff realizations. The last condition assumes asymptotic
saturation of the knockoff threshold.} Define
$s_\gamma=\pi_0 r_0(\gamma)+\pi_1 r_1(\gamma)>0$ and
$a_\gamma=1/(\alpha_{\mathrm{kn}}s_\gamma)$.
Let $F_\gamma=\pi_0r_0(\gamma)/s_\gamma$ and $P_\gamma=r_1(\gamma)$
denote the limiting FDR and power of a single run at level
$\alpha_{\mathrm{kn}}$. Then:
\begin{enumerate}[label=(\roman*)]
    \item The group-average aggregated e-values satisfy
$$
 \frac{1}{|H_0|}\sum_{j\in H_0} e_j^{\mathrm{avg}}
 \xrightarrow{\mathbb P}\mu_{0,\gamma}=\frac{F_\gamma}{\alpha_{\mathrm{kn}}\pi_0},
 \qquad
 \frac{1}{|H_1|}\sum_{j\in H_1} e_j^{\mathrm{avg}}
 \xrightarrow{\mathbb P}\mu_{1,\gamma}=\frac{1-F_\gamma}{\alpha_{\mathrm{kn}}\pi_1}.
$$
\item The gap between the two population means is
\begin{equation}
 \Delta_\gamma=\mu_{1,\gamma}-\mu_{0,\gamma}
 =\frac{\pi_0-F_\gamma}{\alpha_{\mathrm{kn}}\pi_0\pi_1}
 =a_\gamma\{r_1(\gamma)-r_0(\gamma)\}.
 \label{eq:group_gap}
\end{equation}
\item {Let $\nu_j=\mathbb E[e_j^{(1)}\mid\mathcal D]$ and
$q_j=\Pr(I_j^{(1)}=1\mid\mathcal D)$, allowing for
heterogeneity within each group and dependence across
features. For any finite $p$ and $M$,
\begin{equation}
\operatorname{Var}(e_j^{\mathrm{avg}})
=\operatorname{Var}(\nu_j)
+\frac{1}{M}\mathbb E\{
\operatorname{Var}(e_j^{(1)}\mid\mathcal D)\}.
\label{eq:conditional_var}
\end{equation}

Furthermore, for fixed $M$, as $p\to\infty$,
\[
\max_{1\leq j\leq p}
|e_j^{\mathrm{avg}}-\widetilde e_j^{\mathrm{avg}}|
\xrightarrow{p}0,
\qquad
\widetilde e_j^{\mathrm{avg}}
=\frac{a_\gamma}{M}\sum_{m=1}^M I_j^{(m)},
\]
where, conditional on $\mathcal D$, the indicators
$I_j^{(m)}$ are i.i.d.\ Bernoulli$(q_j)$ across runs.

Finally, the group-average conditional selection
probabilities satisfy
\[
\bar q_h
=\frac{1}{|H_h|}\sum_{j\in H_h}q_j
\xrightarrow{p}r_h(\gamma),
\qquad h=0,1.
\]
Consequently, when $F_\gamma<1$,
\begin{equation}
\bar q_1-\bar q_0
\xrightarrow{p}
r_1(\gamma)-r_0(\gamma)
=P_\gamma
\frac{\pi_0-F_\gamma}{\pi_0(1-F_\gamma)}.
\label{eq:persistence_gap}
\end{equation}
}
\end{enumerate}

\end{proposition}

{
Equation~\eqref{eq:conditional_var} distinguishes two
sources of variability in the aggregated e-values.
The first term captures the variability of the conditional
mean across data sets, whereas the second arises from
knockoff randomization and decreases at rate $1/M$.
Thus, increasing $M$ stabilizes the evidence for each
feature around its own conditional mean, while
heterogeneity across features may persist even within
the same group.

Under the large-$p$ approximation in Proposition~\ref{prop:population_evalue}(iii),
the conditional mean of the leading term is $a_\gamma q_j$.
This provides a direct connection between the persistence
of selection across knockoff realizations and the
magnitude of the aggregated e-values. We next examine
how this mechanism affects strong and weak signals.
}

\begin{remark}[Strong signals: separation and false-discovery reduction]
\label{rem:strong_signal}

To illustrate the effect of aggregation, we focus on the leading term
$\widetilde e_j^{\mathrm{avg}}$ in Proposition~\ref{prop:population_evalue}(iii).
Its conditional mean is $a_\gamma q_j$. Consider a null feature $i$ and
a signal $j$ with $q_i<q_j$. For any threshold $t$ fixed given
$\mathcal D$ such that $a_\gamma q_i<t<a_\gamma q_j$,
Hoeffding's inequality gives
\[
 \begin{aligned}
 \Pr(\widetilde e_i^{\mathrm{avg}}\geq t\mid\mathcal D)
 &\leq \exp\{-2M(t/a_\gamma-q_i)^2\},\\
 \Pr(\widetilde e_j^{\mathrm{avg}}\geq t\mid\mathcal D)
 &\geq 1-\exp\{-2M(q_j-t/a_\gamma)^2\}.
 \end{aligned}
\]
At the midpoint $t=a_\gamma(q_i+q_j)/2$, the probability that the null
reaches $t$ and the probability that the signal falls below $t$ are
each bounded by $\exp\{-M(q_j-q_i)^2/2\}$. 

Now suppose $r_0(\gamma)<r_1(\gamma)$ and take the population midpoint
$t_\gamma=(\mu_{0,\gamma}+\mu_{1,\gamma})/2$.
For nulls with $q_i\leq r_0(\gamma)$ and signals with
$q_j\geq r_1(\gamma)$, the corresponding error probabilities are at most
\[
 \exp\!\left\{-\frac{M}{2}[r_1(\gamma)-r_0(\gamma)]^2\right\}.
\]
By~\eqref{eq:persistence_gap}, higher single-run power widens the
gap $r_1(\gamma)-r_0(\gamma)$ for fixed $\pi_0$ and $F_\gamma<\pi_0$.
\end{remark}

\begin{remark}[Weak signals: conservativeness and power loss]
\label{rem:weak_signal}
A weak signal may occasionally receive a large e-value. For any
threshold $t$ fixed given $\mathcal D$ with $t>a_\gamma q_j$, the
same argument gives
\[
 \Pr(\widetilde e_j^{\mathrm{avg}}\geq t\mid\mathcal D)
 \leq \exp\{-2M(t/a_\gamma-q_j)^2\}.
\]
Thus averaging can attenuate weak signals along with unstable false
selections. When $\alpha_{\mathrm{kn}}<\alpha_{\mathrm{eBH}}$, the
more stringent internal threshold can also lead to empty runs even
when a single run at $\alpha_{\mathrm{eBH}}$ detects some signals.

\end{remark}

{
For fixed $p$ and $\alpha_{\mathrm{kn}}$, conditional on
$\mathcal D$, the strong law gives
$e_j^{\mathrm{avg}}\to\nu_j$ almost surely as $M\to\infty$.
If $k$ features each satisfy
$\nu_j>p/(\alpha_{\mathrm{eBH}}k)$, the e-BH procedure
eventually selects all $k$ almost surely.
}Persistent strong signals are reinforced relative to unstable null discoveries, which can substantially reduce false discoveries with little power loss. {
Moreover, signals that are occasionally missed in individual
runs may become consistently detectable after aggregation
if their limiting e-values satisfy the e-BH rejection
criterion described above. This can even lead to improved
power in certain settings.
} In contrast, weak signals may themselves be insufficiently persistent and are consequently attenuated by the same aggregation mechanism, leading to conservative FDR and, in extreme cases, nearly zero power.

\subsection{Extension to multiple knockoffs}\label{sec:mvn}

The GhostKnockoff with multiple-knockoff framework \parencite{heGhostKnockoffInferenceEmpowers2022} extends the standard construction by generating several knockoff copies for each feature, with the goal of improving stability and power. Our e-value-based aggregation approach naturally extends to this setting.

Suppose that {$K$} knockoff copies are constructed. For each feature $j \in \{1, \dots, p\}$ and each index $k \in \{0, 1, \dots, K\}$, let $T_j^{k}$ denote the feature importance statistic, where $k=0$ corresponds to the original feature and $k \ge 1$ corresponds to its knockoff copies. {Let
$
    T_j^{(0)}\geq T_j^{(1)}\geq\cdots\geq T_j^{(K)}
$
denote the corresponding order statistics in decreasing order.} In this work, we take $T_j^{(k)}$ to be squared $Z$-scores, although other choices are possible.

Following \textcite{heGhostKnockoffInferenceEmpowers2022}, define
\begin{equation}
\kappa_j = \arg\max_{0 \le k \le K} T_j^{k}, \quad 
\tau_j = T_j^{(0)} - \mathrm{median}_{1 \le k \le K} T_j^{(k)}.
\end{equation}
Here, $\kappa_j$ denotes the index attaining the largest importance statistic: $\kappa_j=0$ indicates that the original feature has the largest score, whereas $\kappa_j\ge1$ indicates that one of its knockoff copies does. {The quantity $\tau_j$ measures the gap between the largest
score and the median of the remaining scores. When a
knockoff wins, the original score is included among the
remaining scores used to compute the median.}

The knockoff filter threshold is defined as
\begin{equation}
\tau = \min \left\{
t > 0 :
\frac{\frac{1}{K} + \frac{1}{K} \sum_{j=1}^p \mathbb{I}\{\kappa_j \ge 1, \, \tau_j \ge t\}}
{\sum_{j=1}^p \mathbb{I}\{\kappa_j = 0, \, \tau_j \ge t\} \vee 1}
\le \alpha_{\mathrm{kn}}
\right\}.
\end{equation}

Based on this construction, we define the corresponding e-values as
\begin{equation}
e_j = 
p \cdot 
\frac{\mathbb{I}\{\kappa_j = 0, \, \tau_j \ge \tau\}}
{\frac{1}{K} + \frac{1}{K} \sum_{i=1}^p \mathbb{I}\{\kappa_i \ge 1, \, \tau_i \ge \tau\}}.
\end{equation}

As in the single-knockoff case, we repeat the multiple-knockoff construction independently across several runs and aggregate the resulting e-values by averaging. The final selection is obtained by applying the e-BH procedure to the aggregated e-values.

This extension combines two complementary sources of stabilization: multiple knockoff copies within each run and e-value aggregation across runs. As a result, it provides an additional layer of robustness to covariance misspecification and stochastic variability in knockoff generation.

\section{Simulations}\label{sec:sim}

In this section, we conduct extensive Monte Carlo simulations to evaluate the finite-sample performance of the proposed e-GhostKnockoff framework and compare it against the original GhostKnockoff procedure. Our primary focus is to investigate the FDR control and statistical power across various signal amplitudes, as well as to assess the robustness of our method when the covariance matrix is estimated from data.

\subsection{Data Generation Process}

We generate synthetic data to mimic high-dimensional settings with correlated features. For each replication, we simulate a design matrix $\mathbf{X} \in \mathbb{R}^{n \times p}$ with $n = 600$ and $p = 200$, where each row is drawn independently from $\mathcal{N}(\mathbf{0}, \mathbf{\Sigma})$. The covariance matrix $\mathbf{\Sigma}$ follows an AR(1) structure with entries $\Sigma_{i,j} = \rho^{|i-j|}$ and $\rho = 0.5$.

The continuous response vector $\mathbf{Y} \in \mathbb{R}^n$ is generated according to a linear model
\begin{equation}
    \mathbf{Y} = \mathbf{X}\boldsymbol{\beta} + \boldsymbol{\epsilon}, \quad \boldsymbol{\epsilon} \sim \mathcal{N}(\mathbf{0}, \mathbf{I}_n),
\end{equation}
where $\mathbf{I}_n$ is the $n \times n$ identity matrix. The true coefficient vector $\boldsymbol{\beta} \in \mathbb{R}^p$ is designed to be sparse. We randomly select $s = 50$ relevant features to form the true active set $\mathcal{S}^\star$. For each relevant feature $j \in \mathcal{S}^\star$, its effect size is set to $\beta_j = \pm A$ with equal probability, where $A$ denotes the signal amplitude. For null features $j \notin \mathcal{S}^\star$, we set $\beta_j = 0$. 

We compute marginal summary statistics $\mathbf{Z} = \mathbf{X}^\top \mathbf{Y}$. All summary-statistics-based methods are provided only with $\mathbf{Z}$, the covariance matrix $\mathbf{\Sigma}$ (or its estimate), and $\|\mathbf{Y}\|_2$, without access to individual-level data. For GK-SqrtLasso and GK-Lassomax, we also supply
$\bfX^\top \bfX$.

\subsection{Method Compared}
 
We consider a range of feature importance statistics within the GhostKnockoff framework, including \textit{GK-sqrtlasso} , \textit{GK-lassomax}, \textit{GK-pseudolasso}, \textit{SuSiE-RSS} and \textit{GK-marginal}, and an oracle benchmark \textit{KF-cvlasso} based on individual-level data.

For each base method, we compare two frameworks:
\begin{enumerate}
    \item \textbf{Original GhostKnockoff:} 
    a single knockoff realization;
    \item \textbf{e-GhostKnockoff (proposed):} 
    aggregation over $M=20$ independent knockoff realizations via e-values.
\end{enumerate}

\subsection{Implementation Details}

The target FDR level is set to $\alpha = 0.2$ for the standard GhostKnockoff procedure. For e-GhostKnockoff, we apply the e-BH procedure at level $\alpha_{\mathrm{eBH}} = 0.2$ and use an internal knockoff threshold $\alpha_{\mathrm{kn}} = 0.1$, following the recommendation $\alpha_{\mathrm{eBH}}/\alpha_{\mathrm{kn}}=2$ in \textcite{renDerandomisedKnockoffsLeveraging2024}. We conduct sensitivity analysis for the choice of the ratio in Section~\ref{sec:alphakn}.

We evaluate performance using empirical FDR and power over {$R=50$} independent replications. Let $\hat{\mathcal{S}}^{(r)}$ denote the selected set in the $r$-th replication and $\mathcal{S}^\star$ the true relevant feature set. We calculate the average empirical FDR and power as
$$
\mathrm{FDR} = \frac{1}{R}\sum_{r=1}^R\left[\frac{|\hat{\mathcal{S}}^{(r)} \setminus \mathcal{S}^\star|}{|\hat{\mathcal{S}}^{(r)}| \vee 1}\right],\quad 
\mathrm{Power} = \frac{1}{R}\sum_{r=1}^R\left[\frac{|\hat{\mathcal{S}}^{(r)} \cap \mathcal{S}^\star|}{|\mathcal{S}^\star|}\right].
$$

\subsection{Experimental Scenarios}\label{sec:sim_estimated_cov}

To thoroughly investigate the methods, we design two distinct experimental settings:

\vspace{0.2cm}
\noindent\textbf{Experiment 1: Exact Covariance Matrix under Varying Signal Strengths.} \\
In the first setting, we provide the algorithms with the exact true covariance matrix $\mathbf{\Sigma}$. We vary the signal amplitude $A \in \{1.0, 1.5, \dots, 5.0\}$ to observe how the methods perform transitioning from a weak-signal to a strong-signal regime.

\vspace{0.2cm}
\noindent\textbf{Experiment 2: Robustness to Covariance Misspecification.} \\
In practical applications such as GWAS, the true LD matrix $\mathbf{\Sigma}$ is never perfectly known and must be estimated from a reference panel. As emphasized by \textcite{zouFinemappingSummaryData2022}, discrepancies between the reference-based estimate and the true in-sample LD are inevitable. A standard strategy to improve the consistency of the estimated covariance matrix is to apply ridge regularization. To mimic this reality, the algorithms in this setting are provided with a regularized empirical estimate $\hat{\mathbf{\Sigma}} = \frac{1}{n} \mathbf{X^\top} \mathbf{X} + \gamma \mathbf{I_p}$, where we initially set a small ridge penalty $\gamma = 10^{-6}$ to ensure strict positive definiteness. 

While many previous summary-data methods fix this regularization parameter at an arbitrarily small value, \textcite{zouFinemappingSummaryData2022} highlighted its critical role and introduced an innovative approach to estimate it dynamically from the data by maximizing the null likelihood. Motivated by this insight, we recognize that the choice of the regularization parameter $\gamma$ fundamentally influences the variable selection performance. Therefore, in addition to our main evaluation, we explicitly investigate the sensitivity of the knockoff frameworks to this regularization level; detailed experimental results illustrating the impact of varying $\gamma$ on statistical power and FDR will be presented later in Section \ref{sec:sim_regularization}. 
Furthermore, because covariance misspecification errors are more severely amplified when the true signals are strong, we elevate the signal amplitude range to $A \in \{4.0, 4.5, \dots, 8.0\}$ in this primary setting. This extreme environment allows us to rigorously investigate whether the proposed e-GhostKockoff aggregation can provide superior robustness against an imperfect $\mathbf{\hat{\Sigma}}$ compared to single-knockoff generation.

\subsection{Results}\label{sec:results}

\subsubsection{Sensitivity Analysis on $\alpha_{\text{kn}}$}\label{sec:alphakn}

\begin{figure}[H]
    \centering
    \includegraphics[width=1.0\linewidth]{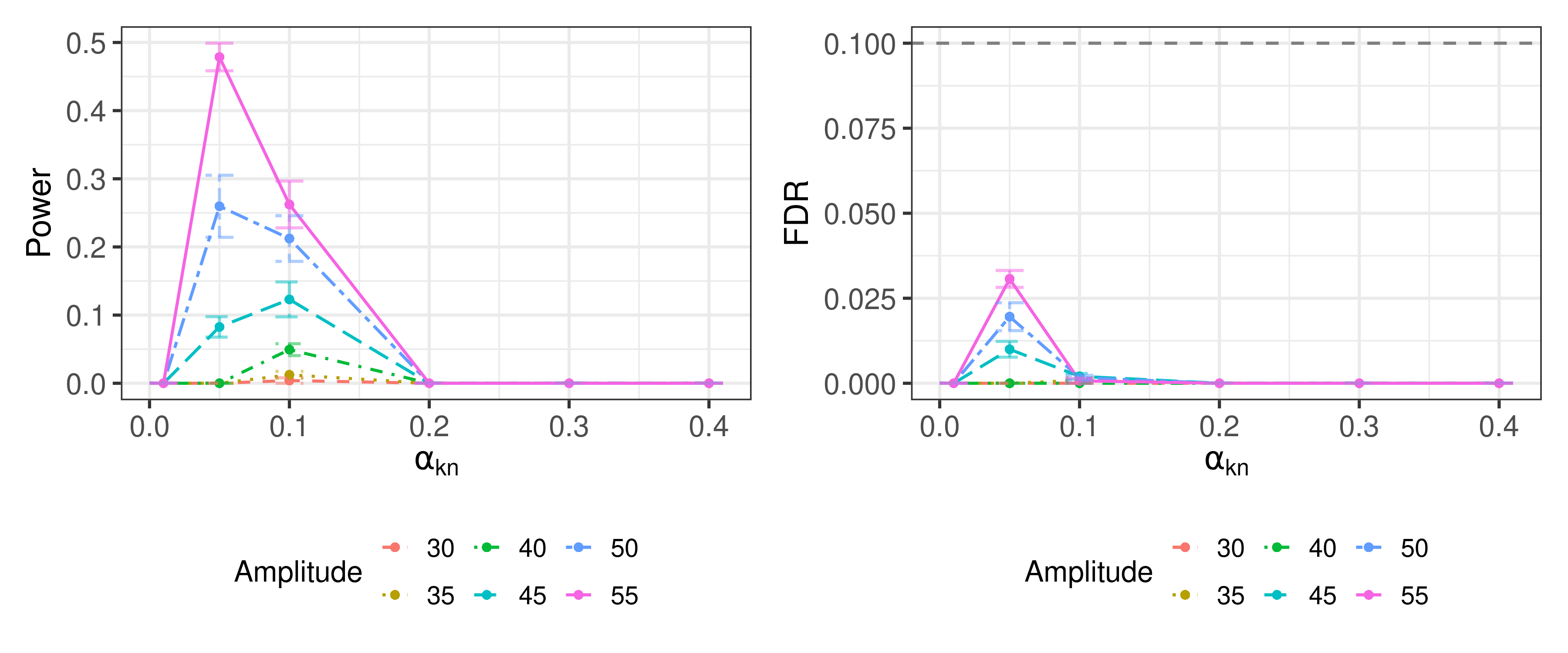} 
    \caption{
    \textbf{Sensitivity of e-GhostKnockoff performance to the internal threshold $\alpha_{\text{kn}}$.} Empirical power (left) and FDR (right) are evaluated across a grid of $\alpha_{\text{kn}}$ values and varying signal amplitudes, with a fixed target level $\alpha_{\mathrm{eBH}} = 0.1$. Points represent averages over simulation replications, and error bars indicate $\pm$ one standard error. The recommended choice $\alpha_{\text{kn}} = 0.05$ performs well in the strong-signal regime, while slightly larger values (e.g., $\alpha_{\text{kn}} = 0.1$) can yield higher power at moderate signal strengths. Across all settings, the empirical FDR remains below the nominal level.
    }
    \label{fig:ekn_performance}
\end{figure}

We first examine the sensitivity of the proposed method to the choice of $\alpha_{\mathrm{kn}}$. Figure~\ref{fig:ekn_performance} shows that the commonly recommended ratio $\alpha_{\mathrm{eBH}} / \alpha_{\mathrm{kn}} = 2$ does not yield uniformly optimal performance across signal regimes. In particular, this choice performs well in high-amplitude settings, while larger values of $\alpha_{\mathrm{kn}}$ can lead to improved power at moderate signal strengths. These findings suggest that the optimal choice of $\alpha_{\mathrm{kn}}$ depends on the underlying signal amplitude. For simplicity, we adopt $\alpha_{\mathrm{kn}} = \alpha_{\mathrm{eBH}} / 2$ in the subsequent experiments.

\subsubsection{Performance with Known Covariance}

\begin{figure}[H]
    \centering
    \includegraphics[width=1.0\linewidth]{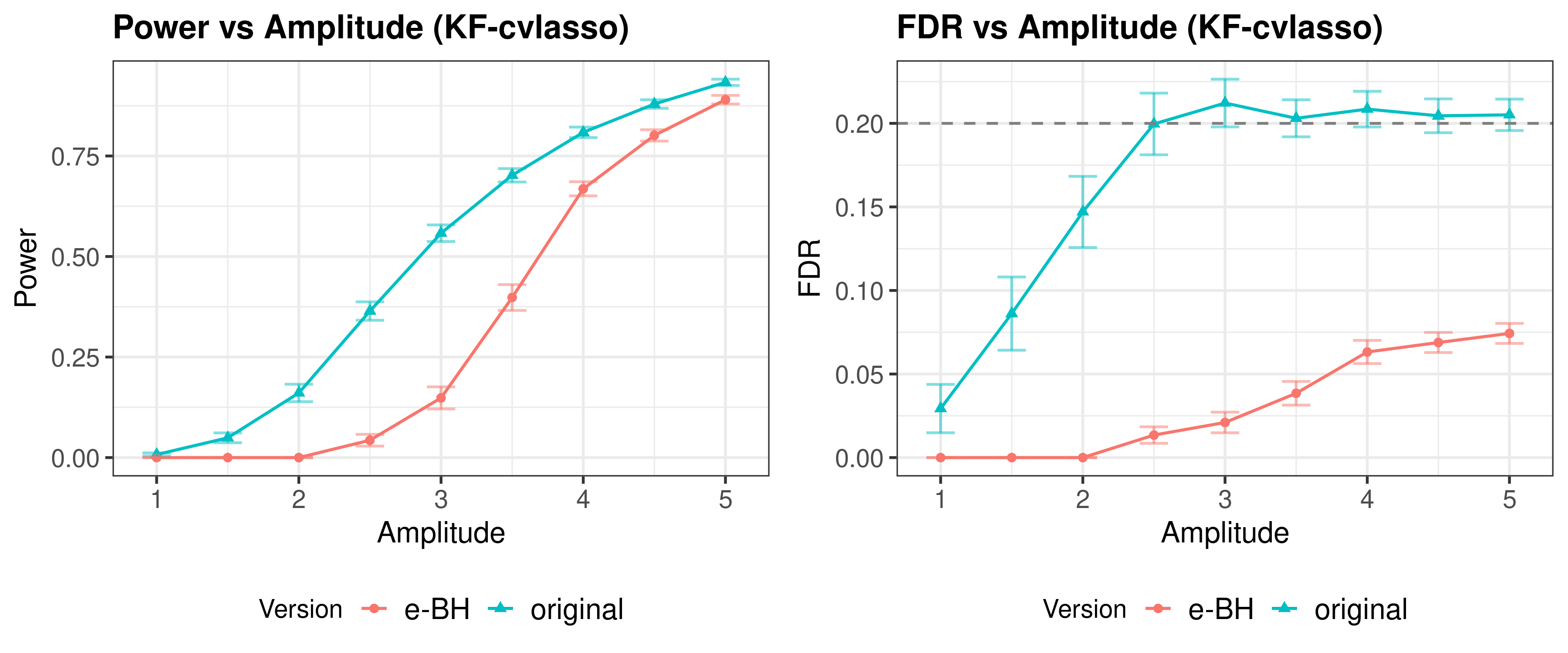}
    \caption{
    \textbf{Performance of KF-cvlasso with known true covariance.} Empirical power (left) and FDR (right) are shown as functions of the signal amplitude. Points represent averages over simulation replications, and error bars indicate $\pm$ one standard error. The e-BH framework (red) and the original procedure (blue) are compared across varying signal strengths.
    }
    \label{fig:cvlasso_known_cov}
\end{figure}

\begin{figure}[H]
    \centering
    \includegraphics[width=1.0\linewidth]{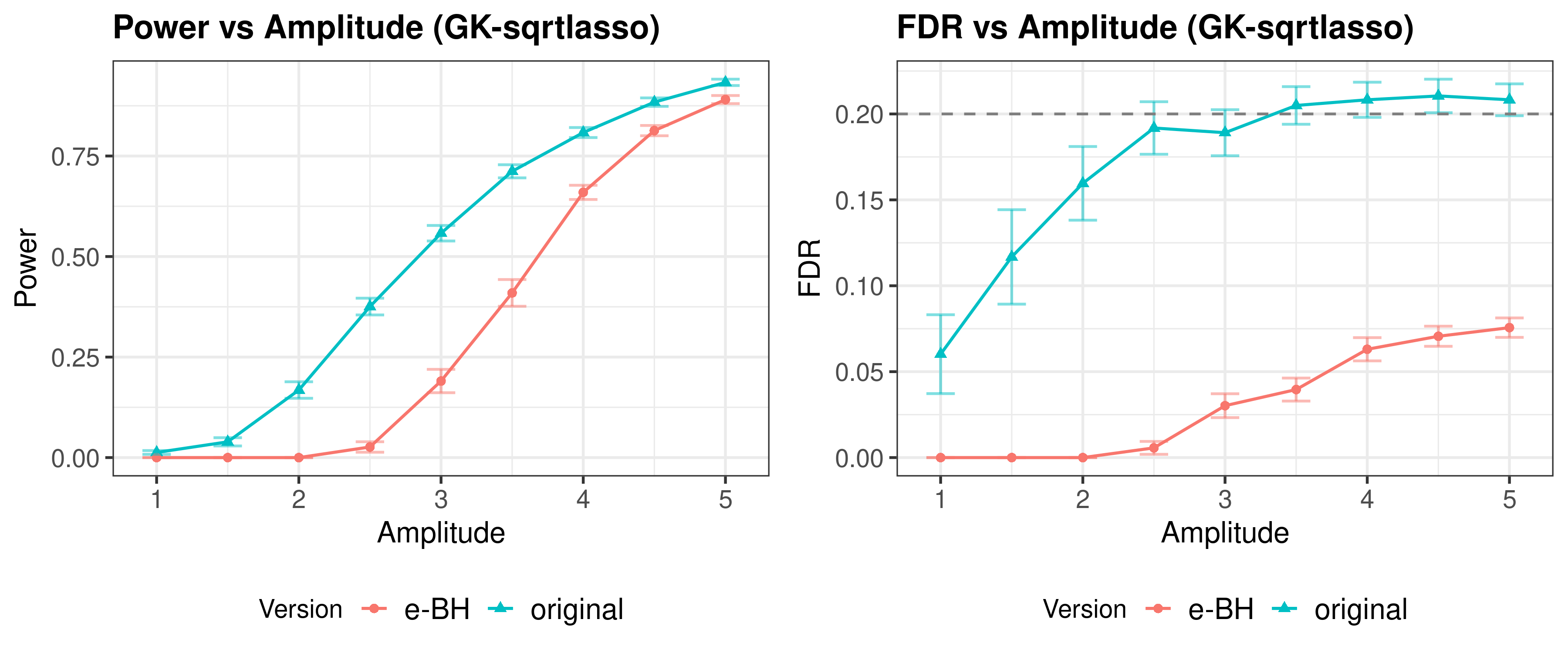} 
    \caption{
    \textbf{Performance of GK-sqrtlasso with known true covariance.} Empirical FDR (top) and power (bottom) are shown as functions of the signal amplitude. Points represent averages over simulation replications, and error bars indicate $\pm$ one standard error. The e-GhostKnockoff framework (red) and the original GhostKnockoff procedure (blue) are compared across varying signal strengths.}
    \label{fig:sqrtlasso_known_cov}
\end{figure}

Figures~\ref{fig:cvlasso_known_cov} and \ref{fig:sqrtlasso_known_cov} report empirical Power and FDR for KF-cvlasso and GK-sqrtlasso under the ideal setting where the true covariance matrix $\mathbf{\Sigma}$ is known. The results are shown across signal amplitudes $A \in [1,5]$.

For both methods, the empirical FDR of the single-run
procedure approaches the nominal level $\alpha=0.2$
as the signal strength increases.
{The slight exceedances observed at larger
signal amplitudes are consistent with Monte Carlo
variability arising from the finite number of simulation
replications ($R=50$).}

In contrast, the e-GhostKnockoff framework exhibits
a more conservative profile at low signal strengths,
with lower empirical FDR and reduced power.
As the signal amplitude increases, its power approaches
that of the single-run procedure, while its empirical
FDR remains well below the nominal level.

These patterns are consistent across both KF-cvlasso and GK-sqrtlasso, indicating that the benefits of e-value aggregation are not tied to a specific choice of feature importance statistics.

While our experimental framework evaluates a broad set of base algorithms (including \textit{GK-lassomax}, \textit{GK-pseudolasso}, \textit{susie}, and \textit{GK-marginal}), the main text focuses on results from \textit{KF-cvlasso} and \textit{GK-sqrtlasso}. These two estimators are highlighted because they exhibit particularly clear performance differences between the standard and e-GhostKnockoff procedures. The remaining methods show qualitatively similar trends; for brevity, their detailed results and corresponding figures are presented in Appendix~\ref{appendix:additional_results}.

\subsubsection{Performance under Estimated Covariance}\label{sec:sim_cov_impact}

\begin{figure}[H]
    \centering
    \includegraphics[width=0.9\linewidth]{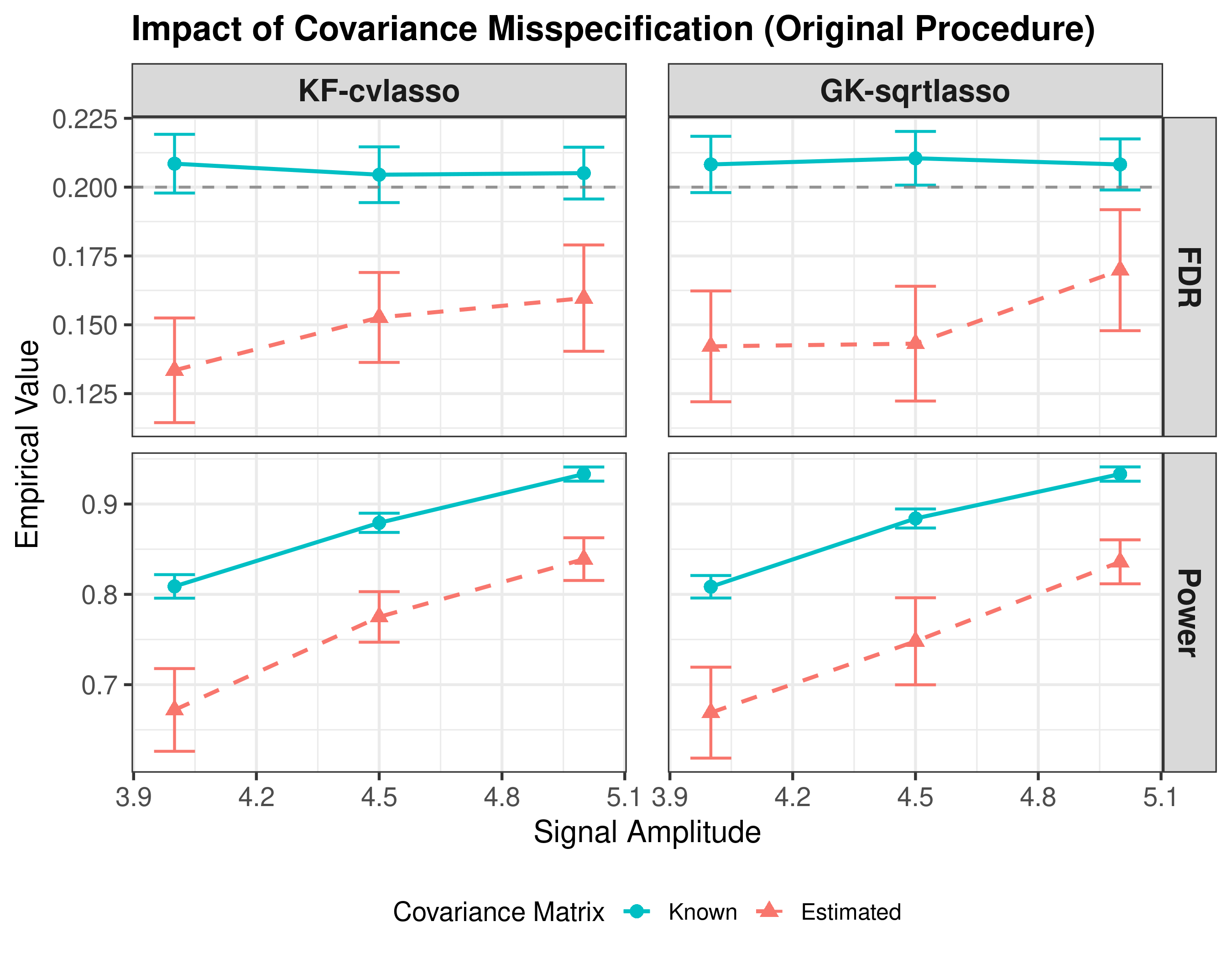}
    \caption{
    \textbf{Impact of covariance misspecification on the original procedure.} Empirical power (left) and FDR (right) are compared between known ($\mathbf{\Sigma}$, blue) and estimated ($\hat{\mathbf{\Sigma}}$, red) covariance matrices for KF-cvlasso and GK-sqrtlasso. Points represent averages over simulation replications, and error bars indicate $\pm$ one standard error. Using the estimated covariance matrix leads to reduced power and less stable FDR relative to the known covariance setting.
    }
    \label{fig:cov_impact_ori}
\end{figure}

\begin{figure}[H]
    \centering
    \includegraphics[width=0.9\linewidth]{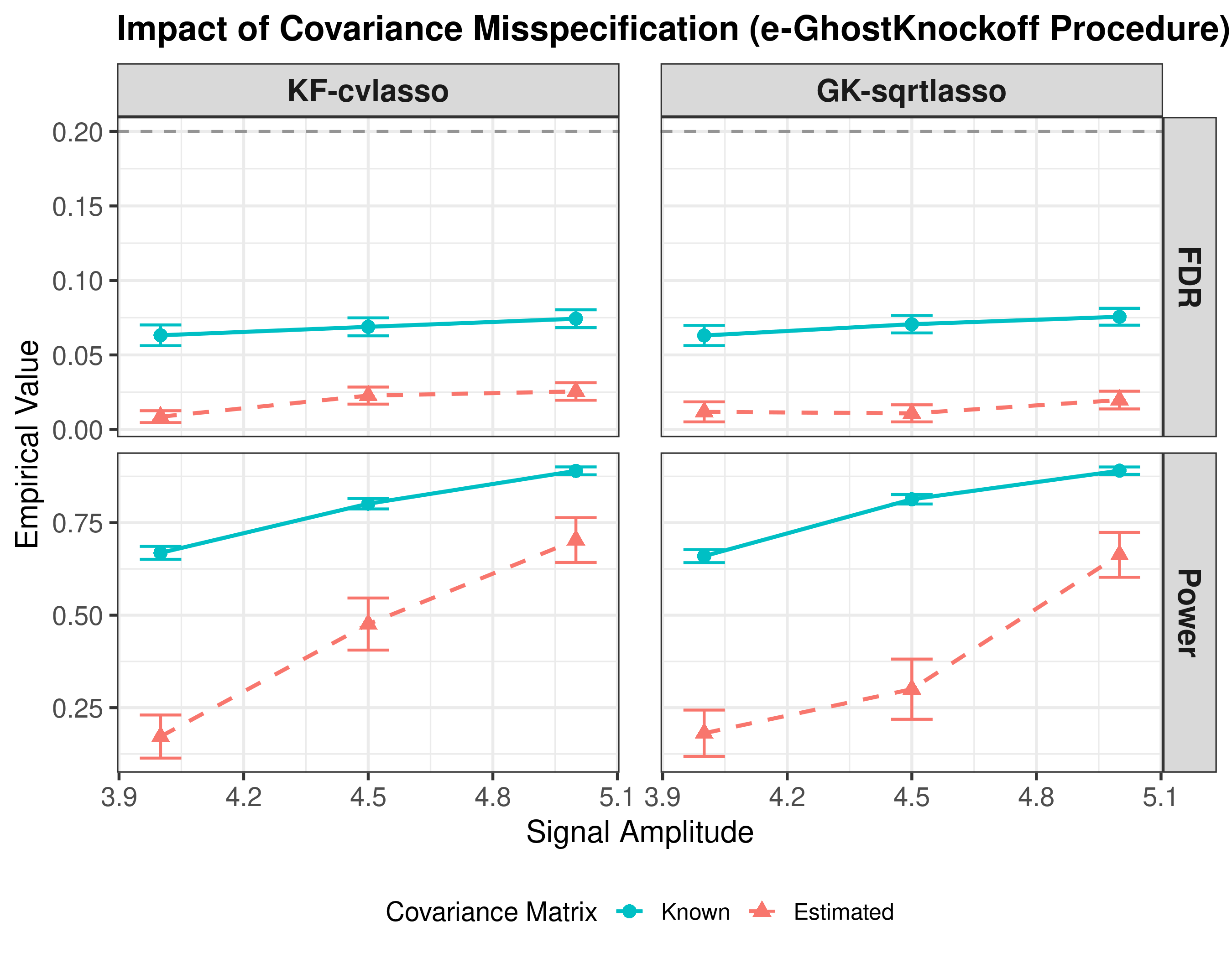}
    \caption{
    \textbf{Impact of covariance misspecification on the e-GhostKnockoff framework.} Empirical power (left) and FDR (right) are shown under estimated covariance. Points represent averages over simulation replications, and error bars indicate $\pm$ one standard error. Under covariance perturbations, the e-GhostKnockoff framework maintains low and stable FDR across all settings. While power is reduced in the moderate signal regime, it increases with signal strength, indicating robustness to covariance misspecification.
    }
    \label{fig:cov_impact_ebh}
\end{figure}

We next evaluate the impact of covariance misspecification by replacing $\mathbf{\Sigma}$ with a regularized empirical estimate $\hat{\mathbf{\Sigma}}$. Figures~\ref{fig:cov_impact_ori} and \ref{fig:cov_impact_ebh} compare performance under exact and estimated covariance for $A \in [4.0,5.0]$.

Under covariance misspecification, the standard GhostKnockoff procedure exhibits a noticeable degradation in performance. In particular, statistical power is reduced across all amplitudes, and the empirical FDR becomes less stable relative to the nominal level. These observations suggest that inaccuracies in $\hat{\mathbf{\Sigma}}$ can adversely affect the reliability of knockoff-based inference.

In contrast, the e-GhostKnockoff framework maintains stable FDR control under the same conditions, with empirical FDR remaining consistently low. While the power is initially reduced due to the combined effects of aggregation and covariance noise, the method retains robustness against false discoveries.

\subsubsection{High-Amplitude Regime under Misspecification}\label{sec:sim_high_amplitude}

\begin{figure}[H]
    \centering
    \includegraphics[width=1.0\linewidth]{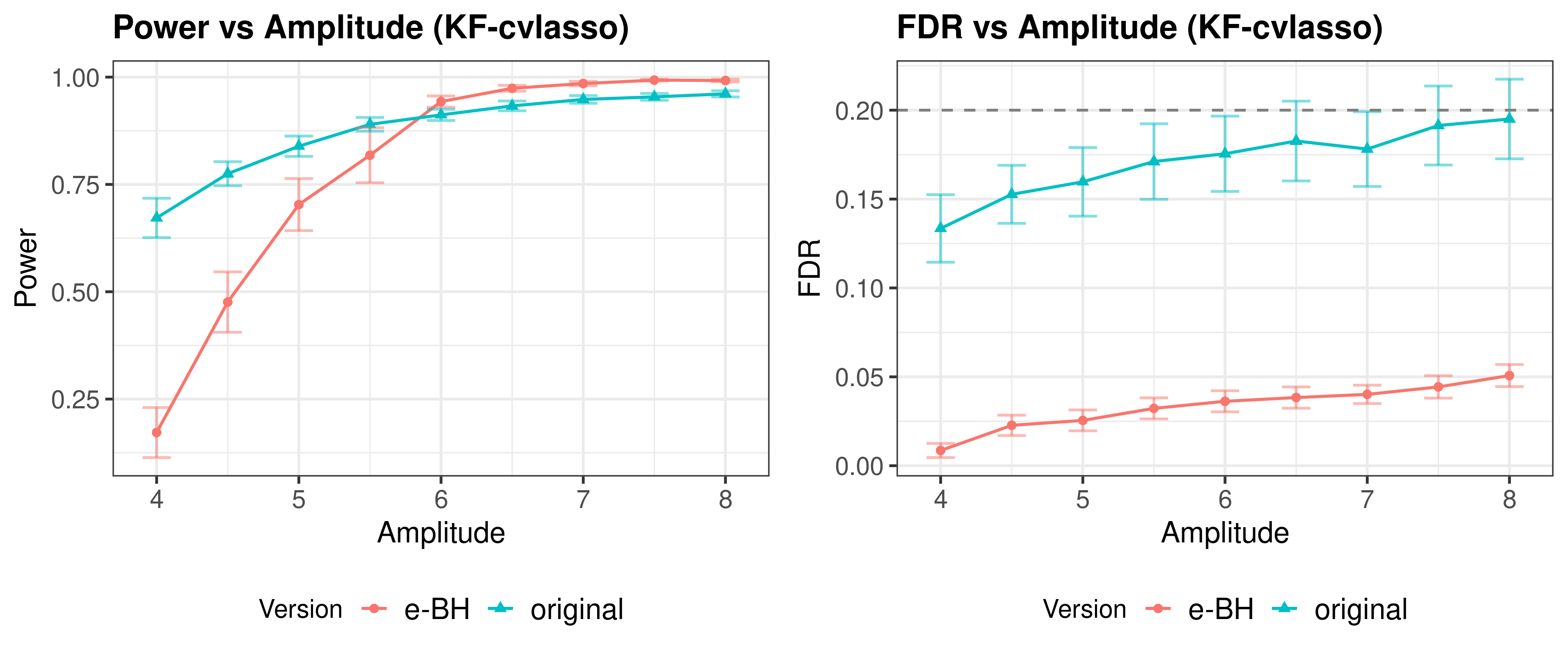}
    \caption{
    \textbf{Performance of KF-cvlasso under estimated covariance ($A \in [4, 8]$).} Empirical power (left) and FDR (right) are shown as functions of the signal amplitude. Points represent averages over simulation replications, and error bars indicate $\pm$ one standard error. The e-GhostKnockoff framework (red) maintains consistently lower FDR across the entire range of $A$. As the signal strength increases ($A \gtrsim 6$), it also achieves higher power than the original GhostKnockoff procedure (blue).
    }
    \label{fig:cvlasso_estimated_cov}
\end{figure}

\begin{figure}[H]
    \centering
    \includegraphics[width=1.0\linewidth]{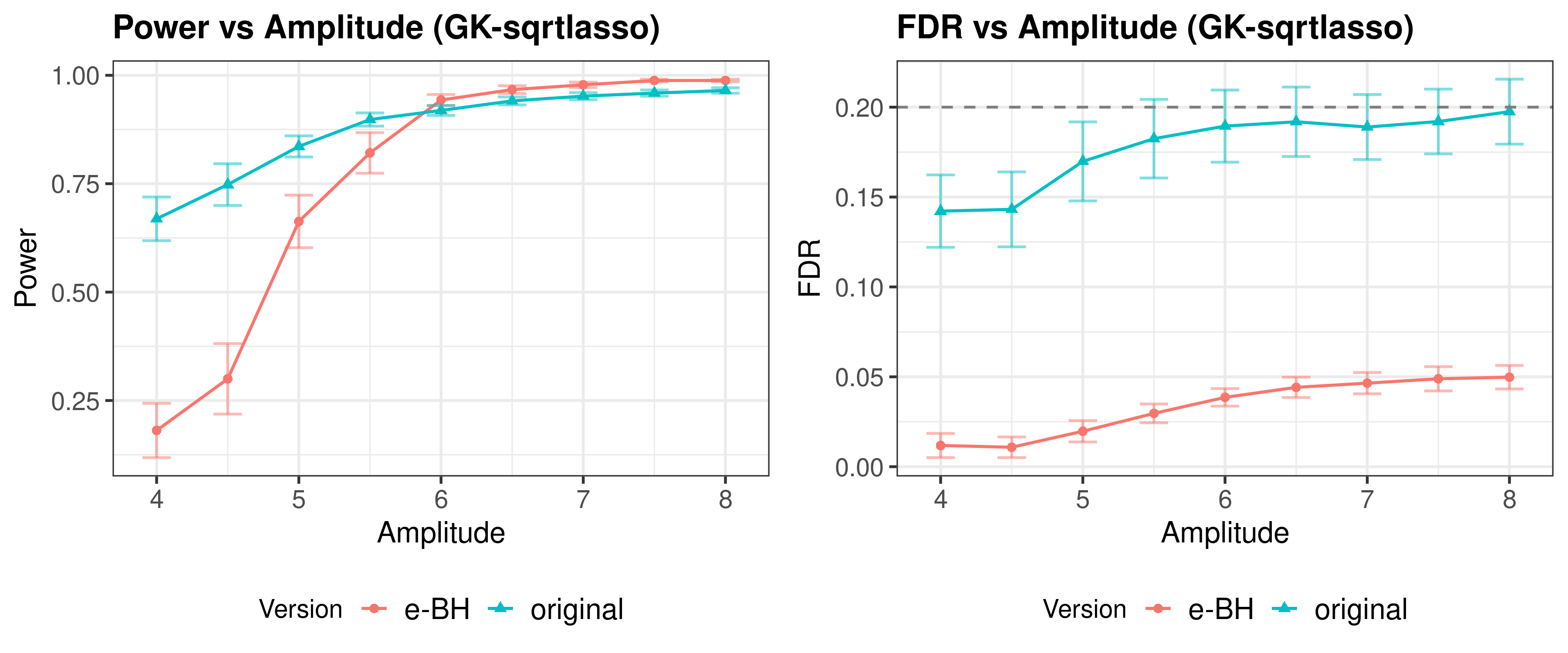}
    \caption{
    \textbf{Performance of GK-sqrtlasso under estimated covariance ($A \in [4, 8]$).} Empirical power (left) and FDR (right) are shown as functions of the signal amplitude. Points represent averages over simulation replications, and error bars indicate $\pm$ one standard error. The original GhostKnockoff procedure (blue) exhibits limited improvement in power as $A$ increases, while the e-GhostKnockoff framework (red) achieves substantially higher power at larger signal amplitudes. At the same time, e-GhostKnockoff maintains consistently lower FDR across the entire range of $A$.
    }
    \label{fig:sqrtlasso_estimated_cov}
\end{figure}

To further examine the behavior under strong signals, we extend the evaluation to $A \in [4.0, 8.0]$. Figures~\ref{fig:cvlasso_estimated_cov} and \ref{fig:sqrtlasso_estimated_cov} summarize the results.

In this regime, the standard GhostKnockoff procedure shows limited improvement in power as $A$ increases, suggesting that covariance misspecification continues to hinder detection of strong signals. At the same time, its empirical FDR remains close to the nominal level.

The e-GhostKnockoff framework displays a different trend. Although conservative at moderate signal levels, its power increases substantially as $A$ grows, eventually matching or exceeding that of the standard method. Importantly, this gain in power is achieved while maintaining consistently lower FDR. These results indicate that aggregation across multiple knockoff realizations can partially mitigate the effects of covariance misspecification and recover signal detection in high-signal settings.

\subsubsection{Sensitivity to Covariance Regularization}\label{sec:sim_regularization}

Finally, we investigate the sensitivity of both methods to the regularization parameter $\gamma$ in the estimated covariance matrix $\hat{\mathbf{\Sigma}} = \frac{1}{n}\mathbf{X}^\top \mathbf{X} + \gamma \mathbf{I}_p$. We vary $\gamma$ over a logarithmic grid from $10^{-6}$ to $10^{-1}$ and focus on the high-amplitude regime ($A \in \{7.0, 7.5, 8.0\}$).

For the standard GhostKnockoff procedure, increasing $\gamma$ leads to a noticeable increase in power but also induces substantial FDR inflation, particularly at larger values of $\gamma$. This suggests that aggressive regularization may distort the dependence structure and compromise the validity of knockoff inference.

In contrast, the e-GhostKnockoff framework exhibits stable performance across the entire range of $\gamma$. Power remains high even under strong regularization, while FDR stays well controlled. These findings highlight the robustness of the aggregation approach to tuning of the covariance estimator and suggest that it can reduce sensitivity to regularization choices in practice.

The performances for $A = 7.0$ and $A = 8.0$ exhibit similar trends and are available in the Appendix~\ref{appendix:additional_analysis}.

\begin{figure}[H]
    \centering
    \includegraphics[width=1\linewidth]{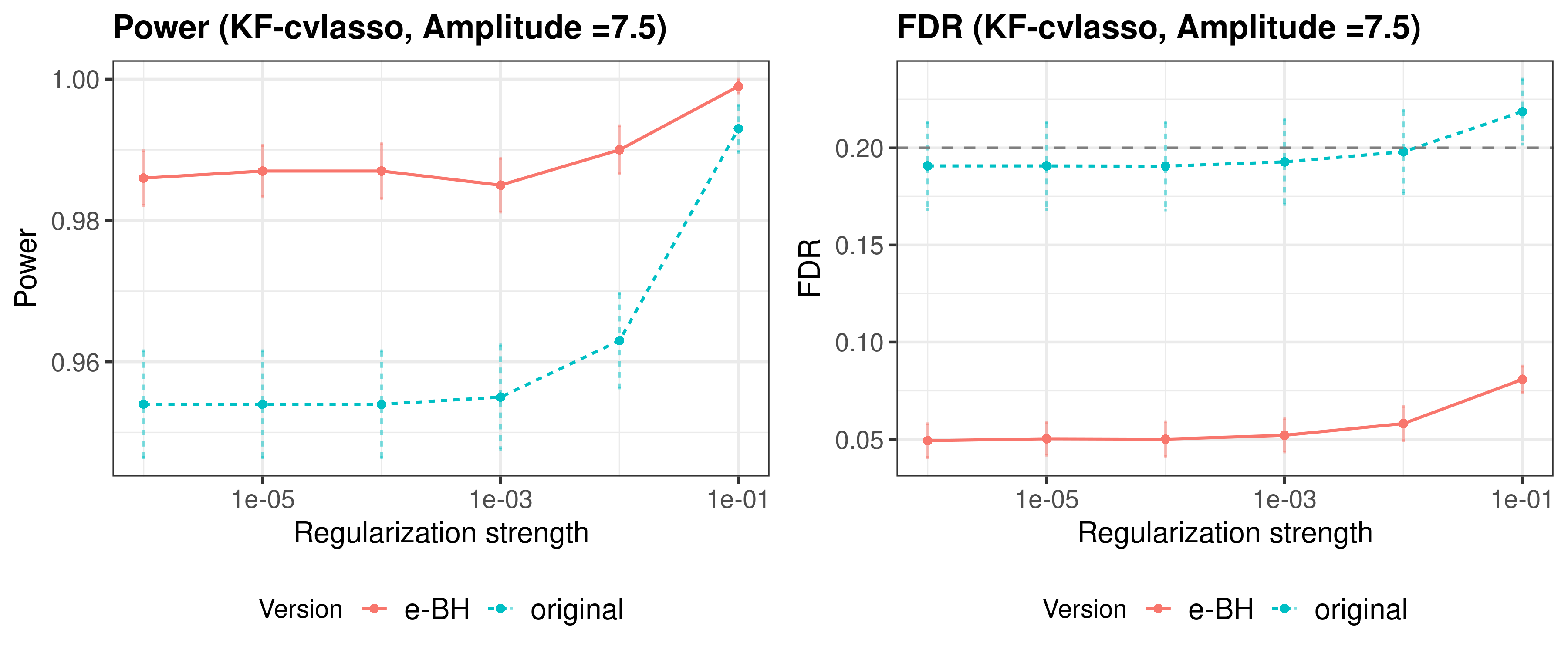}
    \caption{
    \textbf{Sensitivity to regularization strength ($\gamma$) at $A = 7.5$ for KF-cvlasso.} The x-axis shows the ridge penalty $\gamma\bfI$ applied to the estimated covariance matrix on a logarithmic scale. Points represent averages over simulation replications, and error bars indicate $\pm$ one standard error. As $\gamma$ increases, the original GhostKnockoff procedure (blue) exhibits increasing FDR, eventually exceeding the nominal level of 0.2. In contrast, the e-GhostKnockoff framework (red) maintains stable FDR control across all values of $\gamma$, while achieving consistently high power.
    }
    \label{fig:sensitivity_gamma_cvlasso}
\end{figure}

\begin{figure}[H]
    \centering
    \includegraphics[width=1\linewidth]{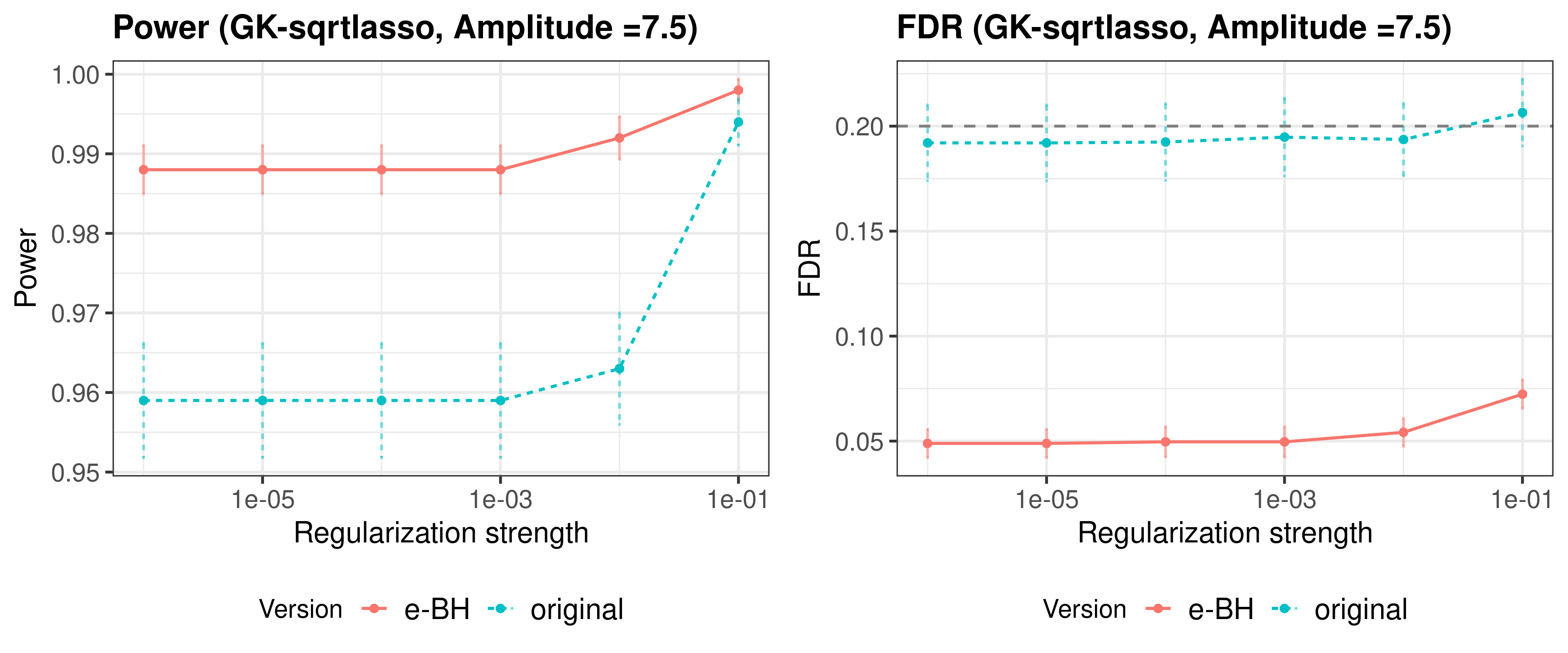} 
    \caption{
    \textbf{Sensitivity to regularization strength ($\gamma$) at $A = 7.5$ for GK-sqrtlasso.} The x-axis shows the ridge penalty $\gamma\bfI$ applied to the estimated covariance matrix on a logarithmic scale. Points represent averages over simulation replications, and error bars indicate $\pm$ one standard error. Consistent with the KF-cvlasso results, the e-GhostKnockoff framework (red) maintains stable FDR control across all values of $\gamma$ while achieving high power. In contrast, the original GhostKnockoff procedure (blue) exhibits increasing FDR under stronger regularization.
    }
    \label{fig:sensitivity_gamma_sqrtlasso}
\end{figure}

\subsubsection{Effect of the number of aggregation repetitions}
\label{sec:sim_M_curve}

To directly examine the aggregation mechanism, we fix the AR(1)
setting used throughout this section ($n=600$, $p=200$, $\rho=0.5$, and
$s=50$) and use the ridge-perturbed working covariance
$$
\widehat\Sigma_{\gamma}=
\frac{\Sigma+\gamma I_p}{1+\gamma},\qquad \gamma=0.5.
$$
{
Perturbing $\Sigma$ directly isolates the effect of ridge
regularization from the sampling variability of $X^\top X/n$.
Appendix~\ref{sec:additional_ridge_cov} relates $\gamma$ to the precision matrix error
$\delta$ defined in Section~\ref{sec:theory}. The population bound assumes a fixed or independently estimated working covariance and does
not directly cover the in-sample estimate $X^\top X/n+\gamma I_p$
used in Section~\ref{sec:sim_regularization}.
}

For each simulated data set, we compute the marginal summary
statistics and generate $M$ independent GhostKnockoff realizations
using the same working covariance $\widehat\Sigma_\gamma$.  For
$M=1$, we set
$
    \alpha_{\mathrm{kn}}
    =
    \alpha_{\mathrm{eBH}},
$
so that the e-value construction reduces to the corresponding
single-run knockoff$+$ procedure.  For $M>1$, we use
$
    \alpha_{\mathrm{kn}}
    =
    \alpha_{\mathrm{eBH}}/2,
$
and average the resulting knockoff e-values before applying e-BH at level $\alpha_{\mathrm{eBH}}$.

\begin{figure}[H]
\centering
\includegraphics[width=0.95\linewidth]
{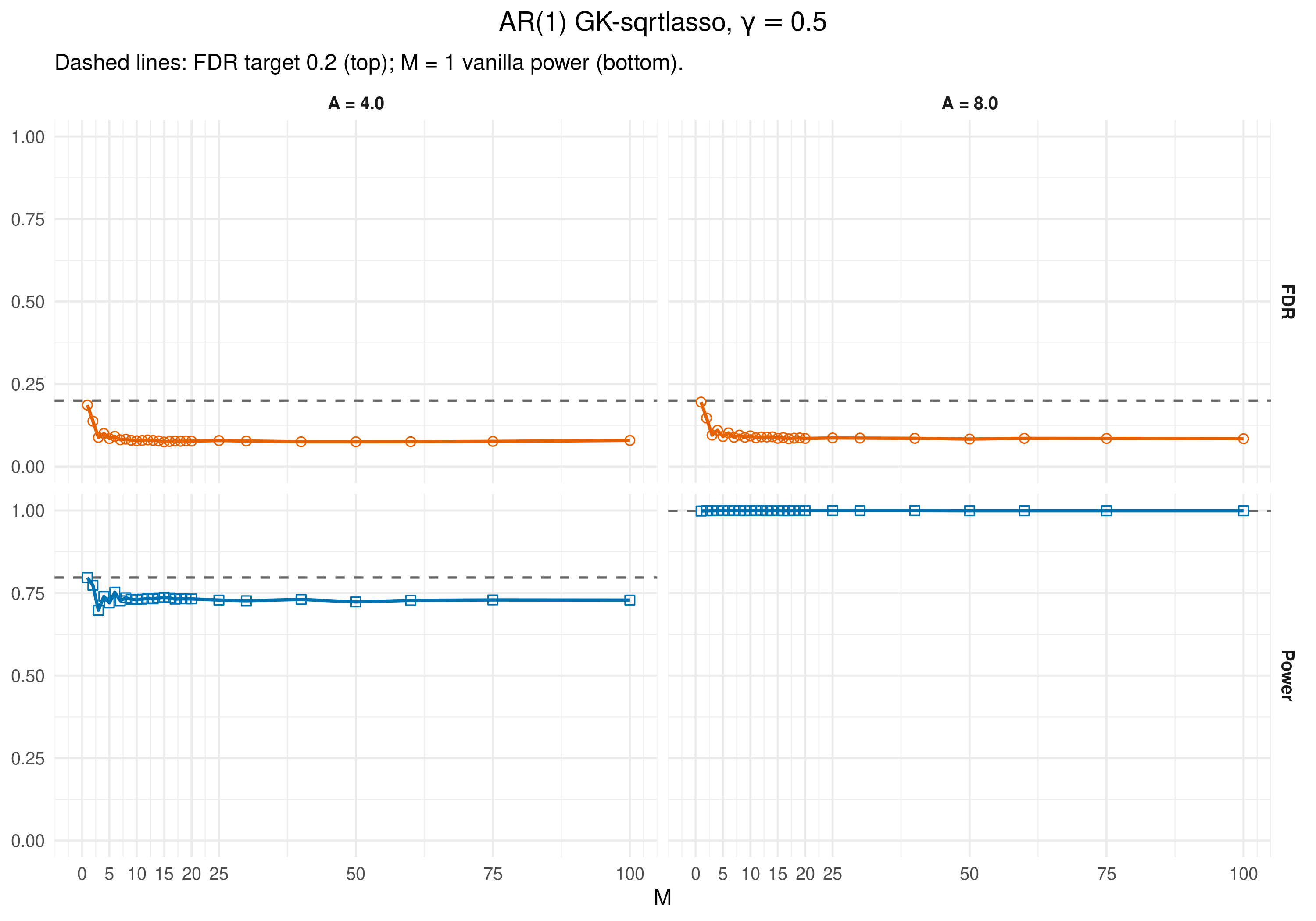}
\caption{Empirical FDR (top) and power (bottom) as a function of
the number of independent GhostKnockoff realizations under AR(1) covariance
misspecification ($\gamma=0.5$). The left and right columns correspond to $A=4.0$ and $A=8.0$, respectively. The horizontal line in the FDR panels is
the target level $0.2$; the horizontal line in the power panels is the
single-run ($M=1$) vanilla-knockoff power.}
\label{fig:M_curve_ar1_gamma05}
\end{figure}

In Figure~\ref{fig:M_curve_ar1_gamma05}, the aggregated procedure retains most of the single-run
power at $A=8$ and loses more power at $A=4$. The comparison of
$M=1$ with $M>1$ also changes $\alpha_{\mathrm{kn}}$. In the
block-equicorrelation experiments in Appendix~\ref{sec:additional_ridge_cov}, the curves
in Figures~\ref{fig:power_fdr_alongM_strong}--\ref{fig:power_fdr_alongM_weak} hold $\alpha_{\mathrm{kn}}=0.1$ fixed starting
at $M=1$. This allows us to examine the effect of increasing $M$
at a fixed internal level.

{
\noindent\textbf{Choosing $M$ and $\alpha_{\mathrm{kn}}$.}
Equation~\ref{eq:conditional_var} implies that quadrupling $M$ halves the conditional
standard deviation of each averaged e-value. We use $M=20$ in the
main simulations to balance this reduction against computational
cost. The choice $\alpha_{\mathrm{kn}}=\alpha_{\mathrm{eBH}}/2$
is a starting point. A more stringent internal level may leave
few signals with positive e-values. When weak signals are plausible,
we suggest comparing smaller values of $M$ and less stringent
internal levels in independent simulations reflecting the intended
application, then fixing both parameters before analyzing the study data.
}

\section{Real Data Analysis}\label{sec:real}

We illustrate the proposed e-GhostKnockoff procedure using a genome-wide association study (GWAS) dataset from the \texttt{GhostKnockoffGWAS} package tutorial\footnote{\texttt{\url{https://biona001.github.io/CITLasso/dev/man/examples/}}}. The analysis follows the standard workflow provided in the package, which enables knockoff-based inference using summary statistics.

The dataset consists of Z-scores for 35,855 SNPs based on 506,200 individuals, along with a corresponding linkage disequilibrium (LD) matrix. We apply both the GhostKnockoff procedure and the proposed e-GhostKnockoff method to this dataset.

\begin{figure}[H]
    \centering
    \includegraphics[width=0.9\textwidth]{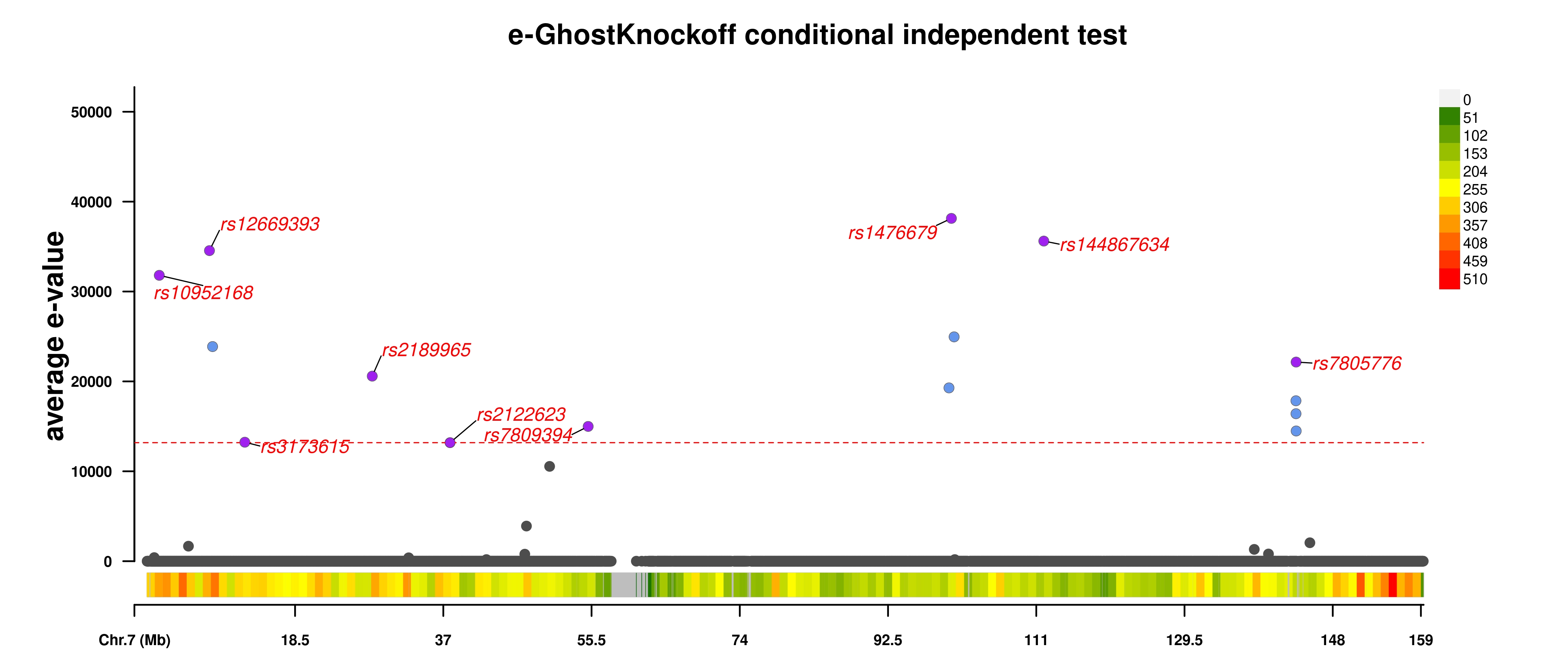}

    \includegraphics[width=0.9\linewidth]{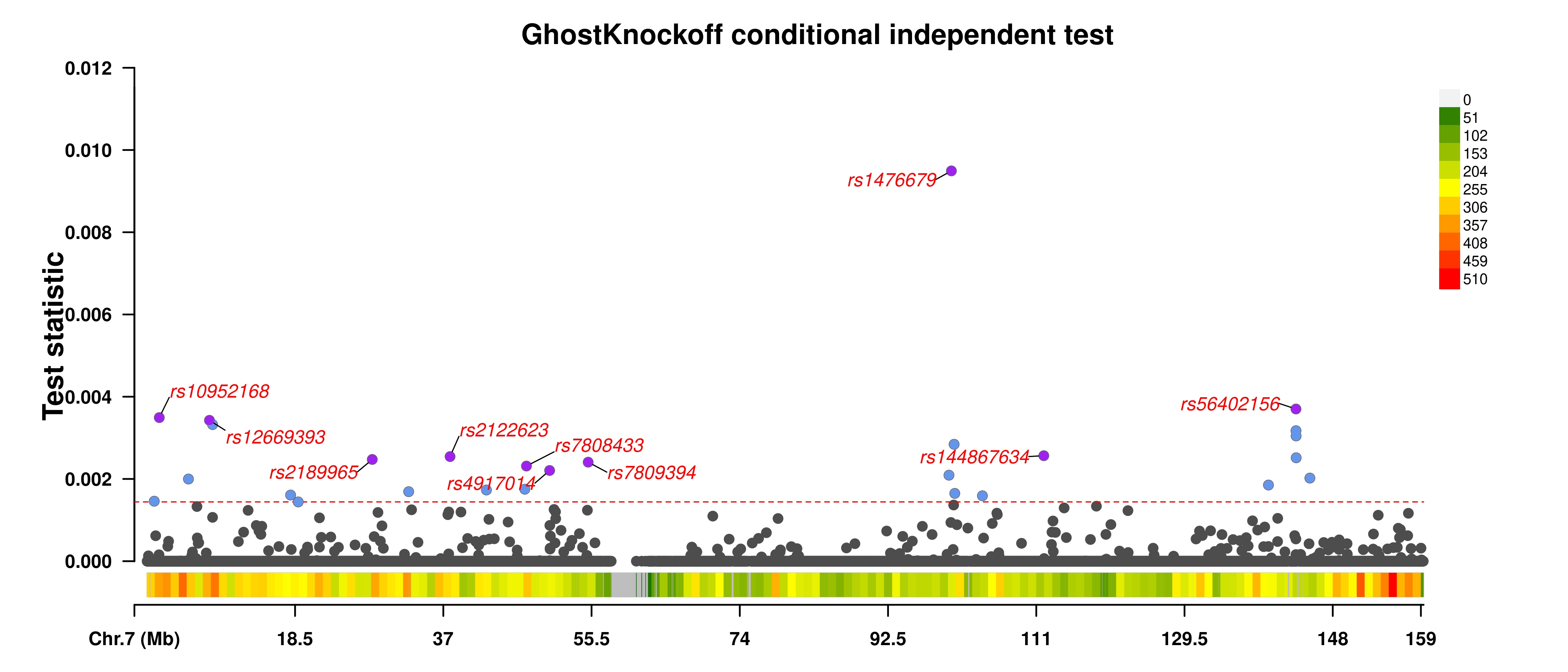}

    \includegraphics[width=0.9\textwidth]{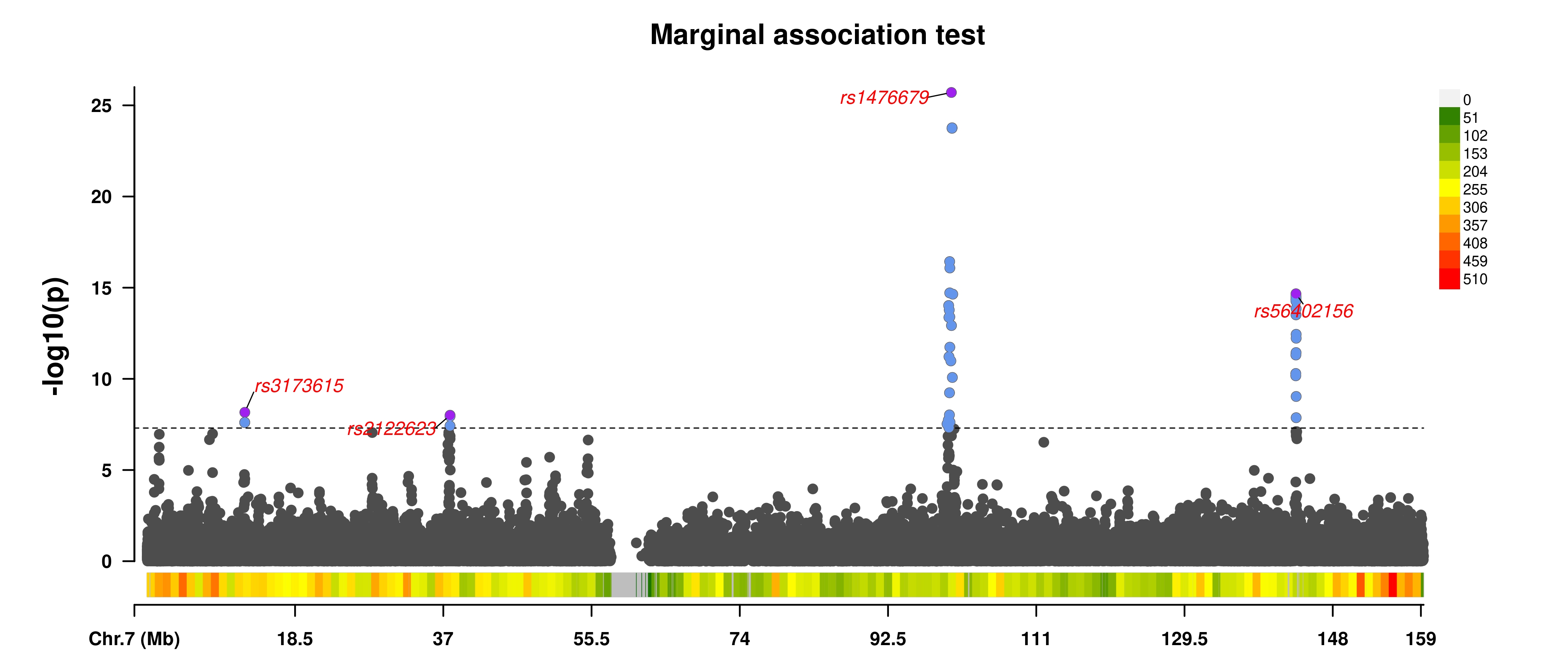}
    \caption{Graphical representation of the average e-value for e-GhostKnockoff (\emph{top}), the feature importance statistics for GhostKnockoff (\emph{middle}), and the p-value for marginal z-test (\emph{bottom}). Each point represents a SNP. The most significant SNP within a 1Mb region is labeled and colored with purple. Light blue dots are discoveries that are within 1Mb distance to another more significant SNP. The SNP density on the chromosome (number of variants per 1Mb) is shown at the bottom of plot.}
    \label{fig:chr7}
\end{figure}

Following the tutorial, we used the multiple-knockoff strategy (with $K=5$ knockoffs).
At a nominal FDR level of $0.2$, we ran GhostKnockoff (GK) once
using the software's default seed. For e-GhostKnockoff (e-GK), we
averaged e-values from $M=100$ runs with seeds 1 through 100,
using $\alpha_{\mathrm{kn}}=0.1$ and $\alpha_{\mathrm{eBH}}=0.2$.
We first report reproducibility across seeds (Figure~\ref{fig:sel_stable}) and then
describe the original discoveries (Figures~\ref{fig:chr7} and Table~\ref{tab:select}).

{

To assess reproducibility across random seeds, we held the
GWAS summary statistics and the external reference LD matrix
fixed. We extended the analysis to 1,000 GK runs and
partitioned them into 10 nonoverlapping batches of $M=100$
runs for e-GK. We measured agreement within each procedure
by averaging the Jaccard similarity
$|\mathcal{S}_1\cap\mathcal{S}_2|/
 |\mathcal{S}_1\cup\mathcal{S}_2|$
over all distinct pairs of discovery sets with nonempty union.

\begin{figure}[H]
    \centering
    \includegraphics[width=\linewidth]{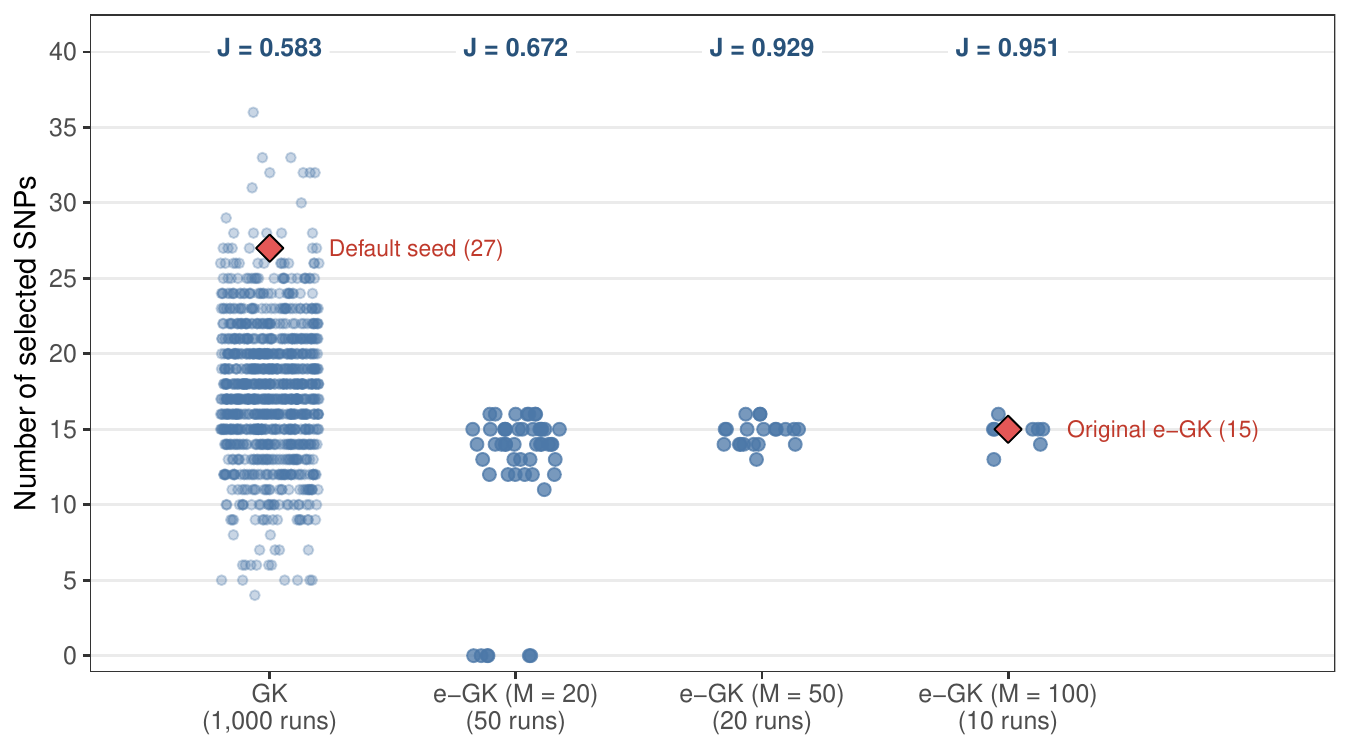}
    \caption{Selection stability of GhostKnockoff and
e-GhostKnockoff across repeated analyses of the GWAS data.
Each blue point represents the number of selected SNPs in
one analysis, with horizontal jitter added for visualization.
Red diamonds indicate the results originally reported in
Table~1. The mean pairwise Jaccard similarity ($J$) is
displayed above each group.}
    \label{fig:sel_stable}
\end{figure}

As shown in Figure~\ref{fig:sel_stable}, the default-seed
GK run selected 27 SNPs, well above the mean of $17.53$
(SD $4.57$) across 1,000 runs. The first e-GK batch yielded
15 discoveries, close to the mean of $14.80$ (SD $0.79$)
across the 10 batches. The discovery sets also showed greater
agreement across seeds for e-GK at $M=100$ than for GK,
with mean pairwise Jaccard similarities of $0.951$ and
$0.583$, respectively. 

The default-seed GK run and the original e-GK analysis shared 14
discoveries (Table~\ref{tab:select}). The one SNP selected only by
e-GK, rs3173615, was selected in 54 of the first 100 GK runs
(Appendix~\ref{app:gwas}). Figure~\ref{fig:chr7} shows the aggregated e-values,
GK statistics and marginal $p$-values along chromosome~7.
}

Overall, the e-GhostKnockoff procedure yields a more stable set of discoveries across repeated runs, consistent with our simulation results. Although the ground truth is unknown, this example demonstrates the practical applicability of the proposed method within existing GWAS analysis pipelines. In particular, the results highlight the potential benefits of e-value-based aggregation for improving stability when the covariance structure is estimated from external data.

\begin{table}[H]
    \centering
    \begin{tabular}{lll}
    \hline
        both & only e-GhostKnockoff & only GhostKnockoff \\
        \hline
        rs10952168	&	rs3173615	&	rs3757856	\\
rs12669393	&		&	rs7777063	\\
rs4725076	&		&	rs3800963	\\
rs2189965	&		&	rs71524258	\\
rs2122623	&		&	rs1823517	\\
rs7809394	&		&	rs56212465	\\
rs41280968	&		&	rs2728488	\\
rs1476679	&		&	rs7808433	\\
rs221834	&		&	rs4917014	\\
rs144867634	&		&	rs2571607	\\
rs56402156	&		&	rs62488018	\\
rs12703526	&		&	rs77552453	\\
rs7805776	&		&	rs73461847	\\
rs9640386	&		&		\\
\hline
    \end{tabular}
    \caption{Selected SNPs by the GhostKnockoff and e-GhostKnockoff procedures at nominal FDR level $\alpha = 0.2$, categorized as uniquely identified by each method or jointly identified by both.}
    \label{tab:select}
\end{table}

\section{Discussion}\label{sec:discuss}

In this paper, we developed the e-GhostKnockoff framework to improve the robustness of summary-statistics-based knockoff procedures under covariance misspecification. By integrating GhostKnockoffs with an e-value-based aggregation scheme, the proposed method stabilizes inference by averaging over multiple knockoff realizations. This aggregation mitigates the impact of noise introduced by imperfect or regularized linkage disequilibrium (LD) matrices, leading to more reliable variable selection. Empirical results show that e-GhostKnockoff substantially reduces the FDR inflation observed in standard approaches under severe misspecification, while maintaining competitive power. {In the GWAS application, repeated e-GhostKnockoff analyses yielded more reproducible sets of SNPs across random seeds.}

Despite these advantages, the use of e-value aggregation introduces a degree of conservativeness, particularly in weak-to-moderate signal regimes. This reflects an inherent trade-off: aggregation improves stability and FDR control at the cost of reduced sensitivity to weaker signals, corresponding to lower power in the weak-signal regime compared to single-run knockoff procedures.

Several directions for future work remain. First, our current implementation relies on a pre-specified internal threshold $\alpha_{\text{kn}}$. Developing adaptive, data-driven choices of this parameter may help improve power while preserving theoretical guarantees. Second, although the proposed method is robust to covariance estimation and regularization errors, its performance still depends on the quality of the underlying reference panel. Incorporating more accurate or distribution-adaptive LD estimation strategies could further enhance performance. Finally, the aggregation framework requires multiple knockoff realizations, which increases computational cost; designing more efficient implementations is an important direction for practical applications.

\spacingset{1.11}

\printbibliography

\newpage

\appendix

\spacingset{1.6}

\section{Technical Proofs}

\subsection{Proof of Lemma~\ref{lem:ghost_transfer}}
\begin{proof}
Write
$$
P=I-\widehat\Sigma^{-1}S,\qquad
V=2S-S\widehat\Sigma^{-1}S.
$$
If $\widetilde X=XP+EV^{1/2}$, where the entries of $E$ are independent
standard Gaussian variables, then, conditional on $(X,Y)$,
$$
\frac{\widetilde X^\top Y}{\|Y\|_2}
\overset{d}{=}
\widetilde Z=(I-S\widehat\Sigma^{-1})Z+V^{1/2}\xi,
\qquad \xi\sim N(0,I_p).
$$

Since
$$
\frac{\widetilde X^\top Y}{\|Y\|_2}
=P^\top\frac{X^\top Y}{\|Y\|_2}
+V^{1/2}\frac{E^\top Y}{\|Y\|_2},
$$
and $E^\top Y/\|Y\|_2\sim N(0,I_p)$ conditionally on $(X,Y)$, the two
vectors have the same conditional distribution.
\end{proof}

\subsection{Proof of Proposition~\ref{prop:fdr_control}}

\begin{proof}
When $\widehat{\Sigma}=\Sigma$, the Gaussian knockoff construction satisfies pairwise exchangeability. By
Lemma~\ref{lem:ghost_transfer}, the corresponding GhostKnockoff summary statistics inherit the same distributional symmetry.
Together with the swap-equivariance of the feature importance statistics, this yields the null sign-symmetry condition required by the knockoff e-value construction. The relaxed e-value bound and the resulting e-BH FDR guarantee then follow from
\citet{renDerandomisedKnockoffsLeveraging2024}.
\end{proof}

\subsection{Proof of Proposition~\ref{prop:cov_misspec}}

\begin{proof}
{
    Condition on the working covariance matrix $\widehat{\Sigma}$,
which is either fixed or estimated independently of $(X,Y)$.
By Lemma~\ref{lem:ghost_transfer}, and since the knockoff realizations are generated
independently conditional on the observed data, we have the
joint distributional equivalence
$$
    \left(
        Z,
        \left\{
            \frac{(\widetilde X^{(m)})^\top Y}{\|Y\|_2}
        \right\}_{m=1}^M
    \right)
    \overset{d}{=}
    \left(
        Z,\{\widetilde Z^{(m)}\}_{m=1}^M
    \right).
$$
We may therefore couple the two constructions so that
$\widetilde Z^{(m)}=(\widetilde X^{(m)})^\top Y/\|Y\|_2$
for all $m$.

Under the working Gaussian distribution
$N_p(0,\widehat{\Sigma})$, the augmented covariance matrix
$$
    G(\widehat{\Sigma})
    =
    \begin{pmatrix}
        \widehat{\Sigma} & \widehat{\Sigma}-S\\
        \widehat{\Sigma}-S & \widehat{\Sigma}
    \end{pmatrix}
$$
is invariant under pairwise swaps.
Since the working conditional distributions $Q_j$ are mutually
compatible, the corresponding Gaussian knockoff construction
satisfies Definition~A.1 of
\citet{renDerandomisedKnockoffsLeveraging2024}.
Moreover, the knockoff copies are generated independently of
$Y$ conditional on $X$ and $\widehat{\Sigma}$.

For each realization, consider a feature importance statistic
of the form
\[
    W^{(m)}
    =
    w(Z,\widetilde Z^{(m)};\widehat{\Sigma}),
\]
where $w$ satisfies the flip-sign property with respect to
the augmented scores. Under the above coupling, this is
equivalently an individual-level knockoff statistic, since
swapping a pair of original and knockoff feature columns
induces the corresponding swap in the augmented scores.
This argument covers marginal statistics and Lasso-type
statistics based on $G(\widehat{\Sigma})$, provided that
the fitting and tuning rules are permutation equivariant.

{For GK-SqrtLasso and GK-Lassomax constructed as in
\textcite[Proposition~1 and Corollary~1]{chenControlledVariableSelection2024},
the reconstructed data have the same Gram matrix as $[X,Y]$ and
hence equal $[QX,QY]$ for some orthogonal $Q$. Conditional on
$(X,Y,\widehat\Sigma)$, using $QE^{(m)}$ in place of the Gaussian
noise $E^{(m)}$ preserves its law and yields the knockoff
$Q\widetilde X^{(m)}$. Thus the augmented Gram matrices coincide
under this coupling in every run. Applying the same fitting and
tuning rules with shared auxiliary randomness within each coupled
pair gives identical statistics across the two constructions.}

Consequently, the e-GhostKnockoff procedure can be represented
as a derandomized individual-level knockoff procedure satisfying
the conditions of Theorem~A.2 of
\citet{renDerandomisedKnockoffsLeveraging2024}, with the empirical
KL discrepancies defined in Proposition~2.
Applying this theorem conditional on $\widehat{\Sigma}$
and then integrating over $\widehat{\Sigma}$ yields
\[
    \mathbb{E}\left[
        \frac{
            |\{j\in\widehat S\cap H_0:
            \widehat{\mathrm{KL}}_j^{\max}\leq\epsilon\}|
        }{
            |\widehat S|\vee 1
        }
    \right]
    \leq
    \alpha_{\mathrm{eBH}}e^\epsilon.
\]

Finally, decomposing the false discoveries according to whether
$\widehat{\mathrm{KL}}_j^{\max}\leq\epsilon$ gives
\[
    \mathrm{FDR}
    \leq
    \alpha_{\mathrm{eBH}}e^\epsilon
    +
    \Pr\left(
        \max_{j\in H_0}
        \widehat{\mathrm{KL}}_j^{\max}>\epsilon
    \right).
\]
Taking the infimum over $\epsilon>0$ completes the proof.
}
\end{proof}

\subsection{Proof of Proposition~\ref{prop:population_evalue}}

\begin{proof}
Write $U_h^{(m)}=|H_h|^{-1}\sum_{j\in H_h}I_j^{(m)}$ and
$A^{(m)}=p/(1+N_-^{(m)})$. The group selection rates give
$R^{(m)}/p\xrightarrow{p}s_\gamma>0$, so saturation yields
$A^{(m)}\xrightarrow{p}a_\gamma$. The group mean in run $m$
is $A^{(m)}U_h^{(m)}$. Averaging over fixed $M$ gives the limit
$a_\gamma r_h(\gamma)$. Substitution of $F_\gamma$ and subtraction
give (i) and~\eqref{eq:group_gap}. 

The single-run FDP and power
converge in probability to $F_\gamma$ and $P_\gamma$, respectively,
and boundedness gives convergence of their expectations.

Conditional on $\mathcal D$, the e-values $e_j^{(m)}$
are i.i.d.\ across runs. Hence,
\[
\mathbb E[e_j^{\mathrm{avg}}\mid\mathcal D]=\nu_j,
\qquad
\operatorname{Var}(e_j^{\mathrm{avg}}\mid\mathcal D)
=\frac{1}{M}\operatorname{Var}(e_j^{(1)}\mid\mathcal D).
\]
Equation~\eqref{eq:conditional_var} follows from the law
of total variance.

Similarly, conditional on $\mathcal D$, the indicators
$I_j^{(m)}$ are i.i.d.\ Bernoulli$(q_j)$ across runs.
By the definition of the e-values,
\[
\max_{1\leq j\leq p}
|e_j^{\mathrm{avg}}-\widetilde e_j^{\mathrm{avg}}|
\leq \max_{1\leq m\leq M}|A^{(m)}-a_\gamma|
\xrightarrow{p}0
\]
for fixed $M$.

Since $0\leq U_h^{(1)}\leq 1$, its convergence to
$r_h(\gamma)$ also holds in $L^1$. Taking conditional
expectations gives
$\bar q_h=\mathbb E[U_h^{(1)}\mid\mathcal D]
\to r_h(\gamma)$ in $L^1$.
Finally, if $F_\gamma<1$, we have
$r_0(\gamma)=P_\gamma\pi_1F_\gamma/
\{\pi_0(1-F_\gamma)\}$, which proves
\eqref{eq:persistence_gap}.
\end{proof}

\section{Review of Knockoff Procedures}\label{subsec:review_knockoffs}

\subsection{The Model-X Knockoff Framework}
The standard Model-X knockoff framework \parencite{candesPanningGoldModelX2018a} provides a versatile approach for high-dimensional variable selection with rigorous FDR control, requiring no assumptions on the conditional distribution of the response $Y \mid X$. Operating on the individual-level design matrix $\mathbf{X} \in \mathbb{R}^{n \times p}$ and response vector $\mathbf{Y} \in \mathbb{R}^n$, the core idea is to construct a matrix of ``knockoff''variables $\tilde{\mathbf{X}} \in \mathbb{R}^{n \times p}$ that serve as negative controls.

A valid knockoff matrix $\tilde{\mathbf{X}}$ must satisfy two fundamental properties:
\begin{enumerate}
    \item \textbf{Pairwise Exchangeability:} For any subset $\mathcal{A} \subset [p]$, swapping the original features $\mathbf{X}_j$ with their knockoff counterparts $\tilde{\mathbf{X}}_j$ for $j \in \mathcal{A}$ leaves the joint distribution of $[\mathbf{X}, \tilde{\mathbf{X}}]$ unchanged.
    \item \textbf{Conditional Independence:} $\tilde{\mathbf{X}} \perp\!\!\!\perp \mathbf{Y} \mid \mathbf{X}$, ensuring that knockoffs provide no additional predictive power for the response beyond what is already contained in $\mathbf{X}$.
\end{enumerate}

Once $\tilde{\mathbf{X}}$ is constructed, a feature importance statistic $W_j = w_j([\mathbf{X}, \tilde{\mathbf{X}}], \mathbf{Y})$ is computed for each variable. These statistics must satisfy the \textit{anti-symmetry} property, meaning that swapping $\mathbf{X}_j$ and $\tilde{\mathbf{X}}_j$ flips the sign of $W_j$. A data-dependent threshold $\tau$ is then determined by the standard knockoff filter. As theoretically proven in the foundational knockoff literature \parencite{candesPanningGoldModelX2018a}, applying this specific filter rigorously guarantees exact FDR control at a user-specified nominal level $\alpha$:
\begin{equation}
    \tau = \min \left\{ t > 0 : \frac{1 + |\{j : W_j \le -t\}|}{|\{j : W_j \ge t\}| \vee 1} \le \alpha \right\},
    \label{eq:knockoff_filter}
\end{equation}
yielding the final selection set $\hat{\mathcal{S}} = \{j : W_j \ge \tau\}$.

\subsubsection{Knockoff Generation for Gaussian Designs}\label{subsec:gaussian generation}
The actual construction of $\tilde{\mathbf{X}}$ depends entirely on the distribution of $\mathbf{X}$. In many practical settings, it is standard to assume that the rows of $\mathbf{X}$ are drawn from a multivariate Gaussian distribution $\mathcal{N}(\mathbf{0}, \mathbf{\Sigma})$. Under this assumption, the exact exchangeability property requires the joint covariance matrix of the augmented features $[\mathbf{X}, \tilde{\mathbf{X}}]$ to take the block form:
\begin{equation}
    \text{Cov}([\mathbf{X}, \tilde{\mathbf{X}}]) = \begin{pmatrix} \mathbf{\Sigma} & \mathbf{\Sigma} - \mathbf{S} \\ \mathbf{\Sigma} - \mathbf{S} & \mathbf{\Sigma} \end{pmatrix},
\end{equation}
where $\mathbf{S} = \text{diag}(s_1, \dots, s_p)$ is a diagonal matrix ensuring that the joint covariance matrix is positive semi-definite (i.e., $2\mathbf{\Sigma} - \mathbf{S} \succeq 0$). 

Exploiting the mathematical properties of the multivariate Gaussian distribution, the knockoff variables can be explicitly generated via a location-scale linear construction:
\begin{equation}
    \tilde{\mathbf{X}} = \mathbf{X}\mathbf{P} + \mathbf{E}\mathbf{V}^{1/2},
    \label{eq:knX}
\end{equation}
where $\mathbf{P} = \mathbf{I} - \mathbf{\Sigma}^{-1}\mathbf{S}$ serves as the projection coefficient matrix, $\mathbf{V} = 2\mathbf{S} - \mathbf{S}\mathbf{\Sigma}^{-1}\mathbf{S}$ represents the conditional covariance matrix (with $\mathbf{V}^{1/2}$ denoting its matrix square root or Cholesky decomposition), and $\mathbf{E} \in \mathbb{R}^{n \times p}$ is an independent noise matrix whose entries are independently drawn from a standard normal distribution $\mathcal{N}(0, 1)$. 

For specific optimization strategies and computational algorithms used to construct the diagonal matrix $\mathbf{S}$, we defer the detailed exposition to Appendix \ref{appendix:gaussian_knockoffs}.

\section{Optimization Strategies for Gaussian Knockoffs}\label{appendix:gaussian_knockoffs}

This section provides the computational details for constructing the diagonal matrix $\mathbf{S} = \text{diag}(s_1, \dots, s_p)$, as referenced in \ref{subsec:gaussian generation} .

The choice of $\mathbf{S}$ fundamentally affects the statistical power of the knockoff procedure. To maximize power, the knockoff variables $\tilde{\mathbf{X}}_j$ should be as orthogonal (uncorrelated) to the original variables $\mathbf{X}_j$ as possible, which corresponds to maximizing the elements $s_j$. However, this maximization is strictly constrained by the positive semi-definiteness requirement of the joint covariance matrix, yielding the condition $2\mathbf{\Sigma} - \mathbf{S} \succeq 0$.

Two prominent strategies are typically employed to solve for $\mathbf{S}$:

\textbf{1. Equi-correlated Knockoffs:} 
This approach restricts all diagonal elements of $\mathbf{S}$ to be equal, i.e., $s_j = s$ for all $j \in \{1, \dots, p\}$. The optimal value is analytically given by:
\begin{equation}
    s = \min \left( 1, 2\lambda_{\min}(\mathbf{\Sigma}) \right),
\end{equation}
where $\lambda_{\min}(\mathbf{\Sigma})$ is the smallest eigenvalue of the covariance matrix $\mathbf{\Sigma}$. While computationally highly efficient, this method may be overly conservative and yield lower power if the features have varying degrees of correlation.

\textbf{2. Semi-Definite Programming (SDP) Knockoffs:} 
To achieve optimal statistical power, \textcite{candesPanningGoldModelX2018a} proposed finding $\mathbf{S}$ by solving the following convex optimization problem:
\begin{align}
    \text{Maximize} \quad & \sum_{j=1}^p s_j \nonumber \\
    \text{Subject to} \quad & 2\mathbf{\Sigma} - \mathbf{S} \succeq 0, \nonumber \\
    & 0 \le s_j \le 1 \quad \text{for all } j \in \{1, \dots, p\}.
\end{align}
This formulation ensures that the overall correlation between the original and knockoff variables is minimized. In high-dimensional settings where solving the full SDP is computationally prohibitive, approximate block-diagonal solutions (ASDP) based on clustering algorithms are often utilized to maintain tractability.

\section{Additional Simulation Results}

As outlined in the main text, our comprehensive evaluation of the e-GhostKockoff framework spans a diverse suite of base feature importance statistics. While the main text highlights the results derived from the oracle \textit{CV-Lasso} and \textit{GK-sqrtlasso} due to their pronounced synergistic performance, this appendix provides the complete empirical evaluations for the remaining base algorithms: \textit{GK-lassomax}, \textit{GK-pseudolasso}, \textit{susie}, and \textit{GK-marginal}. 

\subsection{Performance with Known Covariance for Alternative Estimators}\label{appendix:additional_results}

In this section, we present the performance of the alternative base estimators when the exact covariance matrix $\Sigma$ is provided. Similar to the oracle methods discussed in the main text, these estimators generally maintain FDR control near the nominal target ($q=0.2$) under weak-to-moderate signals. 

\begin{figure}[H]
    \centering
    \begin{subfigure}{0.50\textwidth}
        \centering
        \includegraphics[width=\linewidth]{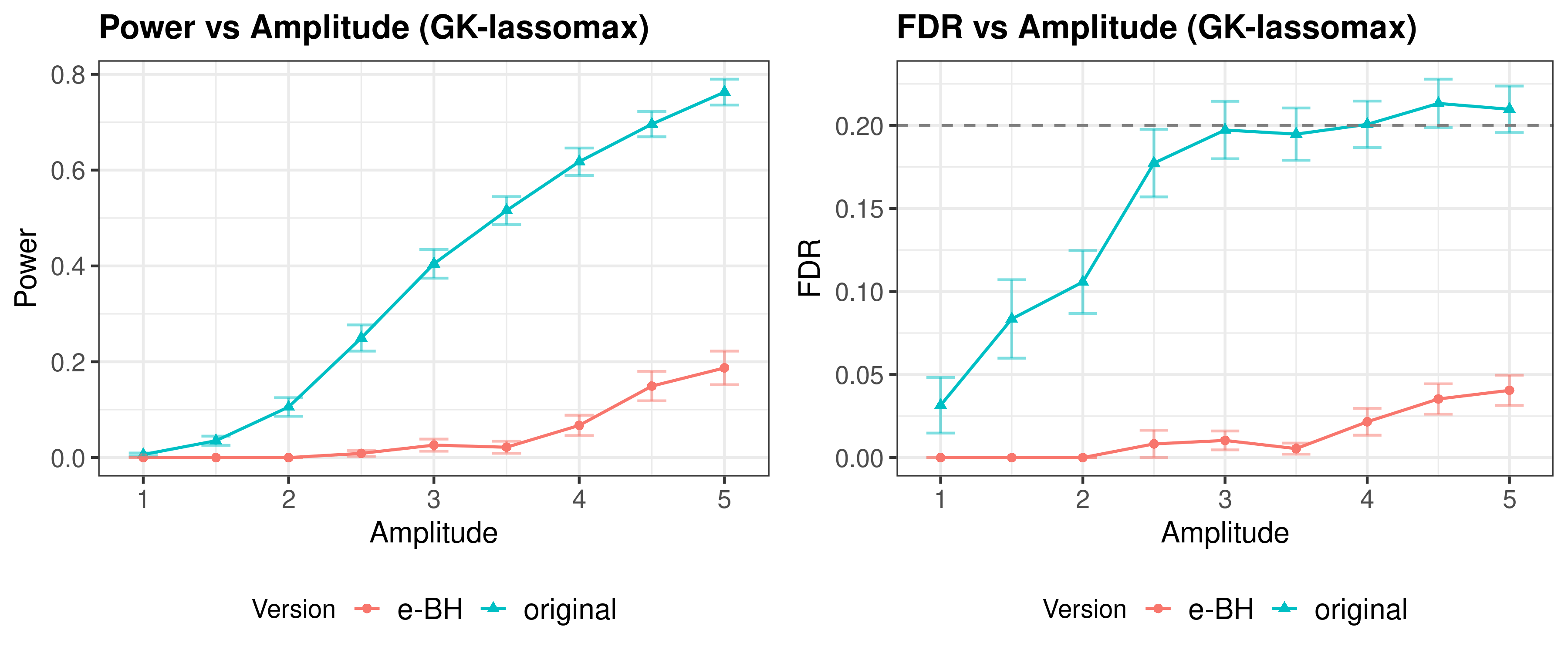}
        \caption{GK-lassomax}
        \label{fig:app_known_lassomax}
    \end{subfigure}\hfill
    \begin{subfigure}{0.50\textwidth}
        \centering
        \includegraphics[width=\linewidth]{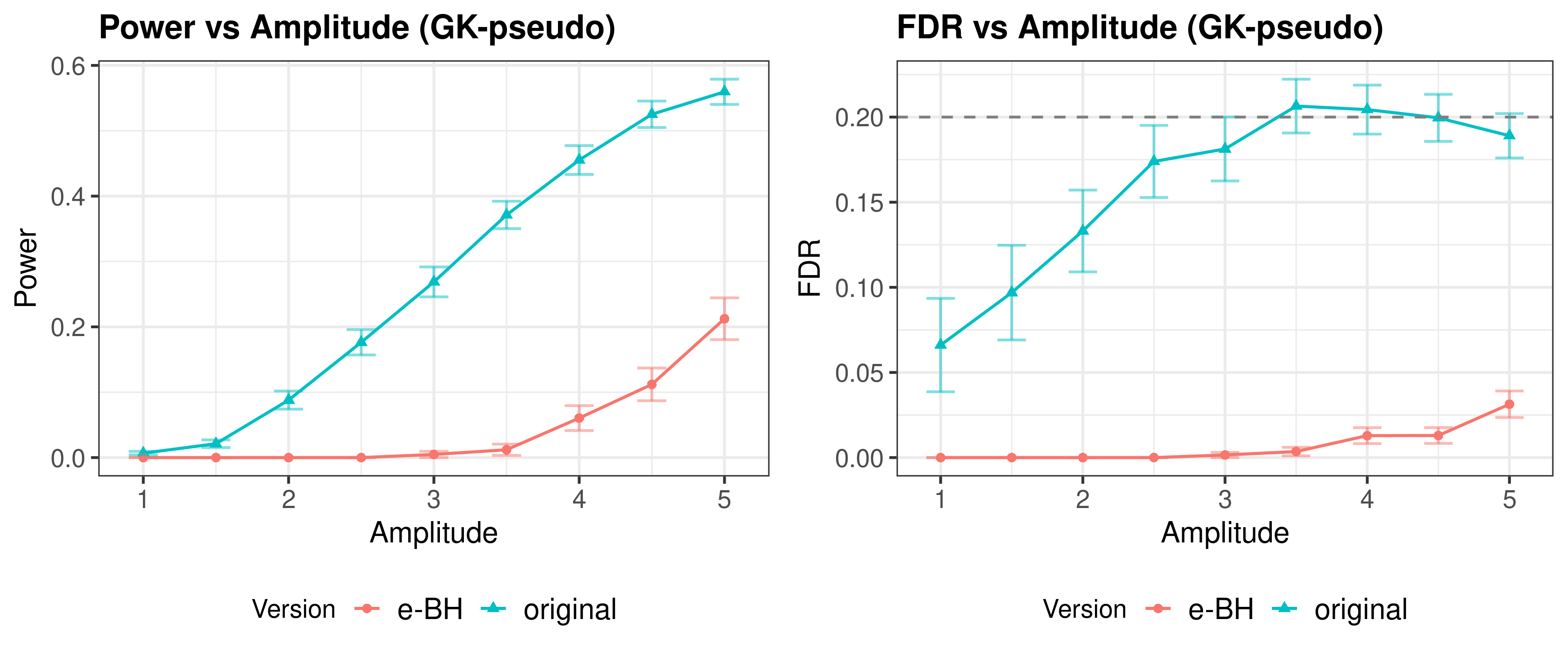}
        \caption{GK-pseudolasso}
        \label{fig:app_known_pseudolasso}
    \end{subfigure}
    
    \vspace{0.4cm} 
    \begin{subfigure}{0.50\textwidth}
        \centering
        \includegraphics[width=\linewidth]{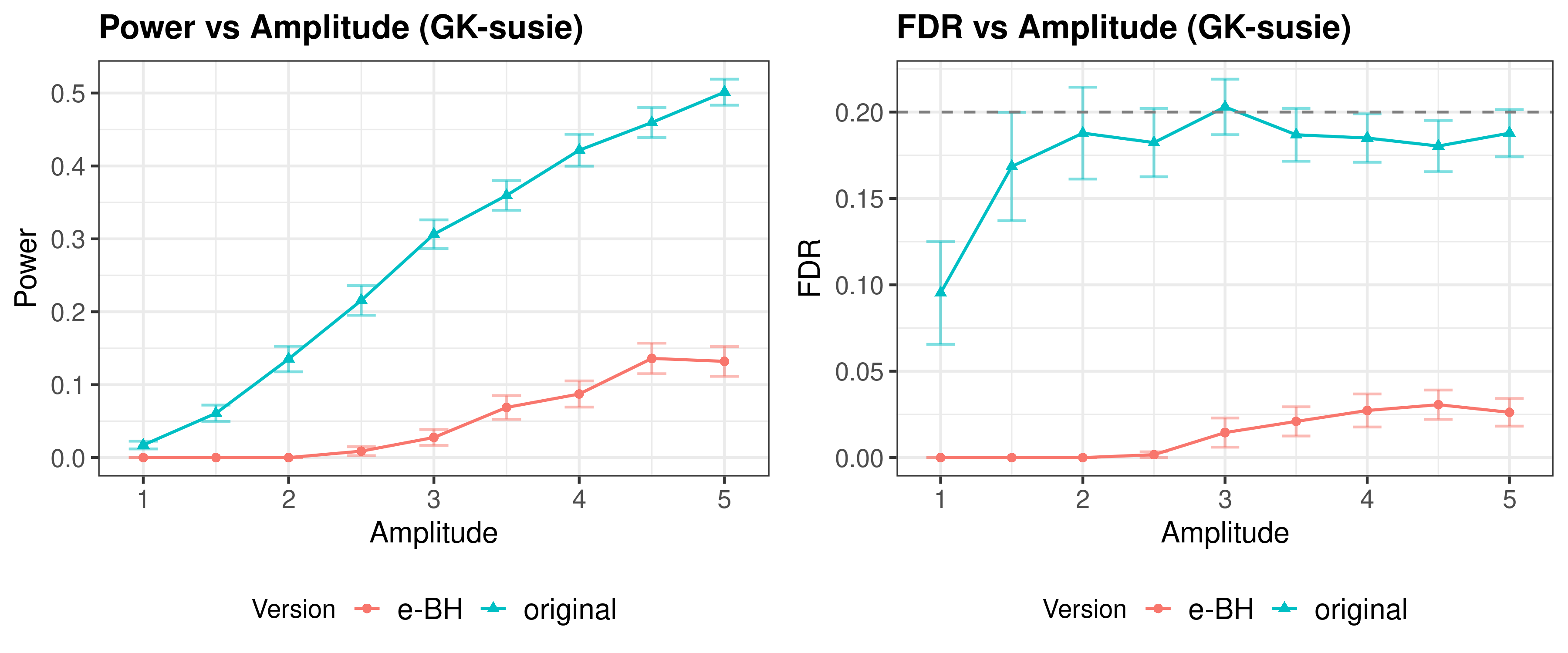}
        \caption{SuSiE-RSS}
        \label{fig:app_known_susie}
    \end{subfigure}\hfill
    \begin{subfigure}{0.50\textwidth}
        \centering
        \includegraphics[width=\linewidth]{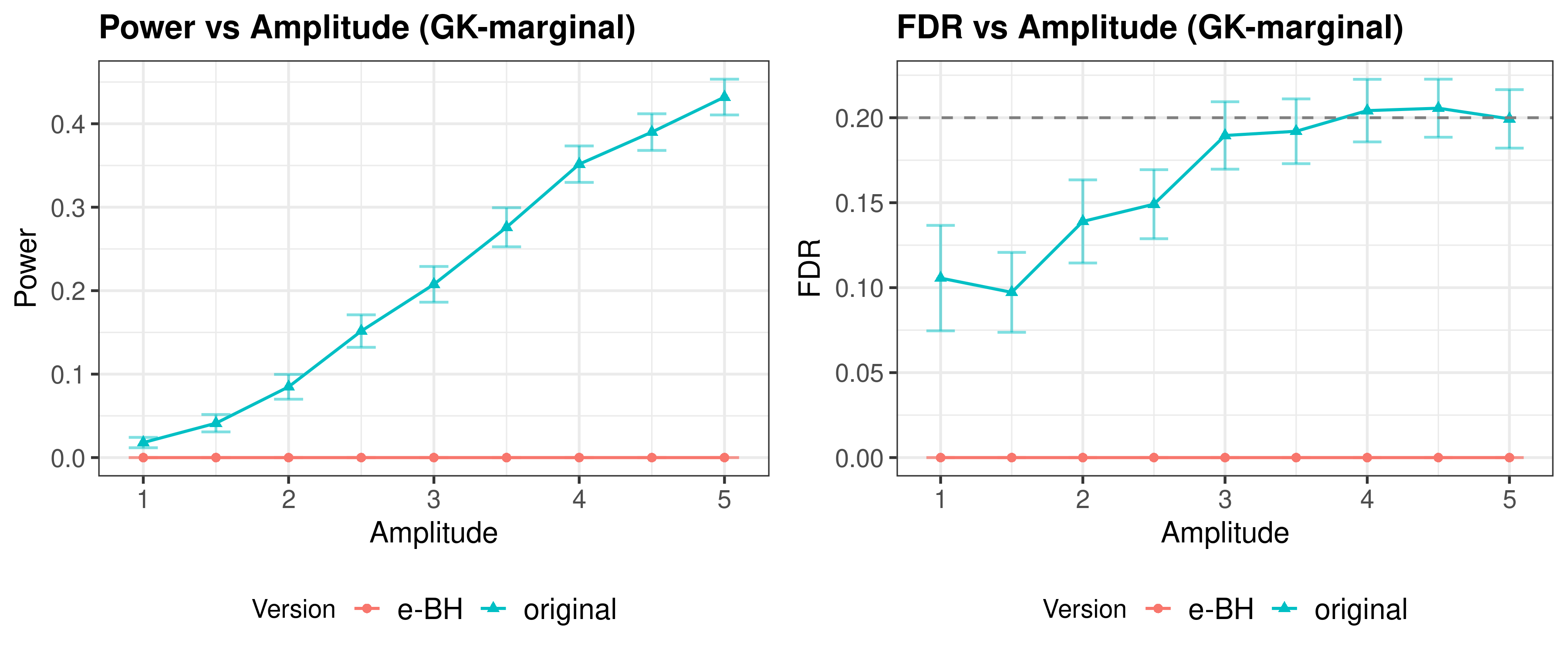}
        \caption{GK-Marginal}
        \label{fig:app_known_marginal}
    \end{subfigure}
    
    \caption{Empirical power (left) and FDR (right) under known covariance for
four feature importance statistics. Blue triangles and red circles
denote single-run and aggregated results, respectively. The dashed
line marks the nominal FDR level of $0.2$.}
    \label{fig:app_known_cov_all}
\end{figure}

In Figure~\ref{fig:app_known_marginal}, single-run FDR estimates at larger amplitudes fall
on both sides of $0.2$. The aggregated procedures have lower
empirical FDR. The power loss varies across statistics and is
particularly pronounced for GK-Marginal, whose aggregated power
remains close to zero throughout the range examined.

\subsection{Extended Sensitivity Analysis to Covariance Regularization}\label{appendix:additional_analysis}

\begin{figure}[H]
    \centering
    \begin{subfigure}{\textwidth}
        \centering
        \includegraphics[width=1.0\linewidth]{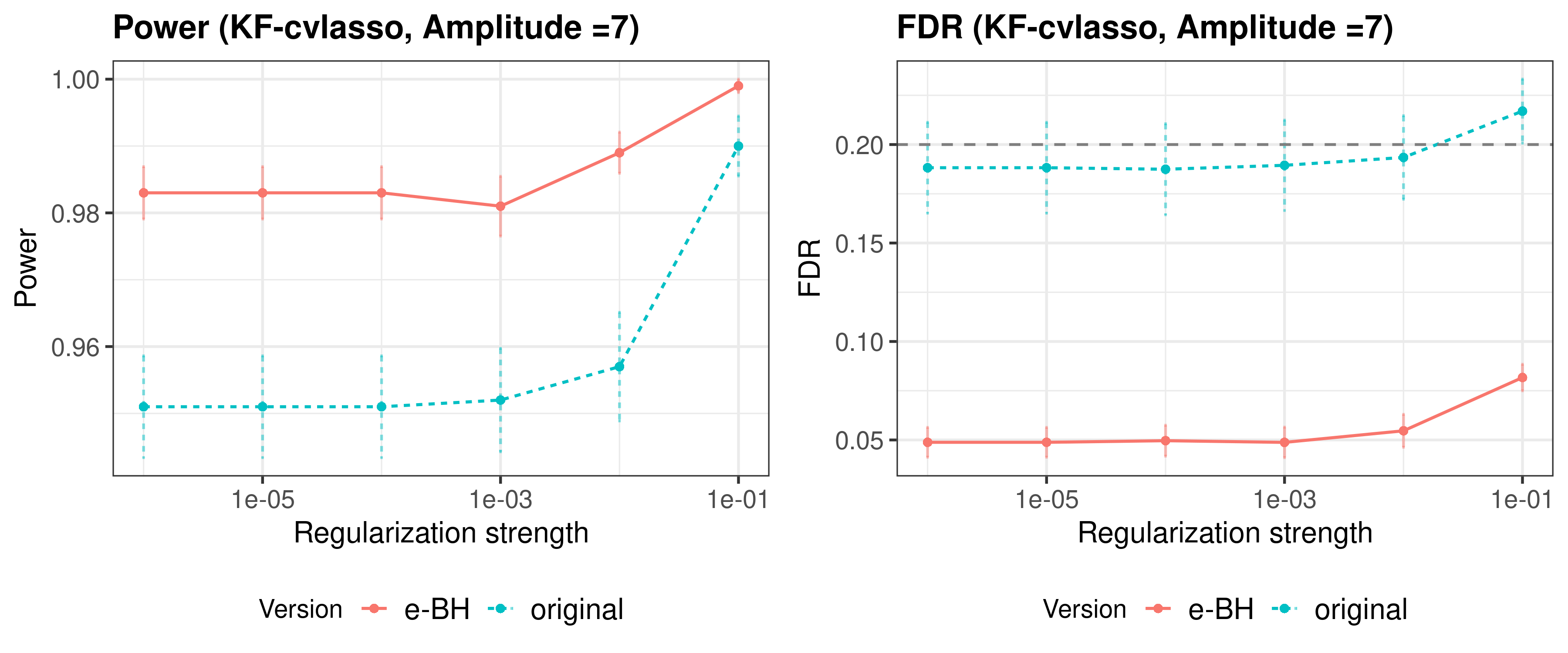}
        \caption{Amplitude = 7.0}
        \label{fig:app_sens_cvlasso_amp7}
    \end{subfigure}
    
    \vspace{0.6cm}
    
    \begin{subfigure}{\textwidth}
        \centering
        \includegraphics[width=1.0\linewidth]{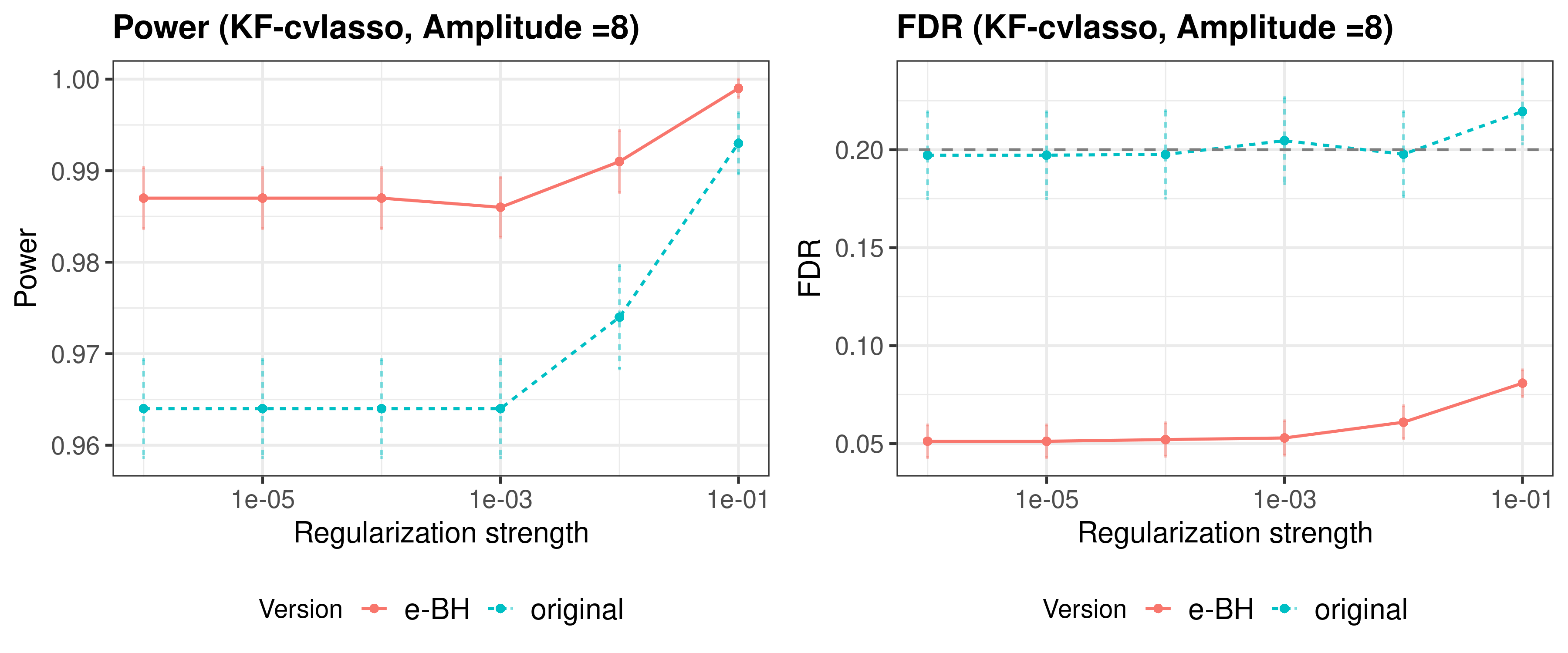}
        \caption{Amplitude = 8.0}
        \label{fig:app_sens_cvlasso_amp8}
    \end{subfigure}
    
    \caption{Sensitivity of KF-CVLasso to the ridge penalty $\gamma$ at
(a) $A=7$ and (b) $A=8$. The left and right panels show empirical
power and FDR, respectively. The dashed horizontal line marks
the nominal FDR level of $0.2$.}
    \label{fig:app_sensitivity_gamma_cvlasso}
\end{figure}

\begin{figure}[H]
    \centering
    \begin{subfigure}{\textwidth}
        \centering
        \includegraphics[width=0.9\linewidth]{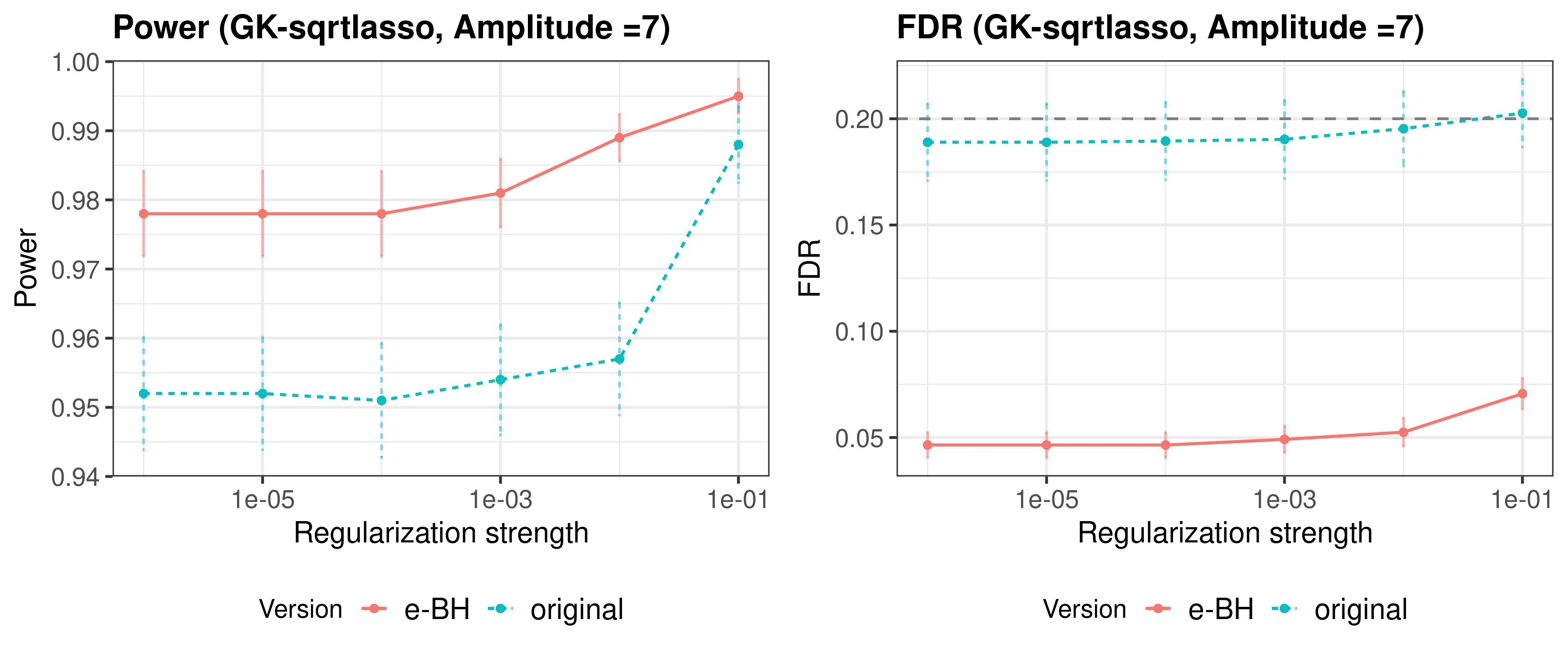}
        \caption{Amplitude = 7.0}
        \label{fig:app_sens_sqrtlasso_amp7}
    \end{subfigure}
    
    \vspace{0.6cm}
    
    \begin{subfigure}{\textwidth}
        \centering
        \includegraphics[width=0.9\linewidth]{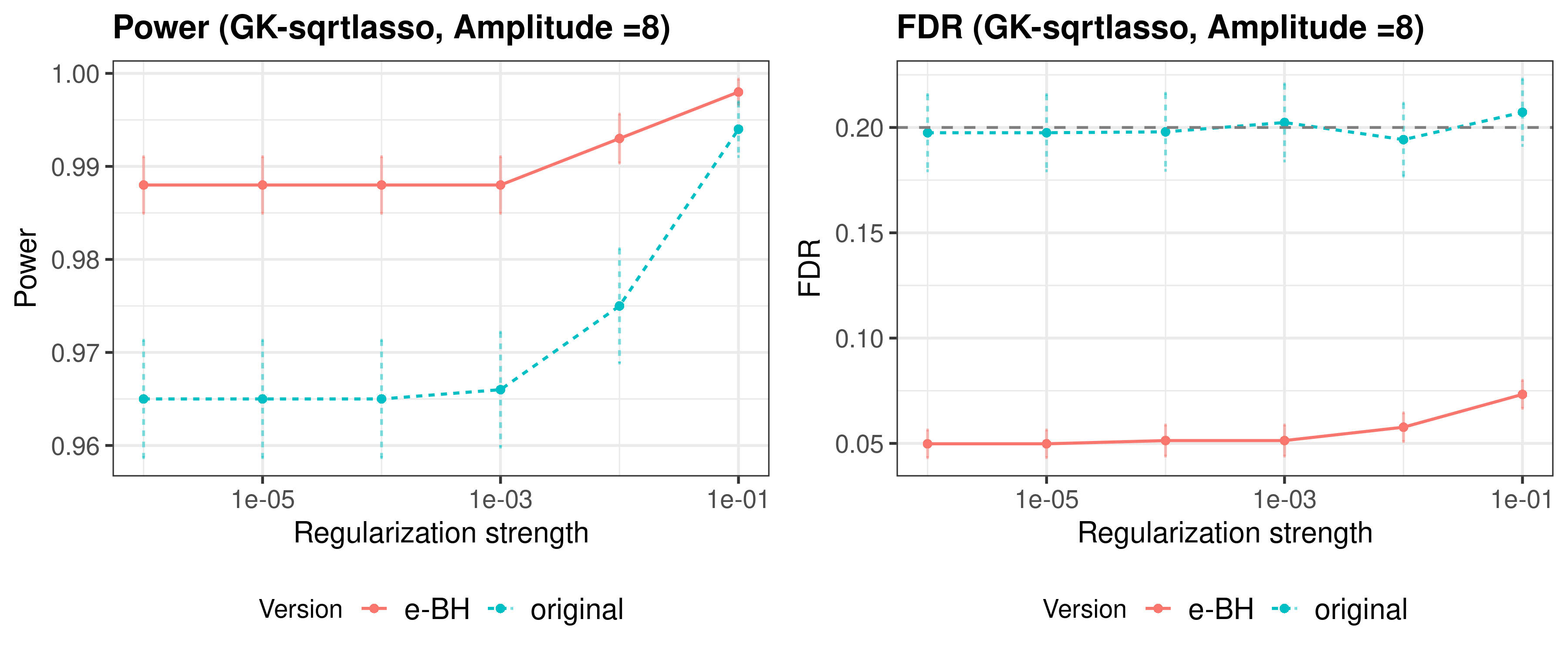}
        \caption{Amplitude = 8.0}
        \label{fig:app_sens_sqrtlasso_amp8}
    \end{subfigure}
    
    \caption{Sensitivity of GK-sqrtlasso to the ridge penalty $\gamma$ at
(a) $A=7$ and (b) $A=8$. The left and right panels show empirical
power and FDR, respectively. The dashed horizontal line marks
the nominal FDR level of $0.2$.}
    \label{fig:app_sensitivity_gamma_sqrtlasso}
\end{figure}

{
Figures~\ref{fig:app_sensitivity_gamma_cvlasso} and~\ref{fig:app_sensitivity_gamma_sqrtlasso} extend the ridge sensitivity analysis to $A=7$
and $A=8$. For both KF-CVLasso and GK-SqrtLasso, the aggregated
procedure has lower empirical FDR across the penalties examined,
with high power at these amplitudes.
}

\subsection{Additional Sensitivity Analyses over the Number of Repetitions}\label{sec:additional_ridge_cov}

To further examine the effect of repeated e-value aggregation, we conduct additional simulations in which the number of independent GhostKnockoff repetitions $M$ is varied. We consider both the AR(1) covariance structure used in the main simulation studies and an additional block-equicorrelation design. The two settings provide complementary dependence structures and allow us to assess whether the qualitative behavior of aggregation persists across different simulation setups.

{
\noindent\textbf{Precision matrix error under ridge perturbation.}
For the AR(1) design in Section~\ref{sec:sim_M_curve} and the block-equicorrelation design in Section~\ref{sec:block_design}, consider
$\widehat\Sigma_\gamma=(\Sigma+\gamma I_p)/(1+\gamma)$,
$\gamma\geq0$. Write $\delta_\gamma$ for the maximum standardized
column error defined in Section~\ref{sec:theory}. Define
$$
  B_\gamma
  = \Sigma^{1/2}\widehat\Sigma_\gamma^{-1}\Sigma^{1/2}-I_p
  = \gamma(\Sigma-I_p)(\Sigma+\gamma I_p)^{-1}.
$$
Let $u_j$ denote the $j$th coordinate vector. Since
$\|\Sigma^{-1/2}u_j\|_2^2=\Theta_{jj}$, we obtain
$$
  \delta_\gamma
  = \max_{1\leq j\leq p}
  \frac{\|B_\gamma\Sigma^{-1/2}u_j\|_2}
       {\|\Sigma^{-1/2}u_j\|_2}
  \leq \|B_\gamma\|_{\mathrm{op}}
  = \max_{1\leq k\leq p}
  \frac{\gamma|\lambda_k(\Sigma)-1|}{\lambda_k(\Sigma)+\gamma}.
$$
The last equality follows by diagonalizing $\Sigma$.
If the eigenvalues of $\Sigma$ lie in a fixed interval
$[c,C]\subset(0,\infty)$, then $\delta_\gamma=O(\gamma)$
uniformly in $p$. Under the assumptions of Proposition~\ref{prop:cov_misspec}, take
$M$ fixed and let $n,p\to\infty$ with $\log p=o(n)$.
The population bound in Section~\ref{sec:theory} then gives
\[
  \gamma=o\!\left((n\log p)^{-1/2}\right)
  \quad\Longrightarrow\quad
  \mathrm{FDR}\leq\alpha_{\mathrm{eBH}}+o(1).
\]

The same value of $\gamma$ can produce different precision
matrix errors across designs. At $\gamma=0.5$, direct evaluation
of the column norms gives $\delta_\gamma\approx0.310$ for the
AR(1) design with $p=200$ and $\rho=0.5$. For blocks of size four,
$\delta_\gamma=0.250$ at $\rho=0.5$ and
$\delta_\gamma\approx0.0484$ at $\rho=0.1$. These fixed
perturbations allow us to examine performance empirically beyond
the regime covered by the sufficient condition above.
}

\subsubsection{AR(1) Design}

All components of the
data-generating mechanism are kept unchanged, except that we vary the number of independent GhostKnockoff repetitions $M$.  

\begin{figure}[H]
    \centering
    \includegraphics[width=\linewidth]{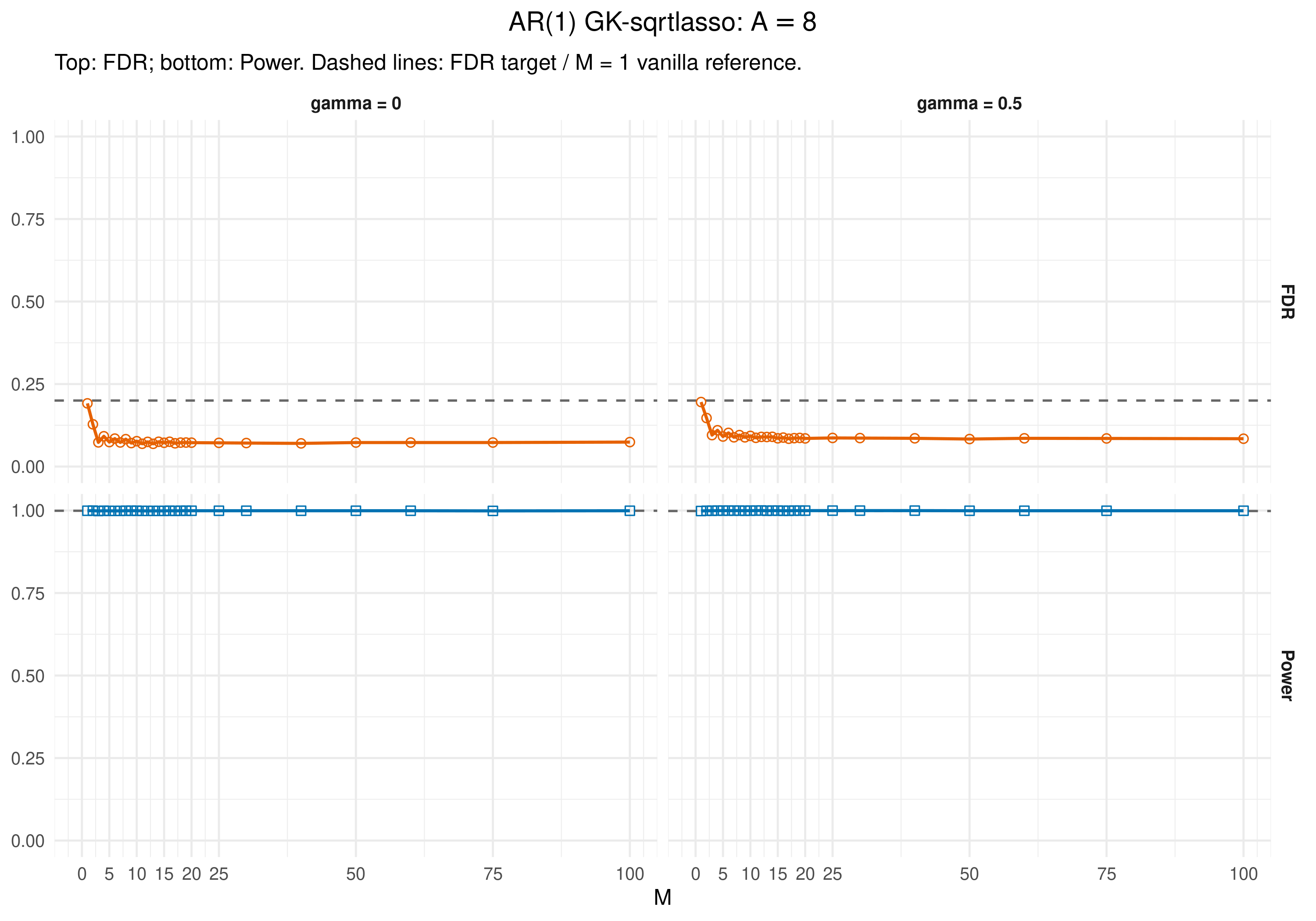}
    \caption{Empirical FDR and power as functions of the number of independent GhostKnockoff repetitions $M$ under the AR(1) design in the strong-signal setting ($A=8$).}
    \label{fig:M_ar1_A8}
\end{figure}

We first examine the effect of the number of repetitions $M$ in the strong-signal regime. Figure~\ref{fig:M_ar1_A8} shows how empirical FDR
and power evolve as more independent GhostKnockoff realizations are aggregated when $A=8$. In this regime, the signal evidence is relatively persistent across repetitions, so increasing $M$ primarily affects the stability of the procedure while largely preserving its ability to detect the non-null features.

\begin{figure}[H]
    \centering
    \includegraphics[width=\linewidth]{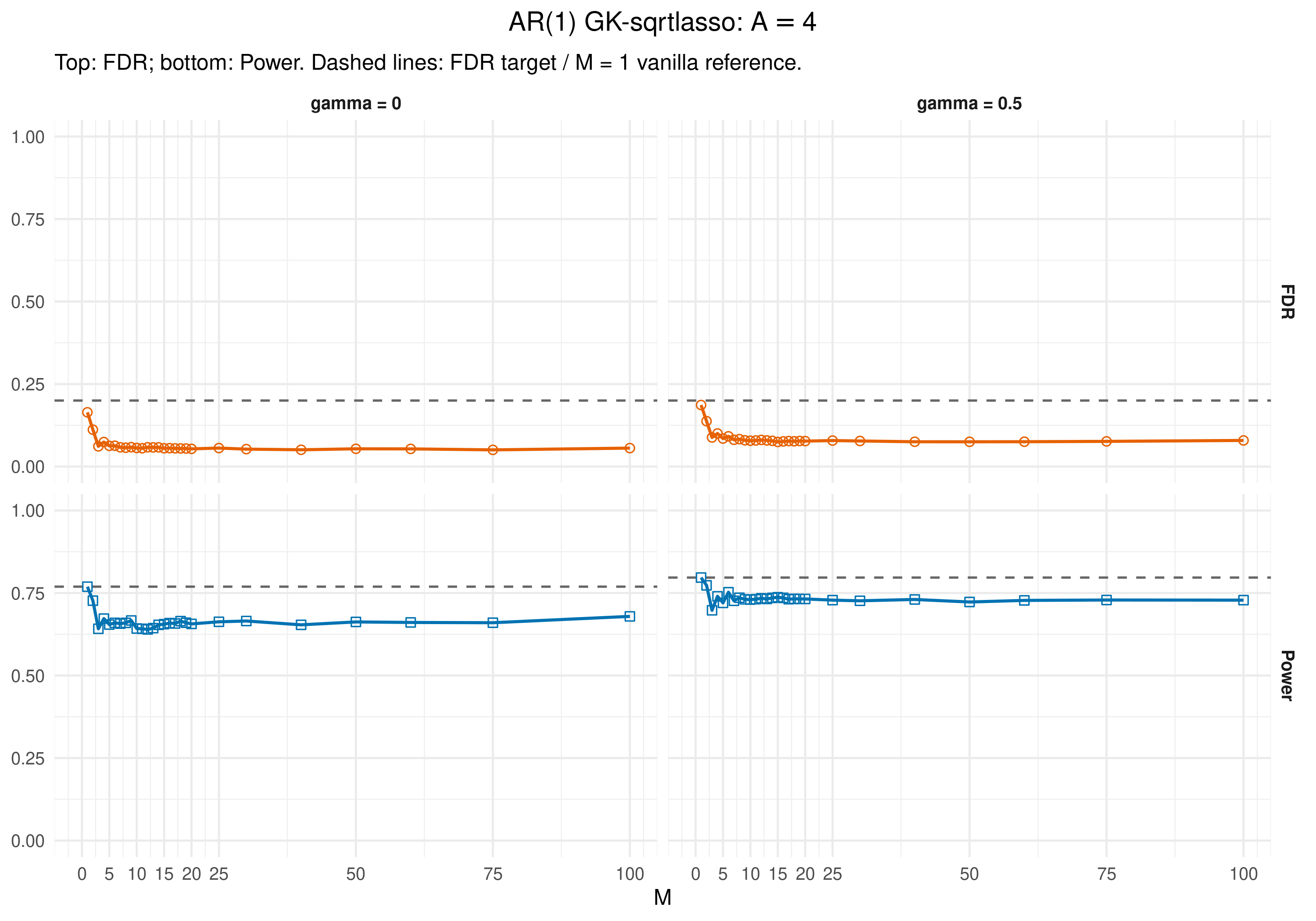}
    \caption{Empirical FDR and power as functions of the number of independent GhostKnockoff repetitions $M$ under the AR(1) design in the weaker-signal setting ($A=4$).}
    \label{fig:M_ar1_A4}
\end{figure}

We next consider a weaker signal strength, $A=4$, to assess how the aggregation behavior changes when non-null selections are less persistent. As shown in Figure~\ref{fig:M_ar1_A4}, repeated aggregation continues to stabilize the FDR, but its effect on power becomes more pronounced as $M$ increases. This illustrates that the power cost of aggregation depends on the stability of the signal evidence across independent knockoff realizations.

\begin{figure}[H]
    \centering
    \includegraphics[width=\linewidth]{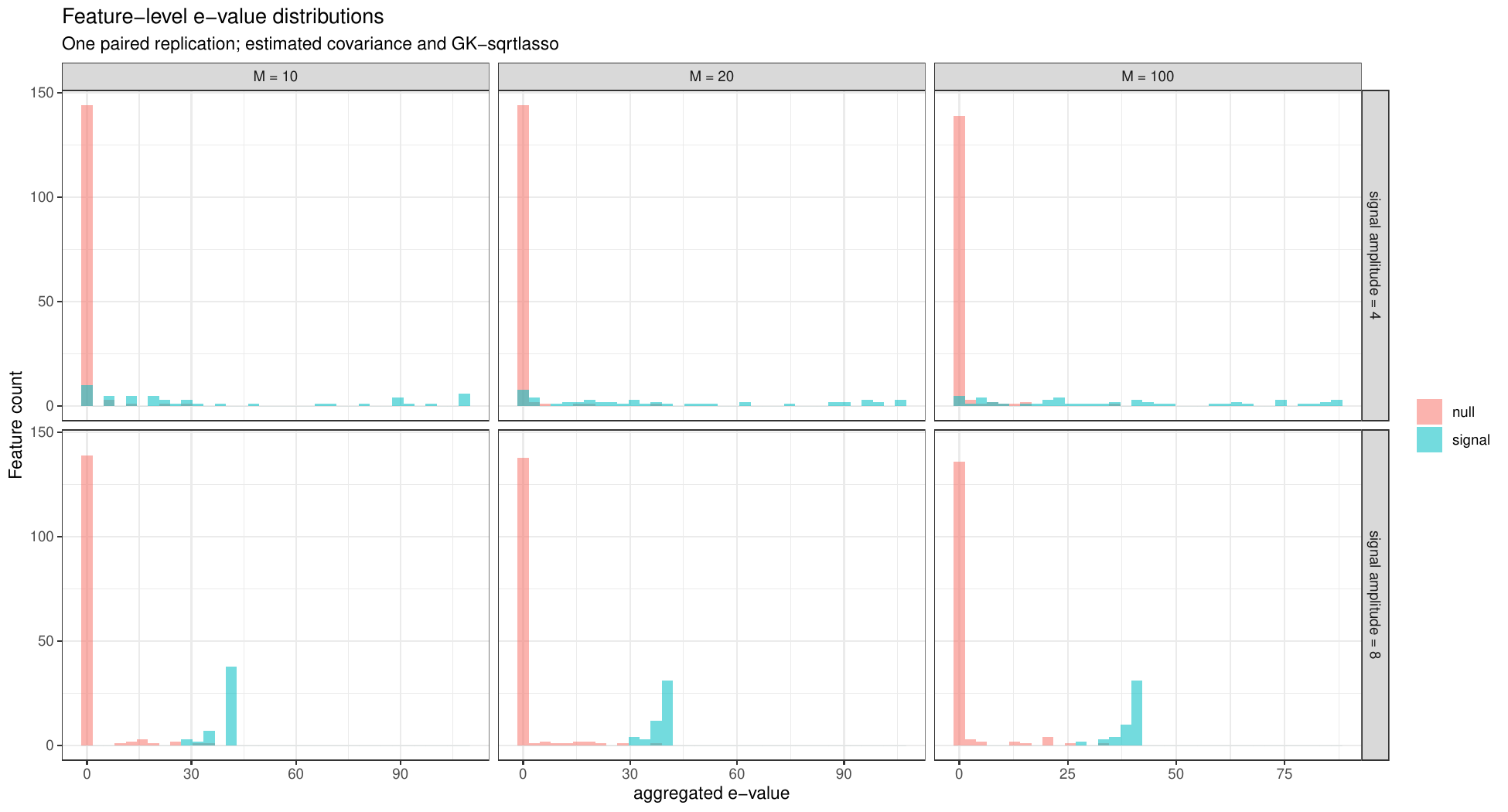}
    \caption{Distributions of e-values for null and signal features under the AR(1) design, illustrating the effect of repeated aggregation under weaker and stronger signal strengths.}
    \label{fig:hist_eval_ar1}
\end{figure}

To further understand the signal-strength dependence observed above, we examine the distributions of the resulting e-values. Figure~\ref{fig:hist_eval_ar1} shows how repeated aggregation changes the separation between null and non-null e-values. Under weaker signals, large e-values attained in an individual realization are less persistent and are therefore attenuated by averaging. Under stronger signals, non-null features more consistently receive large e-values across repetitions, so their aggregated evidence is better preserved. This provides a direct empirical illustration of the persistence mechanism underlying the population-level analysis.

\subsubsection{Block-equicorrelation Design}\label{sec:block_design}

Let $p=Gr$, where $G$ denotes the number of independent blocks and
$r$ is the block size.  For $i=1,\ldots,n$, we generate
$
    X_i \overset{\mathrm{iid}}{\sim}
    N_p(0,\Sigma),
$
with
$
    \Sigma
    =
    I_G\otimes\Sigma_{\mathrm{blk}}(\rho),
$
where
\[
    \Sigma_{\mathrm{blk}}(\rho)
    =
    (1-\rho)I_r+\rho\mathbf 1_r\mathbf 1_r^\top.
\]
Thus, variables from different blocks are independent, whereas any
two distinct variables within the same block have correlation
$\rho$.

We place one signal at the same position within each block.  Writing
$
    \beta_{\mathrm{blk}}
    =
    (A,0,\ldots,0)^\top\in\mathbb R^r,
$
the full coefficient vector is
$
    \beta
    =
    \mathbf 1_G\otimes\beta_{\mathrm{blk}}.
$
The response is generated according to
\[
    Y=X\beta+\varepsilon,
    \qquad
    \varepsilon\sim N_n(0,\sigma^2 I_n),
\]
independently of $X$.  The signal amplitude $A$ is varied to
represent weak- and strong-signal regimes.

For GhostKnockoff construction, we consider both correctly specified
and misspecified working covariance matrices.  Under correct
specification,
$
    \widehat\Sigma_0=\Sigma.
$
To introduce a controlled ridge-type covariance perturbation, we use
\[
    \widehat\Sigma_\gamma
    =
    \frac{\Sigma+\gamma I_p}{1+\gamma}
    =
    I_G\otimes
    \widehat\Sigma_{\mathrm{blk},\gamma},
\]
where
\[
    \widehat\Sigma_{\mathrm{blk},\gamma}
    =
    (1-\rho_\gamma)I_r
    +
    \rho_\gamma
    \mathbf 1_r\mathbf 1_r^\top,
    \qquad
    \rho_\gamma
    =
    \frac{\rho}{1+\gamma}.
\]
Hence $\gamma=0$ corresponds to the correctly specified covariance,
whereas increasing $\gamma$ progressively shrinks the working
within-block correlation toward zero while preserving unit marginal
variances.

\begin{figure}[H]
\centering
\begin{subfigure}{0.5\textwidth}
    \includegraphics[width=\linewidth]{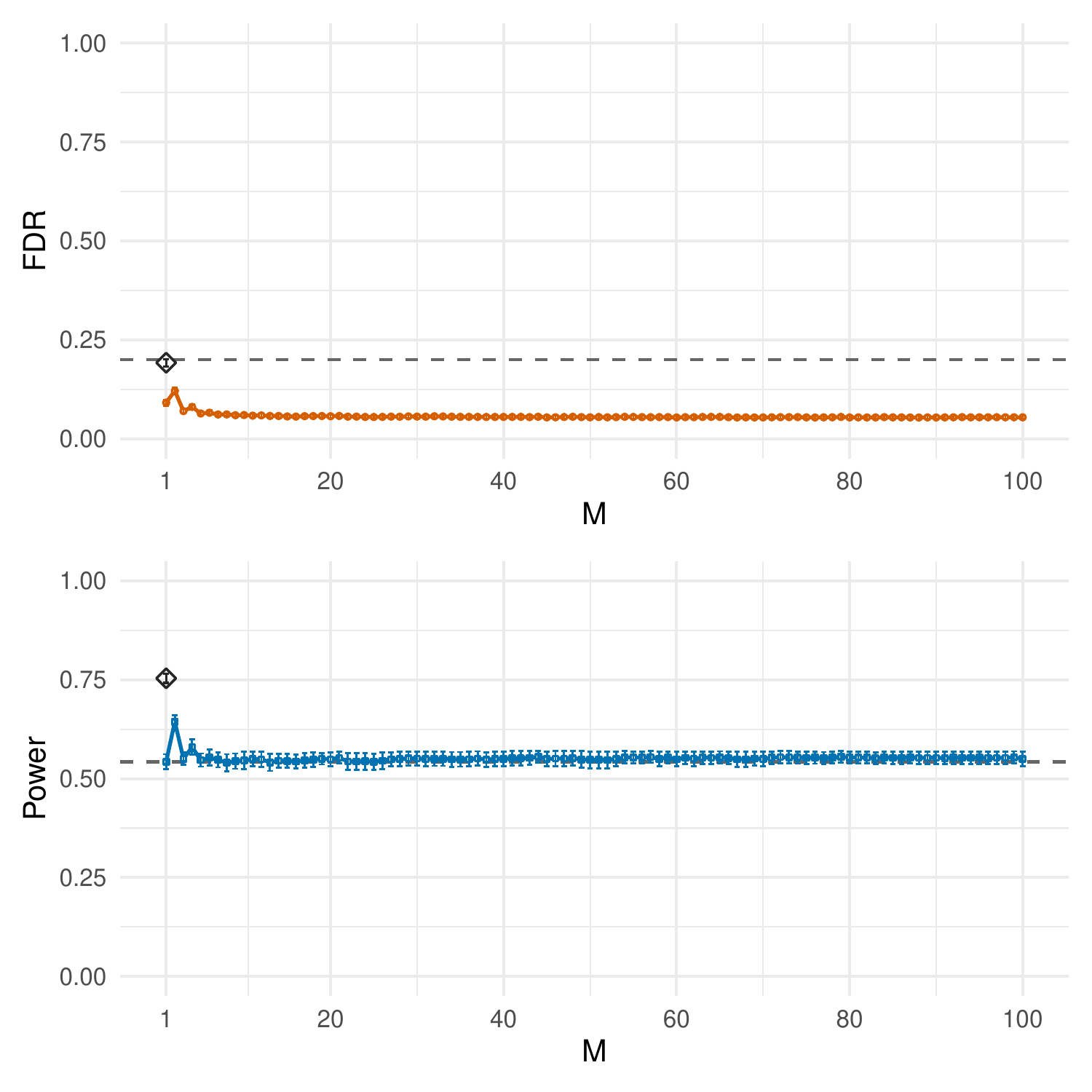}     
    \caption{$\gamma=0$}
    \label{fig:power_fdr_alongM_strong_a}
\end{subfigure}\begin{subfigure}{0.5\textwidth}
    \includegraphics[width=\linewidth]{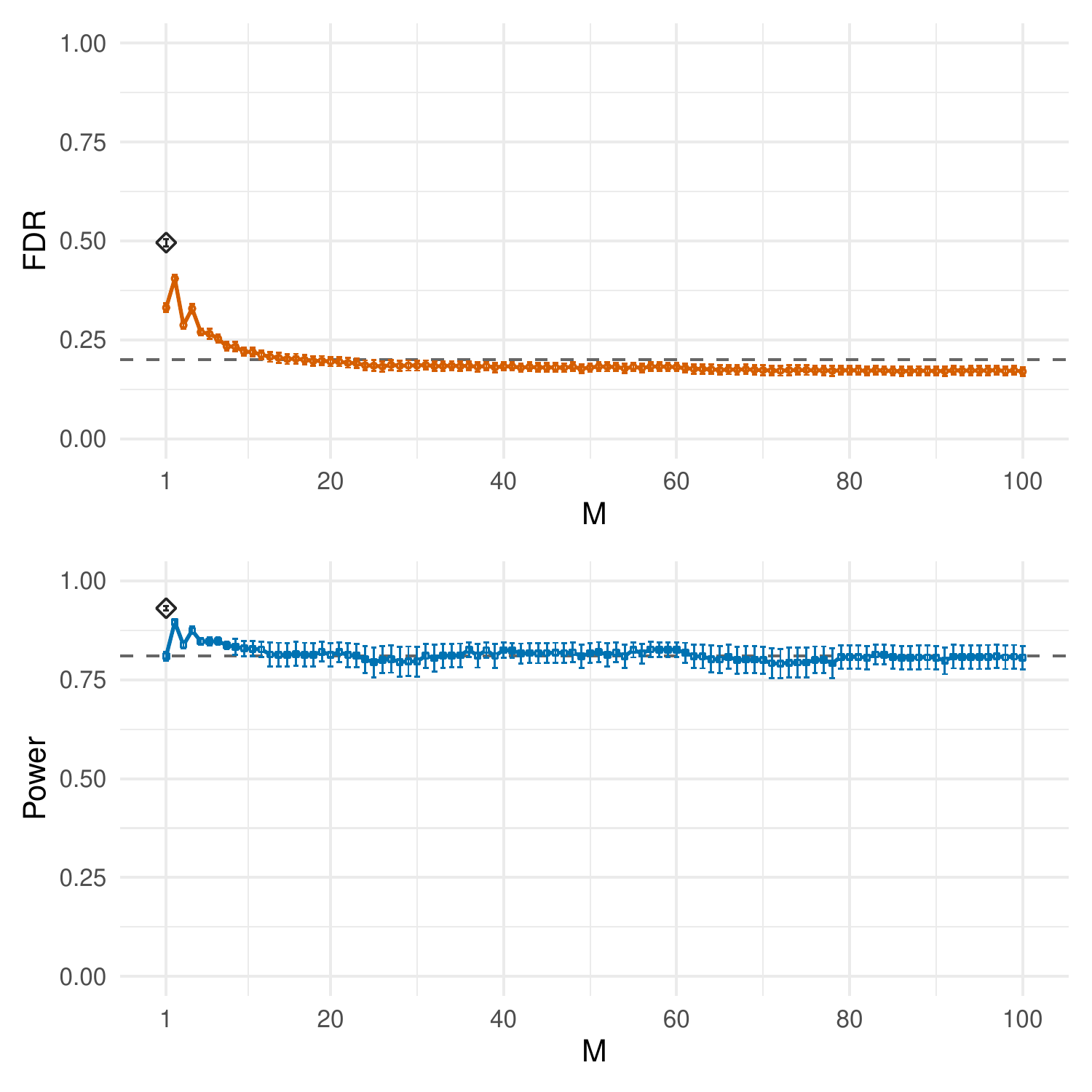}     
    \caption{$\gamma=0.5$}
    \label{fig:power_fdr_alongM_strong_b}
\end{subfigure}
\caption{
Empirical FDR (top) and power (bottom) versus the number of knockoff
realizations $M$ for strong signals ($A=0.2$, $\rho=0.5$) under
(a) correct specification ($\gamma=0$) and (b) misspecification
($\gamma=0.5$). The curves use $\alpha_{\mathrm{kn}}=0.1$ and
$\alpha_{\mathrm{eBH}}=0.2$ throughout. Diamonds denote single-run
GhostKnockoff at level $0.2$. Dashed lines mark the FDR target
(top) and single-run power at level $0.1$ (bottom). Points are means
over 100 independent data sets. Error bars show $\pm 2$ Monte Carlo SEs.
}
    \label{fig:power_fdr_alongM_strong}
\end{figure}

\begin{figure}[H]
    \centering
    \begin{subfigure}{0.5\textwidth}
        \includegraphics[width=\textwidth]{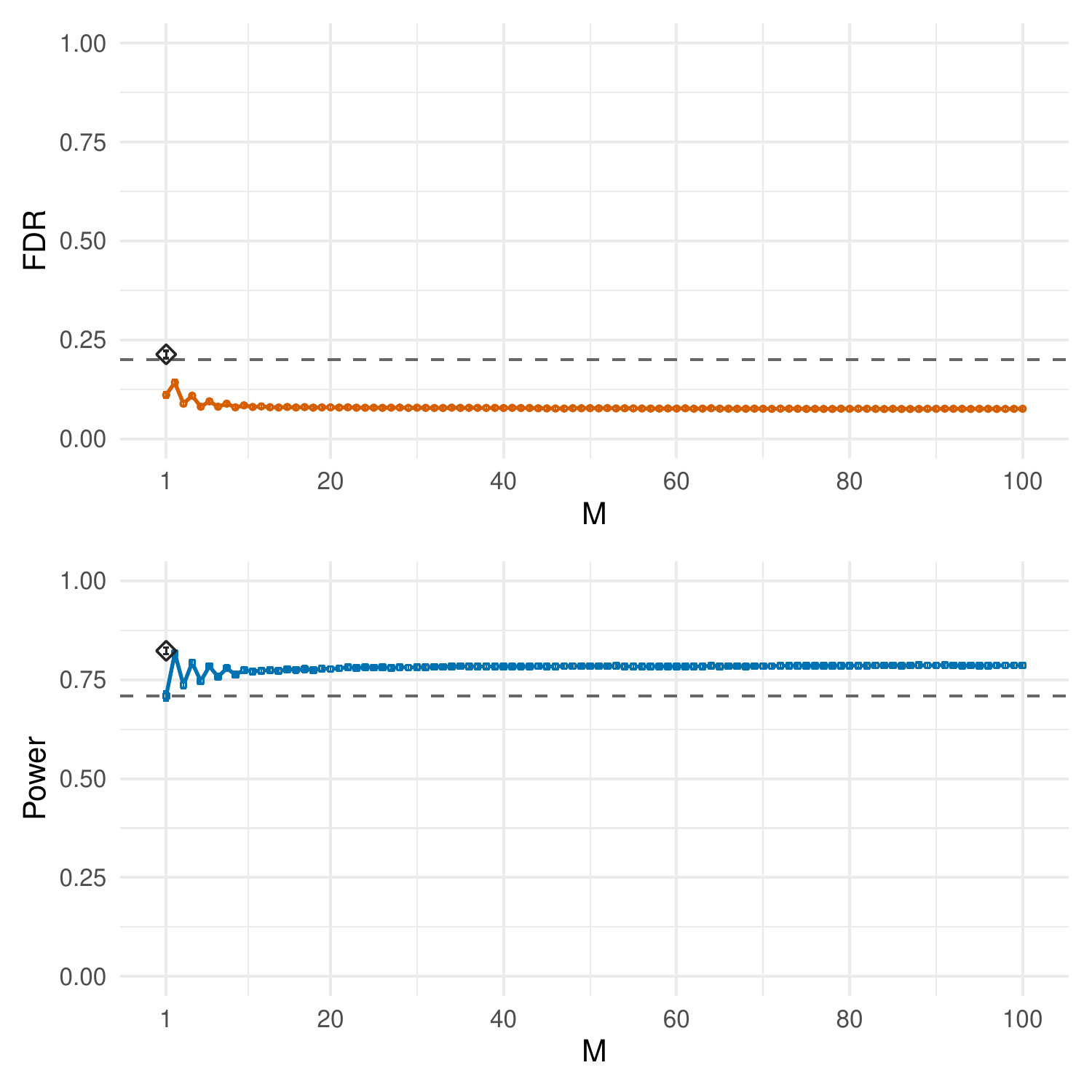}
            \caption{$A=0.1$ weak signal} 
    \end{subfigure}\begin{subfigure}{0.5\textwidth}
        \includegraphics[width=\textwidth]{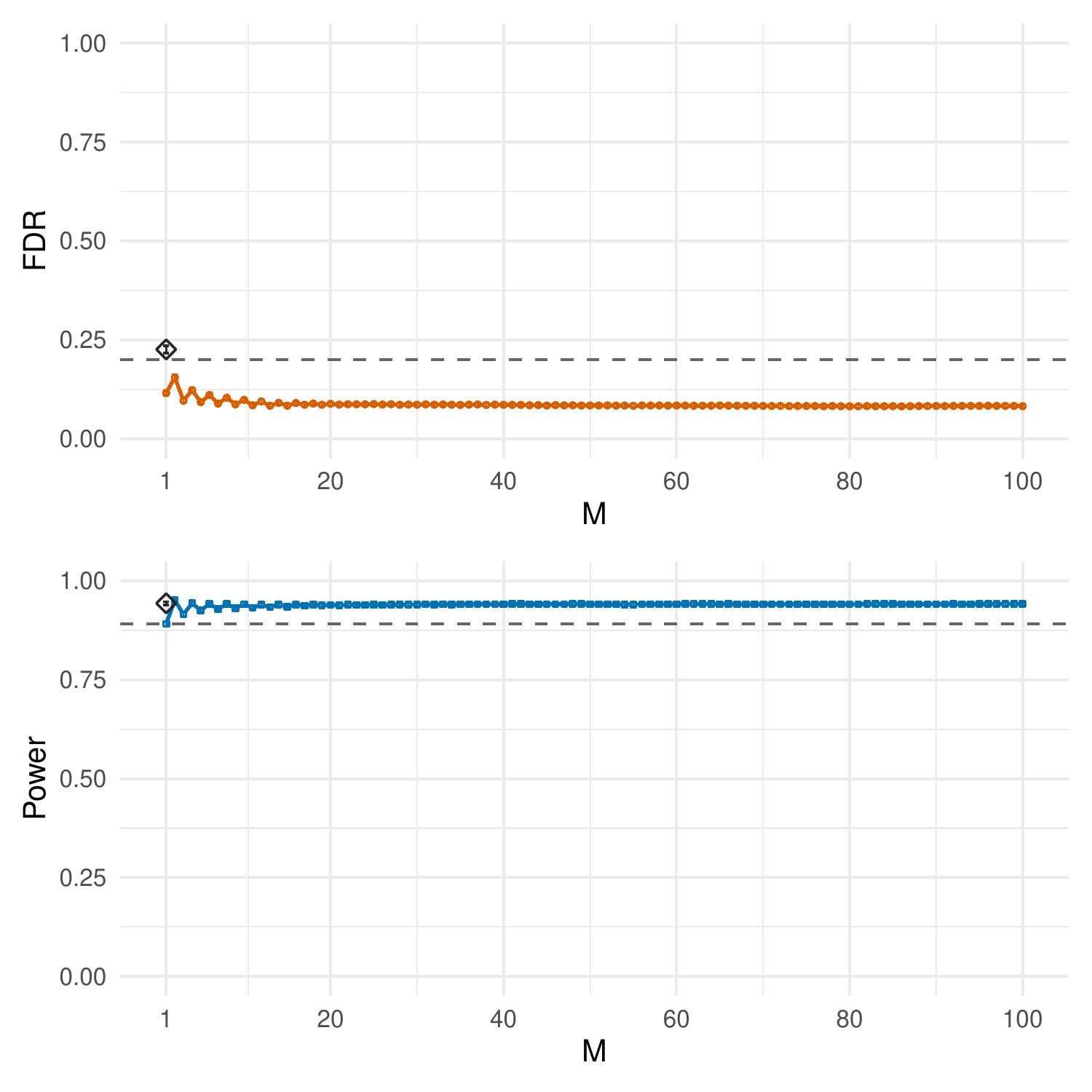}       
        \caption{$A=2.0$ strong signal}
    \end{subfigure}
    \caption{
    Empirical FDR (top) and power (bottom) versus $M$ for (a) $A=0.1$
and (b) $A=2.0$ under covariance misspecification ($\rho=0.1$,
$\gamma=0.5$). Points show means over 100 independent data sets
with $\pm 2$ Monte Carlo SEs. Curves, diamonds, and dashed lines
follow the conventions in Figure~\ref{fig:power_fdr_alongM_strong}.
    }
    \label{fig:power_fdr_alongM_beta}
\end{figure}

\begin{figure}[H]
    \centering
    \begin{subfigure}{0.5\textwidth}
    \includegraphics[width=\linewidth]{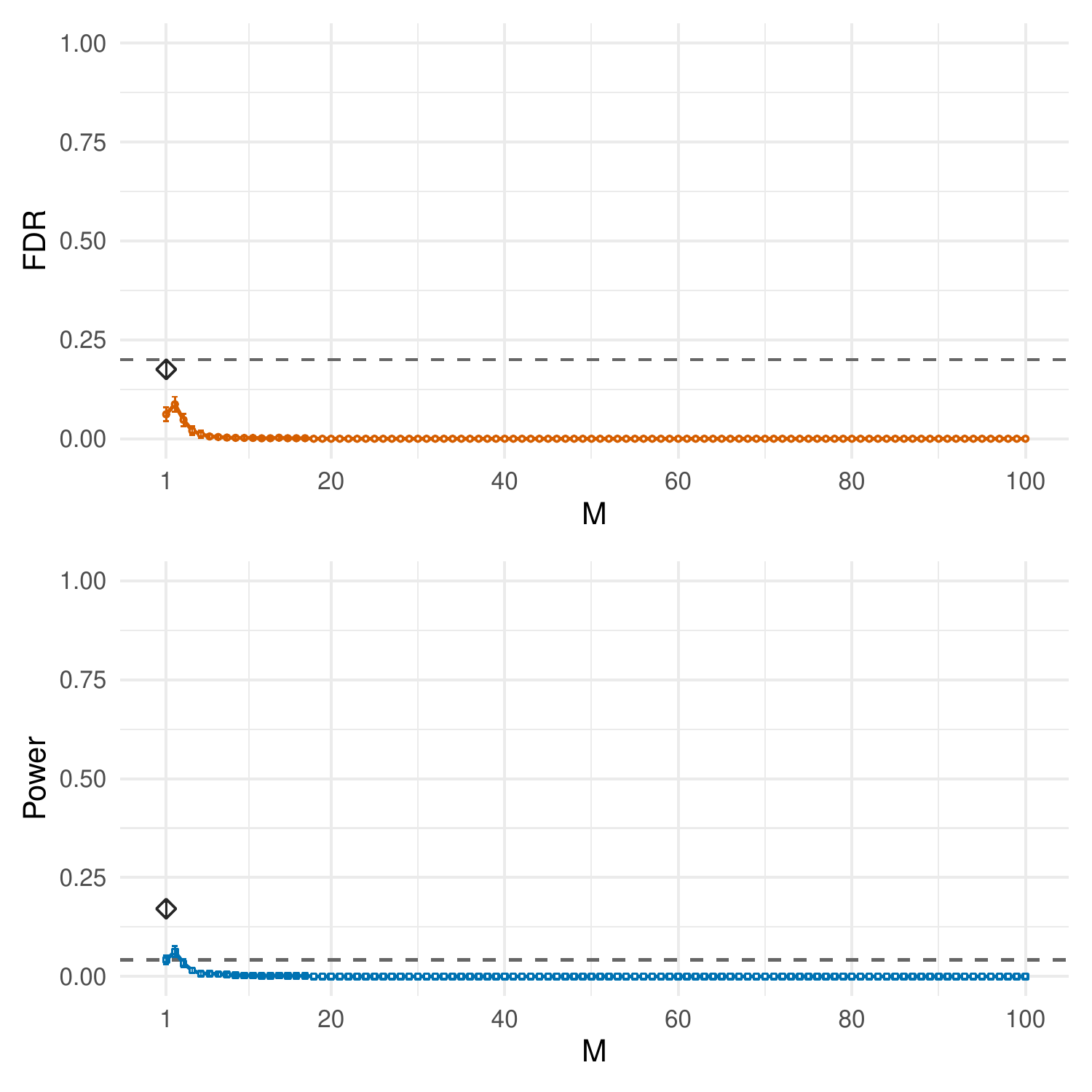}                
    \caption{$\gamma=0$}
    \label{fig:power_fdr_alongM_weak_a}
    \end{subfigure}\begin{subfigure}{0.5\textwidth}
    \includegraphics[width=\linewidth]{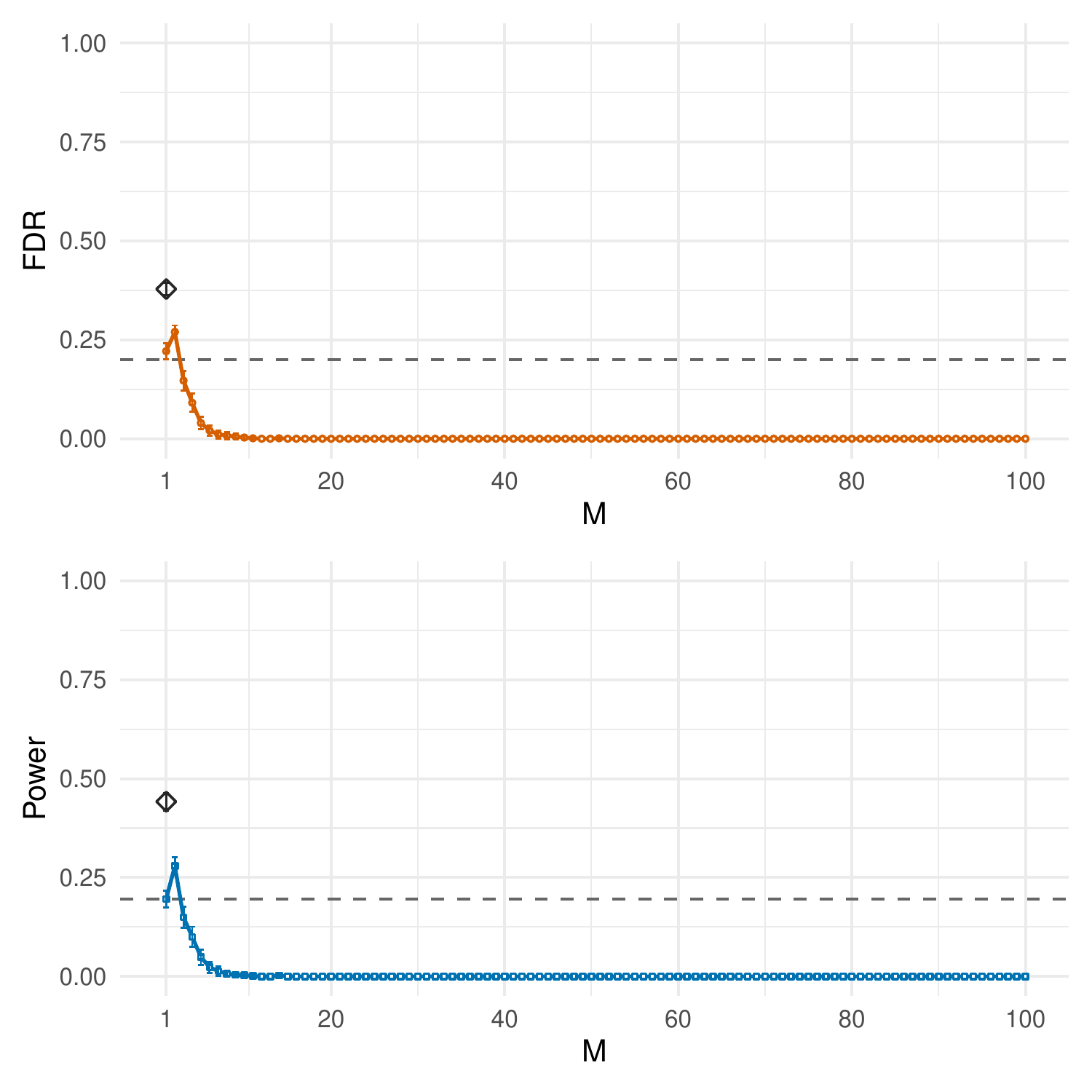} 
    \caption{$\gamma=0.5$}
    \label{fig:power_fdr_alongM_weak_b}
    \end{subfigure}
    \caption{
    Empirical FDR (top) and power (bottom) versus $M$ for weak signals
($A=0.05$, $\rho=0.5$) under (a) correct specification ($\gamma=0$)
and (b) misspecification ($\gamma=0.5$). Points show means over
100 independent data sets with $\pm 2$ Monte Carlo SEs. Curves,
diamonds, and dashed lines follow the conventions in Figure~\ref{fig:power_fdr_alongM_strong}.
    }
\label{fig:power_fdr_alongM_weak}
    
\end{figure}

{
For each setting in Figures~\ref{fig:power_fdr_alongM_strong}--\ref{fig:power_fdr_alongM_weak}, we generated $R=100$ independent
data sets with $n=3000$, $p=800$, and one signal in each of the
200 blocks of size $r=4$. Within each data set, we held the summary
statistics and the working covariance fixed and generated 100
conditionally independent GhostKnockoff realizations. For each
$M=1,\ldots,100$, we averaged the e-values from the first $M$
realizations and applied e-BH to the resulting vector. Estimates at
different values of $M$ therefore share the same data sets and
overlapping sequences of knockoff realizations.

We fixed $\alpha_{\mathrm{kn}}=0.1$ and
$\alpha_{\mathrm{eBH}}=0.2$ along each curve, including at $M=1$.
A separate point at $M=1$ shows standard GhostKnockoff at level
$0.2$. Comparing the two points at $M=1$ assesses the effect of
the internal level. Following the curve from $M=1$ assesses the
effect of aggregation at a fixed internal level.

At each $M$, we estimated FDR and power by averaging the false
discovery proportion (FDP) and the proportion of true signals
selected, respectively, across the $R$ data sets. We set the FDP
to zero for an empty selection. The pointwise Monte Carlo standard
error (SE) for each mean is the sample standard deviation of the
corresponding proportions divided by $\sqrt{R}$. Error bars extend
two SEs above and below each mean and can be smaller than the
plotting symbols.
}

With $A=0.2$ and $\rho=0.5$, aggregation yields lower empirical FDR
and some loss of power under correct specification (Figure~\ref{fig:power_fdr_alongM_strong_a}).
Under misspecification ($\gamma=0.5$), the working within-block
correlation is $1/3$, compared with the true correlation of $1/2$.
In this setting, aggregation substantially reduces empirical FDR
while retaining considerable power (Figure~\ref{fig:power_fdr_alongM_strong_b}). The estimated FDR
is below $0.2$ at all 81 values of $M$ from 20 to 100. Across the full
range of $M$ in this panel, the largest Monte Carlo SE for FDR
is $0.0068$. These point estimates describe the particular design
examined here and do not establish a general threshold for $M$.

Figure~\ref{fig:power_fdr_alongM_beta} compares two signal amplitudes at the same correlation
and covariance perturbation ($\rho=0.1$, $\gamma=0.5$). At the larger amplitude, moderate aggregation can retain or
slightly improve power relative to the standard single-run procedure.
The magnitude of the power change depends on both $M$ and the
signal amplitude.

{
Reducing $A$ from $0.2$ to $0.05$ while keeping $\rho=0.5$ changes
the power curves markedly. Over $5\leq M\leq100$, the maximum
estimated power is $0.0073$ under correct specification
(Figure~\ref{fig:power_fdr_alongM_weak_a}) and $0.0491$ under misspecification (Figure~\ref{fig:power_fdr_alongM_weak_b}).
Across both panels and the full range of $M$, the largest Monte
Carlo SE for power is $0.0134$. Thus, in both covariance settings,
very low empirical FDR can coincide with the loss of nearly all
power to detect weak signals.
}

\begin{figure}[H]
    \begin{subfigure}{0.5\textwidth}
    \includegraphics[width=\linewidth]{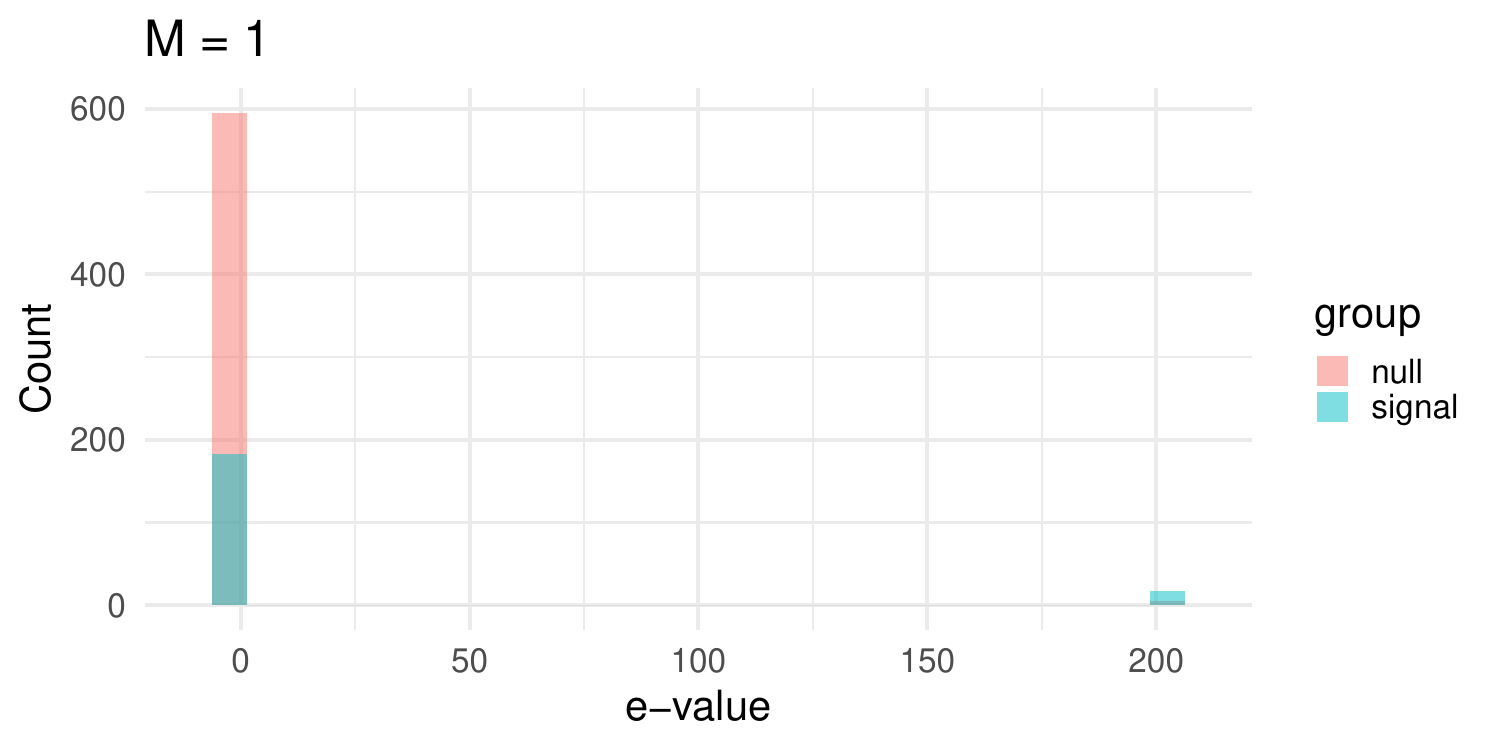}
    \end{subfigure}\begin{subfigure}{0.5\textwidth}
    \includegraphics[width=\linewidth]{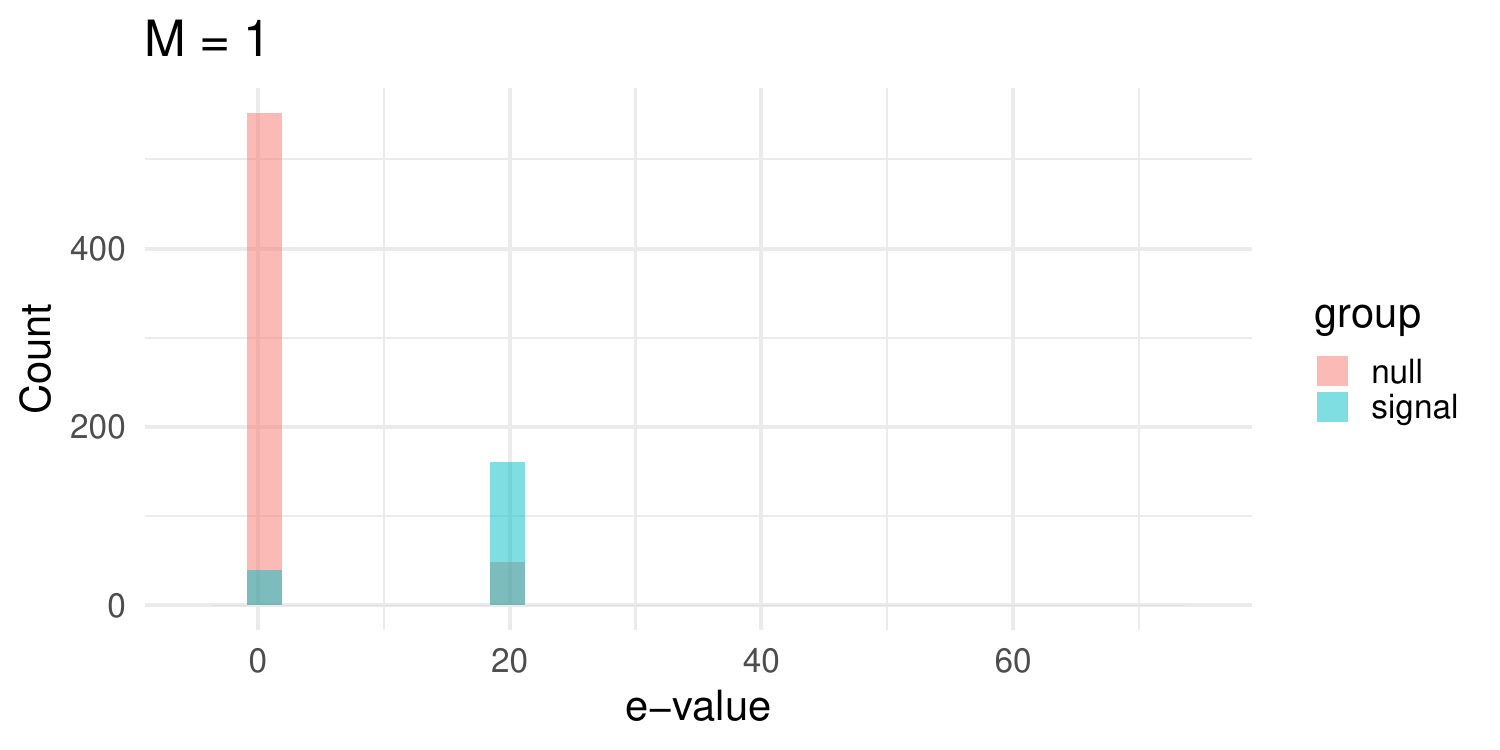}
    \end{subfigure}

    \begin{subfigure}{0.5\textwidth}
    \includegraphics[width=\linewidth]{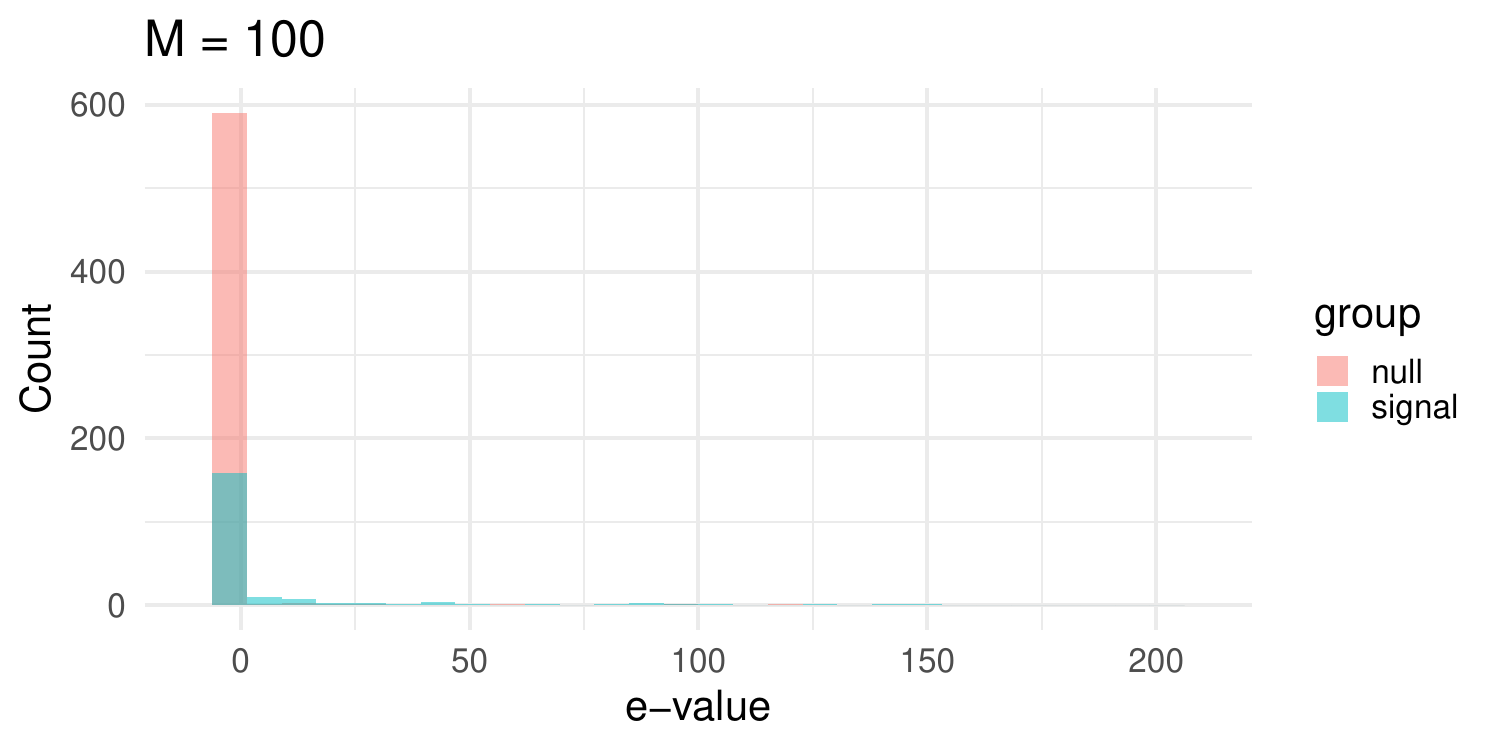}
    \caption{weak signal ($A = 0.05$)}        
    \label{fig:dist_eval_weak}
    \end{subfigure}\begin{subfigure}{0.5\textwidth}
    \includegraphics[width=\linewidth]{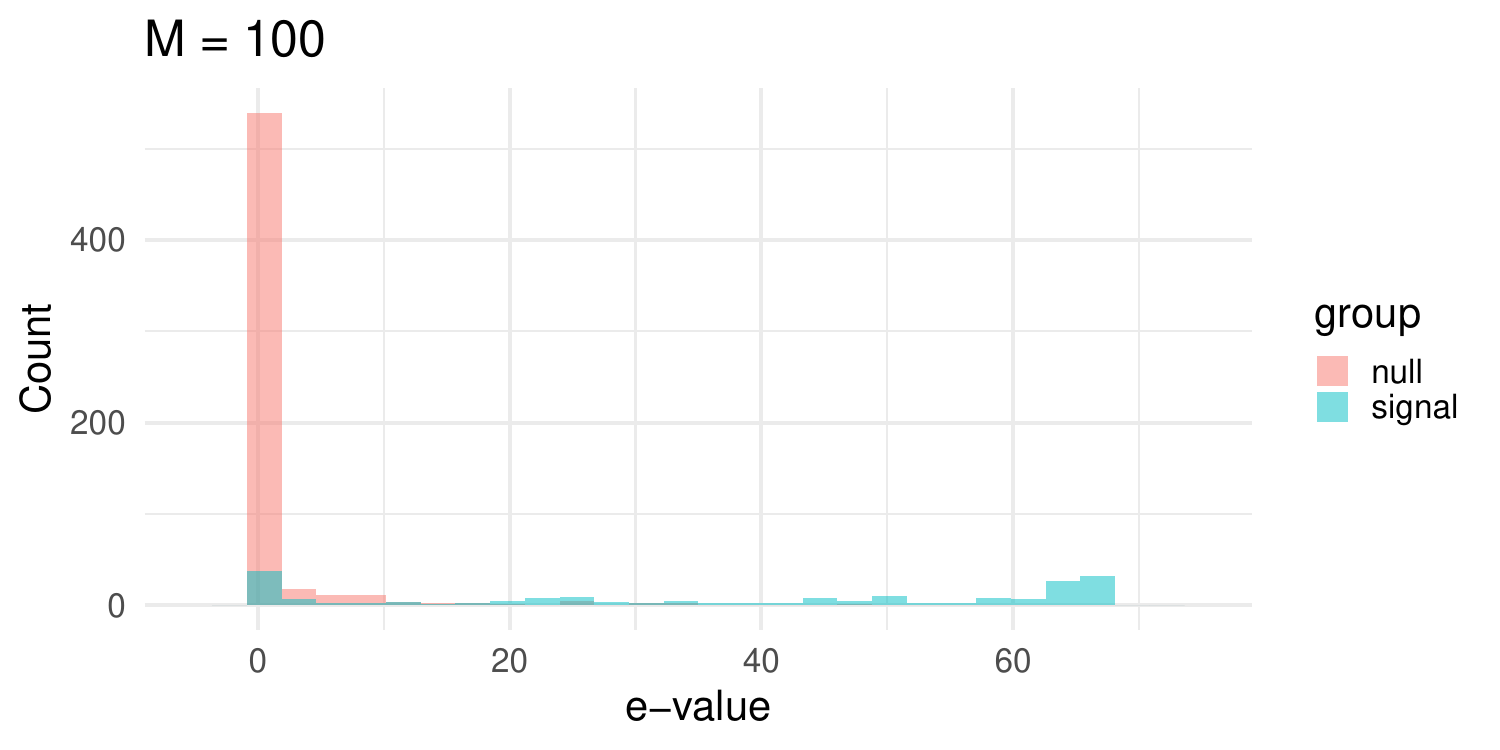}
    \caption{strong signal ($A = 0.2$)}  
    \label{fig:dist_eval_strong}
    \end{subfigure}\caption{Histograms of e-values for null and non-null
features in one data set per signal setting ($\rho=0.5$, $\gamma=0$).
The columns correspond to (a) $A=0.05$ and (b) $A=0.2$.
The top row shows one run at $\alpha_{\mathrm{kn}}=0.2$, and the
bottom row shows averages over 100 runs at $\alpha_{\mathrm{kn}}=0.1$.}
    \label{fig:dist_eval}
\end{figure}

To better understand the contrasting behavior between weak- and strong-signal settings, we further examine the distributions of the aggregated e-values. As shown in Figure~\ref{fig:dist_eval_weak}, under weak signals, a variable may occasionally attain a large e-value in a single knockoff realization, but such events are not persistent across repetitions. Averaging over multiple realizations therefore attenuates these isolated large e-values. As $M$ increases, even the largest aggregated e-values can fall below the e-BH rejection boundary, explaining the zero-power behavior observed in the weak-signal setting.

The situation is different under strong signals. True signals tend to receive large e-values repeatedly across independent knockoff realizations, whereas many false positives appearing in a single run are less persistent. Aggregation therefore substantially attenuates the latter while preserving the e-values of persistent signals, as shown in Figure~\ref{fig:dist_eval_strong}. Consequently, although aggregation does not necessarily increase power relative to the single-run procedure, it can retain comparable power while substantially reducing false discoveries. This empirical behavior is consistent with the population-level analysis above: the benefit of aggregation depends on the separation in selection persistence between null and non-null variables, whereas weak signals can be attenuated by the same mechanism that suppresses unstable false positives.

\section{Selection Stability in the GWAS Application}\label{app:gwas}

{
The 28 SNPs reported in Table~1 are classified into three
groups according to their selection by the original GK
and e-GK analyses, as illustrated in
Figure~\ref{fig:venn}.

\begin{figure}[H]
    \centering
    \includegraphics[width=0.5\linewidth]{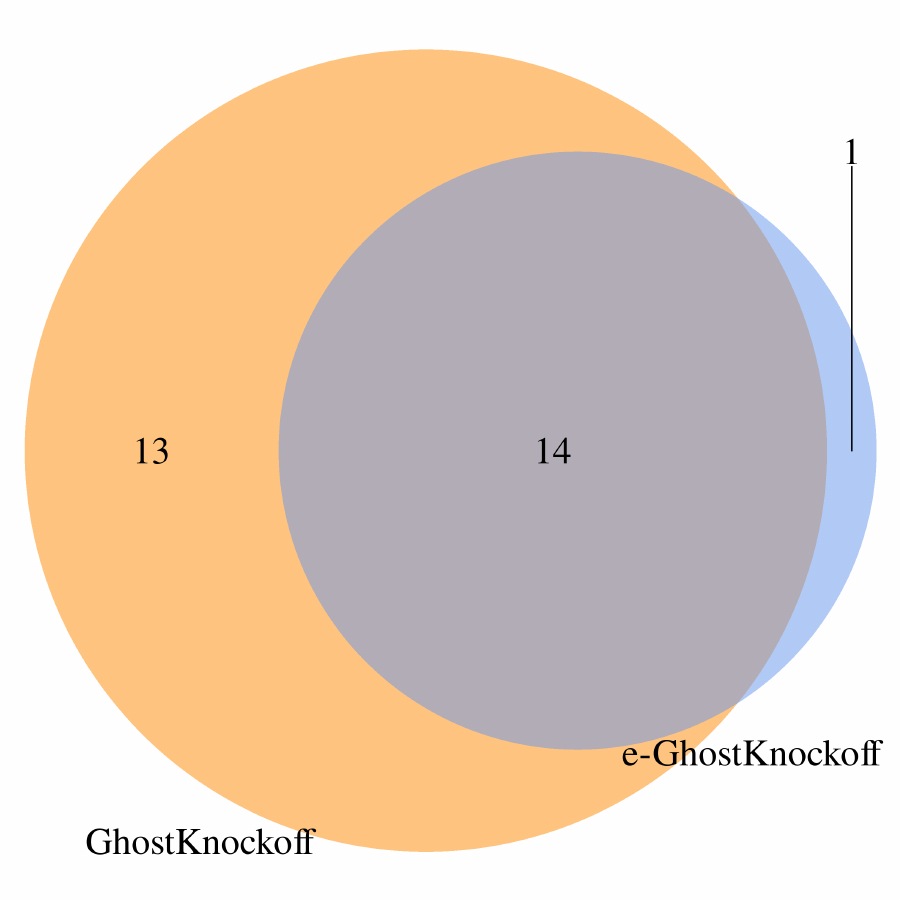}
    \caption{Venn diagram showing the overlap of SNPs selected by the GhostKnockoff and e-GhostKnockoff procedures.}
    \label{fig:venn}
\end{figure}

To examine the persistence of these discoveries across
knockoff realizations, we further investigate the
selection frequencies of SNPs in each group across
100 independent GK runs, keeping the observed summary
statistics and the reference LD matrix fixed.

\begin{figure}[H]
    \centering
    \includegraphics[width=\linewidth]{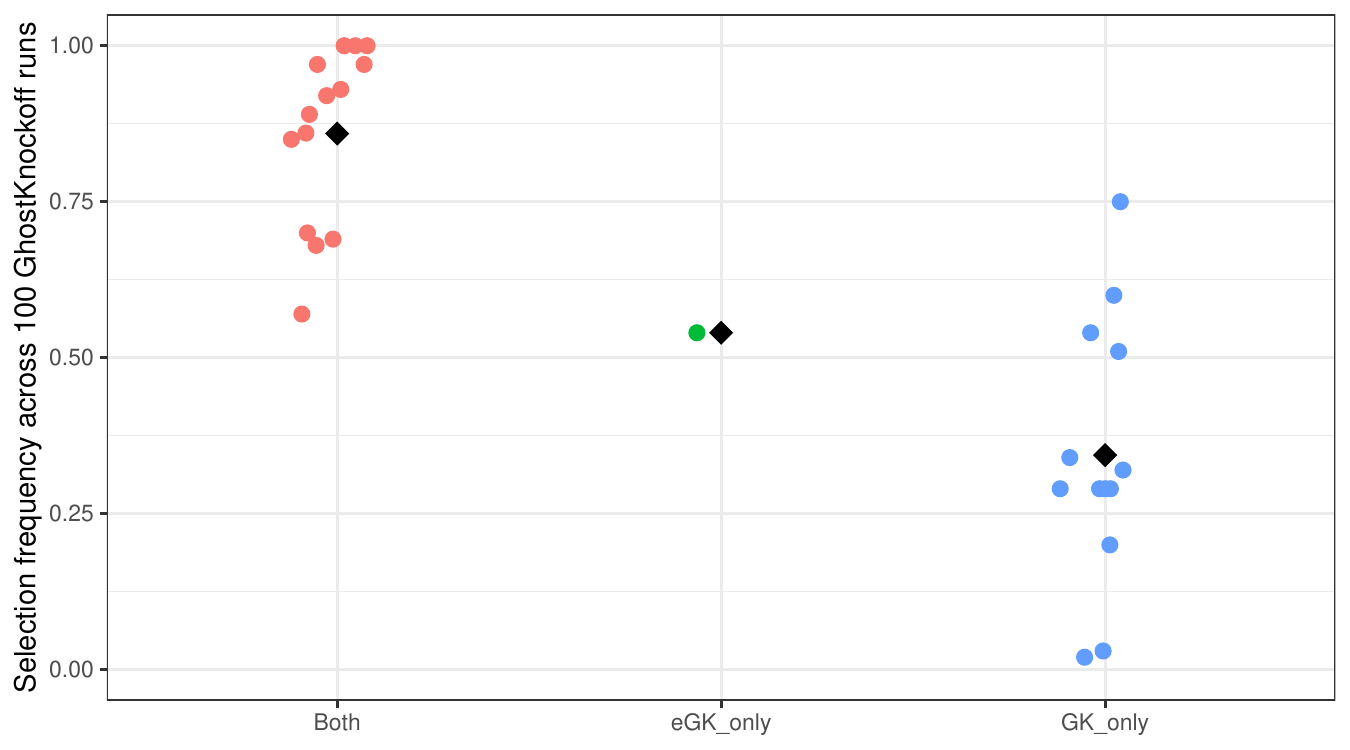}
    \caption{GK selection frequencies across 100 runs at a nominal
FDR level of $0.2$. Each colored point represents one of the
28 SNPs in Table~1. The three groups reflect the original
selections in Table~1 (both procedures, e-GK only, or GK only).
Black diamonds indicate the mean selection frequency within
each group.}
    \label{fig:rr8_frequency}
\end{figure}

As shown in Figure~\ref{fig:rr8_frequency},
the 14 SNPs identified by both procedures exhibit a
substantially higher average selection frequency
(86\%) than the 13 SNPs identified
exclusively by the original GhostKnockoff run
(34\%). Some of the latter are selected
in fewer than 5\% of the realizations, suggesting
considerable sensitivity to knockoff randomization.

For each $M=20,50,100$, we partitioned the same 1,000 runs into
50, 20 and 10 nonoverlapping batches, respectively. The mean
pairwise Jaccard similarities were $0.672$, $0.929$ and $0.951$
(Figure~\ref{fig:sel_stable}). At $M=20$, six batches were empty, so we excluded the
15 pairs with empty union. At $M=50$ and $100$, all batches were
nonempty. Of the 15 SNPs selected in the first batch at $M=100$,
13 were selected in all ten batches, one in nine and one in eight.
}

\end{document}